%% file: main.tex
\documentclass[11pt,letterpaper]{article}

\usepackage[english]{babel}
\usepackage[margin=1in]{geometry}
\usepackage{booktabs}
\usepackage{microtype}
\usepackage{amssymb}
\usepackage{amsmath}
\usepackage{amsthm}
\usepackage{xcolor}
\usepackage{tikz}
\usepackage{tcolorbox}
\definecolor{curveblue}{HTML}{164885}
\definecolor{longwindow}{HTML}{007165}
\definecolor{shortwindow}{HTML}{AD4900}
\usetikzlibrary{arrows.meta,patterns,decorations.pathreplacing,calc}
\usepackage[colorlinks=true, allcolors=blue]{hyperref}

\newtheorem{theorem}{Theorem}[section]
\newtheorem{lemma}[theorem]{Lemma}
\newtheorem{proposition}[theorem]{Proposition}
\newtcolorbox[auto counter]{onlinealgorithm}[1][]{%
  title={Algorithm~\thetcbcounter\quad Non-adaptive prophet secretary},
  fonttitle=\bfseries, colframe=black!80, colback=black!2,
  boxrule=0.6pt, arc=2pt, left=6pt, right=6pt, top=4pt, bottom=4pt, #1}

\newcommand{\ALG}{\mathsf{ALG}}
\newcommand{\E}{\mathbb{E}}
\newcommand{\1}{\mathbf{1}}
\newcommand{\dd}{\,\mathrm{d}}
\DeclareMathOperator{\Var}{Var}
\newcommand{\Ri}{\mathcal R_i}
\newcommand{\dx}{\dd x}
\newcommand{\du}{\dd u}
\newcommand{\dt}{\dd t}

\hypersetup{bookmarksdepth=2}

\newenvironment{proofof}[1]
    {\begin{proof}[Proof of #1]}
    {\end{proof}}

\newcommand{\nn}{\mathcal I}
\newcommand{\jj}{\mathcal J}
\ifdefined\pdfoutput
  \ifnum\pdfoutput>0
    \IfFileExists{embedfile.sty}{%
      \usepackage{embedfile}
      \newcommand{\attachcheck}[1]{%
        \IfFileExists{verification/##1}{%
          \embedfile[stringmethod=escape,filespec=\detokenize{##1.txt},%
            mimetype=text/plain]{\detokenize{verification/##1}}%
        }{\PackageWarningNoLine{verification}{Missing verification/##1. PDF omits this attachment}}}
      \AtBeginDocument{%
        \attachcheck{check_windows.py}%
        \attachcheck{verify_example.py}%
      }
    }{\PackageWarningNoLine{verification}{Install embedfile to attach the verification sources}}
  \fi
\fi

\title{Optimal Non-Adaptive Algorithm for Prophet Secretary}
\author{
    Tianle Jiang$^{1}$ \quad Haolong Li$^{2}$ \quad Zhihao Gavin Tang$^{3}$ \quad Xiaowei Wu$^{2}$\\[6pt]
    \small $^{1}$Duke University \quad \texttt{tianle.jiang@duke.edu}\\
    \small $^{2}$University of Macau \quad \texttt{\{yc47435,xiaoweiwu\}@um.edu.mo}\\
    \small $^{3}$Shanghai University of Finance and Economics \quad \texttt{tang.zhihao@mail.shufe.edu.cn}
}
\date{\today}
\hypersetup{pdftitle={An Optimal Non-Adaptive Algorithm for Prophet Secretary},
            pdfauthor={Tianle Jiang, Haolong Li, Zhihao Tang, Xiaowei Wu},pdfsubject={Non-adaptive selection in uniformly random order}}
\begin{document}
\begin{titlepage}
\hypersetup{pageanchor=false}
\maketitle
\thispagestyle{empty}

\begin{abstract}
In the prophet secretary problem, $n$ independent nonnegative random variables with known distributions arrive at independent uniformly random times in $[0,1]$, and we may accept at most one value. 
We give a non-adaptive algorithm that achieves the optimal competitive ratio among all non-adaptive algorithms, and we prove that this optimal ratio lies in $(0.7221, 0.7223)$.
\end{abstract}

\begingroup
  \small
  \setcounter{tocdepth}{2}
  \tableofcontents
\endgroup

\end{titlepage}
\hypersetup{pageanchor=true}

\section{Introduction}

In the prophet secretary problem, we are given $n$ independent nonnegative random variables
$X_1,\ldots,X_n$ with known distributions, and we write $[n]=\{1,\ldots,n\}$. Each variable
$X_i$ arrives at an independent arrival time $t_i\sim\mathrm{Unif}[0,1]$, independent of the
realized values. The resulting arrival order is uniformly random. Conversely, before any
arrivals, we can draw and sort $n$ independent $\mathrm{Unif}[0,1]$ times and assign the $k$th
smallest time to the $k$th arrival. When $X_i$ arrives at time $t_i$, we observe its index
$i$, its arrival time $t_i$, and its realized value $X_i$, and we must immediately and
irrevocably either accept it (ending the process) or reject it. Let $\ALG$ be the accepted
value, with $\ALG=0$ if no value is accepted. A prophet who knows all realizations in advance
obtains $X^*=\max_{i\in[n]}\{ X_i \}$. An algorithm is $\gamma$-competitive if
$\E[\ALG]\ge\gamma\cdot\E[X^*]$ on every instance with $0<\E[X^*]<\infty$. We allow arbitrary
nonnegative distributions, including point masses and ties.

A strategy is \emph{non-adaptive} if, before observing any realizations, it fixes a rule for
each variable $i$ stating a measurable requirement on its realized value $X_i$ and its arrival
time $t_i$. 
We choose these rules using only the known distributions and a shared random seed
drawn independently of the values and arrival times. When $X_i$ arrives, the strategy checks
whether it satisfies the rule for variable $i$ and accepts the first eligible arrival. We
allow arbitrary measurable eligibility rules.

In the classic prophet inequality of Krengel and Sucheston~\cite{KS77,KS78}, the arrival order
is adversarial and an algorithm can guarantee $1/2$ of the expected maximum.
Samuel-Cahn~\cite{SC84} showed that a single fixed threshold achieves this bound, and
Kleinberg and Weinberg~\cite{KW19} showed that the threshold $\E[X^*]/2$ suffices. Esfandiari,
Hajiaghayi, Liaghat, and Monemizadeh~\cite{EHLM17} introduced the prophet secretary problem
and achieved a competitive ratio approaching $1-1/e$. Ehsani, Hajiaghayi, Kesselheim, and
Singla~\cite{EHKS18} gave a continuous-time threshold rule with the same guarantee, and Azar,
Chiplunkar, and Kaplan~\cite{ACK18} were the first to beat $1-1/e$. If an algorithm uses a
single static threshold for all variables (breaking ties randomly), the best possible ratio is
$1-1/e$~\cite{EHKS18,AM23}. Moreover, Correa, Foncea, Hoeksma, Oosterwijk, and
Vredeveld~\cite{CFHOV17} showed that using a different static threshold for each variable
still cannot beat $1-1/e$.

Subsequent work explored how much information about variable identities and past arrivals
helps. Correa, Saona, and Ziliotto~\cite{CSZ21} achieved $0.669$ using \emph{blind}
strategies, which set thresholds from quantiles of $X^*$ without distinguishing between
variables, and proved that no fixed nonincreasing quantile schedule can exceed $0.675$.
Harb~\cite{Harb25} improved the blind guarantee to $0.6724$. Using each variable's probability
of attaining the maximum, Chen, Huang, Li, and Tang~\cite{CHLT25} achieved $0.688$. In the
mean-only setting, where the algorithm knows only $n$ and $\E[X^*]$, Feng, Jin, Wu, and
Xiang~\cite{FJWX26} showed that a single decreasing time-dependent threshold achieves at least
$0.6902$. Using the same distributional information, Li~\cite{Li26} surpassed $0.7005$ by
additionally requiring early arrivals to exceed all previously seen values, which makes the
decision adaptive.

On the hardness side, Bubna and Chiplunkar~\cite{BC23} proved an upper bound of $0.7254$,
which Giambartolomei, Mallmann-Trenn, and Saona~\cite{GMTS23} tightened to $0.7235$. Both
upper bounds apply even to adaptive algorithms. In this paper, we determine the exact
worst-case power of non-adaptive algorithms with full distributional knowledge.

\subsection{Our results}

In this work, we propose a non-adaptive algorithm for the prophet secretary problem, and show that it is optimal among all non-adaptive algorithms.
Before any arrivals, we choose a threshold function $\theta_i(t)$ for each variable
$i\in[n]$. We accept the first $X_i$ that passes the test $X_i>\theta_i(t_i)$.

\begin{theorem}\label{thm:main}
For prophet secretary, we design threshold functions $\theta_1,\ldots,\theta_n$ such that the
resulting algorithm achieves the optimal worst-case competitive ratio among all non-adaptive algorithms. The optimal ratio lies in $(0.7221,0.7223)$.
\end{theorem}

\paragraph{Design of algorithm.}
Ehsani, Hajiaghayi, Kesselheim, and Singla~\cite{EHKS18} achieve $1-1/e$ by
using the same threshold for all variables. They set
\begin{equation*}
 \theta_i(t)=\left(1-e^{t-1}\right)\cdot\E\left[X^*\right]
 \qquad \forall i\in[n],\ t\in[0,1].
\end{equation*}
This setting of threshold functions allows a very elegant analysis that leads to the $1-1/e$ competitive ratio.
However, this is clearly not optimal since we use the same threshold function for every variable.
For example, if there exists a random variable that is very likely to become the maximum realization, then we should use a different threshold function to decide its acceptance. 
Chen, Huang, Li, and Tang~\cite{CHLT25} use this information to derive a ratio of $0.688$.

\paragraph{Our choice of thresholds.}
We use the winning probability to decide when a value first becomes eligible.
Specifically, instead of looking at the value $X_i$ of variable $i$, we look at $r_i(X_i)$, the probability that $X_i$ is maximum among all variables.
Note that $r_i(X_i)$ is also a random variable.
From now on, we express $\theta_i(t)$ on the winning-probability scale and accept the first arrival with $r_i(X_i)\ge\theta_i(t_i)$. 
Since $r_i(x)$ is nondecreasing in $x$, if a value $x$ satisfies $r_i(x)\ge\theta_i(t)$, then so does every larger value.
Thus, applying a threshold to the winning probability is equivalent to applying a threshold to the realized value.
We choose decreasing thresholds, so each value $x$ qualifies if it arrive in a window $[1-L_i(x),1]$.
Note that designing the thresholds $\theta_i$ is equivalent to designing the windows $L_i$.
We want the probability of selecting $i$ given $X_i=x$ to equal $q\cdot r_i(x)$ for a common factor $q$.
Fix the other windows and let $S_{-i}(s)$ be the probability that no rival
qualifies before time $s$. If the window for $x$ starts at $t$, we select $i$
with probability $\int_t^1 S_{-i}(s)\dd s$. At this starting time we want
$\theta_i(t)=r_i(x)$, so we update the threshold by setting
\begin{equation*}
 \theta_i(t)=\frac{1}{q}\cdot\int_t^1 S_{-i}(s)\dd s .
\end{equation*}
We start with empty windows and update all thresholds simultaneously. Let $\tau$
be the time of selection, with $\tau=1$ if no variable is selected. In each round we use
$q=\E[\tau]/(\E[\tau]+\Pr[\text{no selection}])$ under the current rule.
On every instance $\nn$, the updates
converge to a fixed point with a common factor $q^*=q^*(\nn)$ satisfying
\begin{equation}\label{eq:balance}
 \Pr\left[\text{select }i\mid X_i\right]=q^*\cdot r_i\left(X_i\right)
 \quad\text{almost surely for every }i,\qquad \E[\tau]=q^* .
\end{equation}
This gives $\E[\ALG]=q^*\cdot\E[X^*]$.
We give the updates in Section~\ref{sec:update} and a finite stopping rule in
Section~\ref{stop}. We summarize the key properties of the fixed point in Section~\ref{sec:summary}. 
We prove $0.707$ analytically in Section~\ref{sec:analytical}
and then improve the guarantee to $0.7221$, with the numerical verification in
Appendix~\ref{sec:cert}. We prove optimality and the upper bound independently in
Appendix~\ref{app:optimality}.

\subsection{Other related work}

\paragraph{Identically distributed values.}
When $X_1,\ldots,X_n$ are i.i.d., the arrival order does not matter. Hill and
Kertz~\cite{HK82} and Kertz~\cite{Ker86} characterized the optimal worst-case constant, and
Correa, Foncea, Hoeksma, Oosterwijk, and Vredeveld~\cite{CFHOV17} gave a matching algorithm
achieving roughly $0.7454$. Feng, Jin, Wu, and Xiang~\cite{FJWX26} showed that knowing only
$\E[X^*]$ already suffices for $0.7419$.

\paragraph{Repeated distributions.}
When each distribution appears multiple times, Abolhassani, Ehsani, Esfandiari, Hajiaghayi,
Kleinberg, and Lucier~\cite{AEEHKL17} achieved $0.738$ provided every distribution occurs at
least $c\log n$ times for a large enough constant $c$. Liu, Paes Leme, P{\'a}l, Schneider,
and Sivan~\cite{LLPSS21} showed that one can approach the optimal i.i.d.\ ratio with a number
of copies depending only on the target accuracy.

\paragraph{Choosing the order.}
In the free-order model, the algorithm chooses the inspection order in addition to the
stopping rule. Hill~\cite{Hill83} showed that fixing the order in advance entails no loss.
Peng and Tang~\cite{PT22} achieved roughly $0.7251$ by sampling variable-specific arrival
times and applying a common time-dependent threshold, and Bubna and Chiplunkar~\cite{BC23}
proved that choosing the order strictly improves over independent uniform arrival times.
Recently, Peng and Tang~\cite{PT26} reached $0.74500001$ in the free-order model by also
targeting a common fraction of each variable's conditional winning probability. Their
method relies on choosing the arrival-time distributions, whereas in prophet secretary each
arrival time must remain uniform on $[0,1]$.

\section{The algorithm and its fixed point}

In this section, we describe our algorithm and show that our algorithm will converge to a fixed point.

Let $I=\min\{i\in[n]:X_i=X^*\}$ denote the index of the maximum realization, with ties broken in favor of the smallest index. For each $x\geq 0$, let $r_i(x)$ be the probability that variable $X_i$ is the maximum realization when its value is fixed at $x$. Since the values $X_1,\ldots,X_n$ are independent,
\begin{equation*}
    r_i(x) = \prod_{j<i} \Pr [X_j < x] \cdot \prod_{j>i} \Pr[X_j \leq x].
\end{equation*}

In particular, $r_i(X_i)=\Pr[I=i\mid X_i]$. Taking expectations and summing over all variables, we obtain
\begin{equation*}
\sum_{i=1}^n\mathbb E[r_i(X_i)]
=\sum_{i=1}^n\Pr[I=i]=1, \quad \sum_{i=1}^n\mathbb E[X_i\cdot r_i(X_i)]
=\sum_{i=1}^n\mathbb E[X_i\cdot\mathbf 1_{\{I=i\}}]
=\mathbb E[X^*].
\end{equation*}

Suppose that for every \(i\in[n]\), we have
\begin{equation*}
\Pr[\text{select }i\mid X_i]=q\cdot r_i(X_i).
\end{equation*}
Thus, the expected reward of our algorithm is
\begin{align*}
\mathbb E[\mathsf{ALG}]
=\sum_{i=1}^n\mathbb E\big[X_i\cdot\Pr[\text{select }i\mid X_i]\big]
=q\cdot\sum_{i=1}^n\mathbb E[X_i\cdot r_i(X_i)]
=q\cdot\mathbb E[X^*].
\end{align*}

We therefore seek a rule that achieves the same factor $q$ for every variable and every realization.

\subsection{Our algorithm and two ways to read the rule}

Our algorithm takes as input a threshold function $\theta_i$ for each $i\in[n]$. We fix all thresholds before the first arrival. When $X_i$ arrives at time $t_i$, it is \emph{eligible} if its winning probability $r_i(X_i)$ is at least $\theta_i(t_i)$. We accept the first eligible arrival (Since $r_i$ is nondecreasing, we can equivalently apply a threshold directly to $X_i$, as described in the introduction). 

\begin{onlinealgorithm}[label=alg:online]
\textbf{Input.} For each $i\in[n]$, a continuous, strictly decreasing function $\theta_i\colon[0,1]\to[0,\infty)$ with $\theta_i(0)\ge 1$ and $\theta_i(1)=0$.

\smallskip
\textbf{When $X_i$ arrives at time $t_i$ with value $x$,} compute $r_i(x)$ from the known distributions.
\begin{itemize}
  \setlength{\itemsep}{0pt}
  \item If $r_i(x)\ge\theta_i(t_i)$, accept $x$ and stop.
  \item Otherwise, reject $x$ and continue.
\end{itemize}
If no arrival is eligible, the reward is zero.
\end{onlinealgorithm}

\begin{figure}[htbp]
\centering
\begin{tikzpicture}[x=5.05cm,y=5.05cm,>=Stealth,font=\small,
  axes/.style={->,thin,black!80}, guide/.style={densely dashed,thin,black!50}]
\begin{scope}
  \fill[curveblue!7] (0,1)--(1,0)--(1,1)--cycle;
  \draw[black!35] (0,1)--(1,1)--(1,0);
  \draw[guide] (0,.75)--(.25,.75)--(.25,0) (0,.25)--(.75,.25)--(.75,0);
  \draw[curveblue,very thick] (0,1)--(1,0);
  \draw[longwindow,line width=2pt] (.25,.75)--(1,.75);
  \draw[shortwindow,line width=2pt] (.75,.25)--(1,.25);
  \draw[black!70,thin,densely dashed] (.5,0)--(.5,1);
  \draw[black!70,->,thin] (.5,.5)--(.5,.97);
  \fill[longwindow] (.25,.75) circle(1.6pt) (.5,.75) circle(2.2pt);
  \fill[shortwindow] (.75,.25) circle(1.6pt);
  \draw[shortwindow,thick,fill=white] (.5,.25) circle(2pt);
  \node[longwindow,above] at (.73,.76) {$L_i(3)=3/4$};
  \node[shortwindow,above] at (.84,.26) {$L_i(1)$};
  \node[text=curveblue,fill=white,inner sep=1pt,rotate=-45] at (.24,.60) {$\theta_i(t)=1-t$};
  \node[above] at (.5,1.08) {\textbf{Winning probability}};
  \draw[axes] (0,0)--(1.10,0) node[below] {$t$};
  \draw[axes] (0,0)--(0,1.09) node[left] {$r_i(x)$};
  \node[below left] at (0,0) {$0$};
  \foreach \a/\b in {.25/{1/4},.5/{1/2},.75/{3/4},1/{1}}
    \draw (\a,0)--(\a,-.014) node[below] {$\b$};
  \foreach \a/\b in {.25/{1/4},.75/{3/4},1/{1}}
    \draw (0,\a)--(-.012,\a) node[left] {$\b$};
\end{scope}
\begin{scope}[shift={(1.46,0)}]
  \fill[longwindow!15] (.25,.25) rectangle (1,1);
  \fill[shortwindow!20] (.75,0) rectangle (1,.25);
  \draw[black!35] (0,1)--(1,1)--(1,0);
  \draw[guide] (0,.25)--(1,.25) (.25,0)--(.25,.25);
  \draw[axes] (0,0)--(1.10,0) node[below] {$t$};
  \draw[axes] (0,0)--(0,1.09);
  \draw[decorate,decoration={brace,mirror,amplitude=3pt},longwindow] (-.025,1)--(-.025,.25) node[midway,left=4pt] {$3/4$};
  \draw[decorate,decoration={brace,mirror,amplitude=3pt},shortwindow] (-.025,.25)--(-.025,0) node[midway,left=4pt] {$1/4$};
  \draw[curveblue,very thick] (0,1)--(.25,1)--(.25,.25)--(.75,.25)--(.75,0)--(1,0);
  \draw[black!70,<->] (.5,.262)--(.5,.988) node[midway,left] {$p_i(\frac12)$};
  \node[longwindow,align=center] at (.77,.63) {$X_i=3$\\[3pt]$9/16$};
  \node[shortwindow] at (.875,.12) {$1/16$};
  \node[shortwindow] at (.52,.123) {$X_i=1$};
  \node[above] at (.5,1.08) {\textbf{Probability of eligibility}};
  \node[below left] at (0,0) {$0$};
  \foreach \a/\b in {.25/{1/4},.5/{1/2},.75/{3/4},1/{1}}
    \draw (\a,0)--(\a,-.014) node[below] {$\b$};
\end{scope}
\end{tikzpicture}
\caption{The left panel shows the acceptance window for each value. The right panel gives each window a height equal to the probability that $X_i$ takes that value. At $t=1/2$, only $3$ qualifies, so the shaded region has height $p_i(1/2)=3/4$.}
\label{fig:views}
\end{figure}
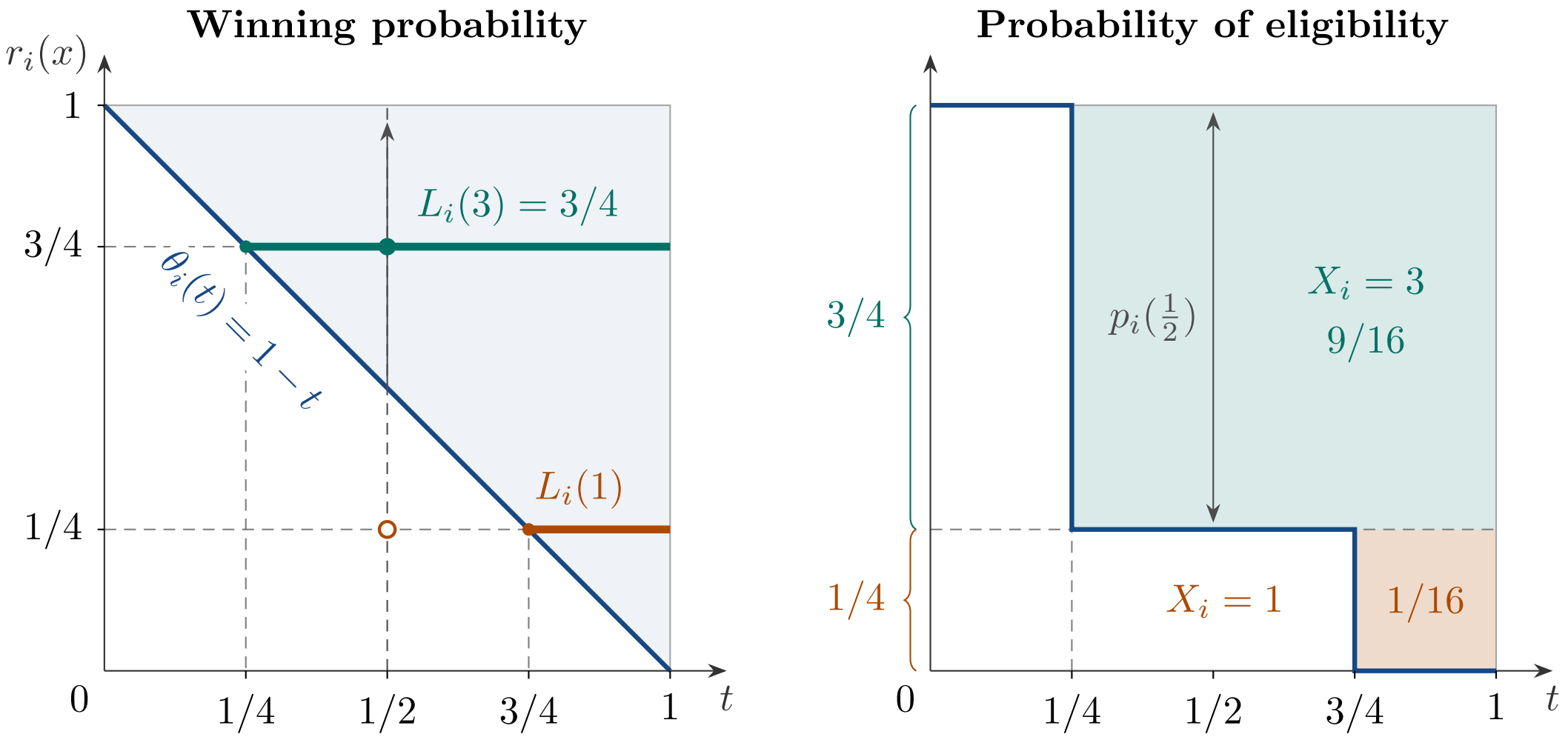

We show how to choose the thresholds in Section~\ref{sec:update}. For now, fix $\theta_i$ and plot the arrival of $X_i$ as the point $(t_i,r_i(X_i))$ in the unit square (Figure~\ref{fig:views}, left). The point is eligible exactly when it lies on or above the curve $y=\theta_i(t)$. We can ask which values qualify at a given time, or when a given value qualifies.

\paragraph{Fix the time.}
At time $t$, read the square vertically. We compare $r_i(X_i)$ with $\theta_i(t)$. The probability that the value qualifies at this time is
\begin{equation*}
 p_i(t)=\Pr\left[r_i\left(X_i\right)\ge\theta_i(t)\right].
\end{equation*}
If $\theta_i(t)>1$, no value qualifies. As time passes, more values can qualify, so $p_i(t)$ is nondecreasing.

\paragraph{Fix the value.}
For $X_i=x$, read the square horizontally at height $r_i(x)$. The curve crosses this level exactly once. Let $L_i(x)$ be the length of the interval to the right of the crossing. Then
\begin{equation}\label{eq:views}
 L_i(x)=1-\theta_i^{-1}\left(r_i(x)\right),\qquad
 r_i(x)\ge\theta_i(t)\quad\Longleftrightarrow\quad t\ge 1-L_i(x).
\end{equation}
We call $[1-L_i(x),1]$ the window for $x$. Since $t_i$ is uniform, $L_i(x)$ also represents the probability that $i$ is eligible given $X_i=x$. Note that a zero-length window contains only time $1$, an event of probability zero.

Now combining the two views, we can compute the probability $P_i(t)$ that $i$ arrives and is eligible by time $t$ in either direction. Write $z^+=\max\{z,0\}$. For a fixed arrival time $s$, $X_i$ is eligible with probability $p_i(s)$. For a fixed $x$, the part of its window up to $t$ has length $(t-1+L_i(x))^+$. Integrating over values or over arrival times gives
\begin{equation}\label{eq:two-integrals}
 P_i(t)=\int_0^t p_i(s)\dd s
 =\E\left[\left(t-1+L_i\left(X_i\right)\right)^+\right],\qquad
 P_i(1)=\E\left[L_i\left(X_i\right)\right].
\end{equation}

We present a toy example here. In Figure~\ref{fig:views}, suppose that $X_i$ takes the value $1$ with probability $1/4$ and the value $3$ with probability $3/4$. Its only rival is uniformly distributed on $[0,4]$, so $r_i(1)=1/4$ and $r_i(3)=3/4$. With $\theta_i(t)=1-t$, the two windows have lengths $L_i(1)=1/4$ and $L_i(3)=3/4$. In the left panel, the area above the threshold curve is $1/2$. This area does not represent $P_i(1)$ because $r_i(X_i)$ takes only two values and is not uniformly distributed on $[0,1]$. In the right panel, we assign each possible realization $x$ of $X_i$ a horizontal band of height $\Pr[X_i=x]$. The bottom quarter corresponds to $X_i=1$ and the upper three quarters to $X_i=3$. We shade the portion of each band within the corresponding acceptance window $[1-L_i(x),1]$. At any time $t$, the height of the shaded region equals $p_i(t)$. By~\eqref{eq:two-integrals}, the shaded area to the left of $t$ equals $P_i(t)$. In particular, the total shaded area is $P_i(1)=\frac14\cdot\frac14+\frac34\cdot\frac34=\frac58$.

\subsection{From eligibility to selection}

Once the thresholds are fixed, whether variable $i$ is eligible depends only on its realized value $X_i$ and its arrival time $t_i$. Since we accept the first eligible arrival, we select $i$ if and only if it is eligible and no other eligible variable arrives before it.

We denote by $S(t)$ the probability that no eligible variable has arrived by time $t$, and by $S_{-i}(t)$ the probability that no eligible variable other than $i$ has arrived by time $t$. Recall that $P_j(t)$ is the probability of the event $\{t_j\leq t,\ r_j(X_j)\geq\theta_j(t_j)\}$. Since $X_1,\ldots,X_n$ are mutually independent and the arrival times are also independent, these events are independent across $j$. Thus,
\begin{equation*}
    S(t)=\prod_{j=1}^n\left(1-P_j(t)\right),\qquad
    S_{-i}(t)=\prod_{j\ne i}\left(1-P_j(t)\right).
\end{equation*}

In particular, $S(1)$ is the probability of accepting nothing. Writing $\tau=1$ on this event and $\tau$ for the acceptance time otherwise, we have
$\E[\tau]=\int_0^1 S(t)\dt$.

Fix $X_i=x$. If $i$ arrives at time $t$ inside its window, we select it precisely
when no rival qualified earlier. Integrating over the uniform arrival time, we have
\begin{equation}\label{eq:select}
 \Pr\left[\text{select }i\mid X_i=x\right]
 =\int_{1-L_i(x)}^1 S_{-i}(t)\dt\le L_i(x).
\end{equation}

Recall that our goal is to choose the window lengths such that the integral in~\eqref{eq:select} equals $q\cdot r_i(x)$ for every $i\in[n]$ and $x\geq 0$. The difficulty is that determining the window length for each variable requires knowing the window lengths of all other variables. This motivates us to design an iterative algorithm.

\subsection{The iterative algorithm}\label{sec:update}

The high-level idea of our algorithm is to iteratively determine the threshold functions. In each round, for every variable $i$, we fix the current thresholds of all other variables and compute a new threshold for $i$ such that the probability of selecting $i$ given $X_i=x$ equals $q\cdot r_i(x)$ for every realization $x$. We then update all thresholds simultaneously and repeat this procedure.

\paragraph{Initialization.}
Observe that for a fixed $q$, the shorter the acceptance windows of the other variables are, the shorter the window required for variable $i$ to achieve its desired selection probability. This suggests starting with empty acceptance windows for all variables and gradually extending them throughout the iterations. Formally, we initialize $\theta_i^{(0)}(t)=+\infty$ for every $i\in[n]$ and $t\in[0,1]$. Consequently, $L_i^{(0)}(x)=0$ for every realization $x$, and $S^{(0)}(t)=1$ for every $t\in[0,1]$.

\paragraph{Updating the thresholds.}
Suppose that in round $k$, we aim to achieve a common factor $q^{(k)}$, whose choice we will explain later. Fix the current acceptance windows of all variables other than $i$. By~\eqref{eq:select}, if the acceptance window for a realization $x$ starts at time $t$, then the probability of selecting $i$ given $X_i=x$ is $\int_t^1 S_{-i}^{(k)}(s)\dd s$. We would like this probability to equal $q^{(k)}\cdot r_i(x)$. Recall that at the beginning of the acceptance window, we have $\theta_i^{(k+1)}(t)=r_i(x)$. This motivates the following update
\begin{equation*}
    \theta_i^{(k+1)}(t)=\frac{1}{q^{(k)}}\cdot\int_t^1 S_{-i}^{(k)}(s)\dd s.
\end{equation*}

\paragraph{Choosing the common factor.}
It remains to determine $q^{(k)}$. Observe that the largest selection probability we can achieve for variable $i$, while fixing the acceptance windows of all other variables, is
\begin{equation*}
    \int_0^1 S_{-i}(t)\dd t\geq\int_0^1 S(t)\dd t=\E[\tau].
\end{equation*}
Since $r_i(x)\leq 1$, any common factor $q\leq\E[\tau]$ allows us to achieve the desired selection probability $q\cdot r_i(x)$ for every realization $x$ when updating each variable individually. This motivates us to seek a fixed point satisfying $q=\E[\tau]$.

On the other hand, at a fixed point, summing the selection probabilities over all variables gives $1-S(1)=\sum_{i=1}^n q\cdot\E[r_i(X_i)]=q$. Combining these two equalities, we obtain $q=\E[\tau]/(\E[\tau]+S(1))$. This suggests computing the common factor in round $k$ using the current acceptance windows.

To summarize, in each round $k$, we compute $q^{(k)}$ and update all threshold functions simultaneously as follows.
\begin{equation}\label{eq:update}
    q^{(k)}=\frac{\int_0^1 S^{(k)}(s)\dd s}{\int_0^1 S^{(k)}(s)\dd s+S^{(k)}(1)},\qquad
    \theta_i^{(k+1)}(t)=\frac{1}{q^{(k)}}\cdot\int_t^1 S_{-i}^{(k)}(s)\dd s.
\end{equation}

Equivalently, by~\eqref{eq:views}, the updated acceptance windows satisfy
\begin{equation}\label{eq:update-L}
    \int_{1-L_i^{(k+1)}(x)}^1 S_{-i}^{(k)}(t)\dt
    =q^{(k)}\cdot r_i(x)\qquad \forall i\in[n],\ x\geq 0.
\end{equation}
Note that the above equality holds with respect to the acceptance windows of all other variables in round $k$. Since we update all variables simultaneously, the actual selection probability in round $k+1$ may be smaller than $q^{(k)}\cdot r_i(x)$. In the next subsection, we show that the iterations converge to a fixed point at which every realization achieves its desired selection probability.

\subsection{Convergence to a fixed point}

\begin{lemma}\label{lem:limit}
The iterative algorithm described in Section~\ref{sec:update} is well-defined and converges to a fixed point satisfying~\eqref{eq:balance}. More precisely, we have the following properties.
\begin{enumerate}
    \item  For every $k\geq 1$ and $i\in[n]$, the threshold function $\theta_i^{(k)}(t)$ is continuous and strictly decreasing in $t$, with $\theta_i^{(k)}(0)\geq 1$ and $\theta_i^{(k)}(1)=0$.

    \item  For every $k\geq 0$, $i\in[n]$ and $t\in[0,1]$, we have $\theta_i^{(k+1)}(t)\leq\theta_i^{(k)}(t)$ and $q^{(k+1)}\geq q^{(k)}$.

    \item For every $i\in[n]$, the sequence of threshold functions $\{\theta_i^{(k)}\}_{k\geq 1}$ converges uniformly to a threshold function $\theta_i$. Moreover, there exists a common factor $q^*\in(0,1)$ such that
    \begin{equation*}
        \lim_{k\to\infty}q^{(k)}=q^*=\lim_{k\to\infty}\int_0^1 S^{(k)}(t)\dt.
    \end{equation*}
    The algorithm using the limiting threshold functions $\theta_1,\ldots,\theta_n$ satisfies~\eqref{eq:balance}.
\end{enumerate}
\end{lemma}

\begin{proof}
The proof consists of two parts: the first part proves the first two properties and the second one proves the third property.

\paragraph{Proving Properties $1$ and $2$.} We prove the first two properties simultaneously by induction on $k$. Throughout the induction, we maintain the following two additional properties:
\begin{equation*}
    S^{(k)}(1)>0,\qquad q^{(k)}\leq\int_0^1 S^{(k)}(t)\dt.
\end{equation*}

Both inequalities hold for $k=0$ since $S^{(0)}(t)=1$ and $q^{(0)}=1/2$. Suppose that the induction hypothesis holds up to round $k$.

Since $S_{-i}^{(k)}(t)\geq S^{(k)}(t)\geq S^{(k)}(1)>0$, it follows from~\eqref{eq:update} that $\theta_i^{(k+1)}$ is continuous and strictly decreasing, $\theta_i^{(k+1)}(1)=0$ and
\begin{equation*}
    \theta_i^{(k+1)}(0)=\frac{1}{q^{(k)}}\int_0^1 S_{-i}^{(k)}(t)\dt
    \geq\frac{1}{q^{(k)}}\int_0^1 S^{(k)}(t)\dt\geq 1.
\end{equation*}

We next show that $\theta_i^{(k+1)}(t)\leq\theta_i^{(k)}(t)$. This holds trivially for $k=0$. For $k\geq 1$, the induction hypothesis gives $S_{-i}^{(k)}(t)\leq S_{-i}^{(k-1)}(t)$ and $q^{(k)}\geq q^{(k-1)}$. Thus, by~\eqref{eq:update},
\begin{equation*}
    \theta_i^{(k+1)}(t)=\frac{1}{q^{(k)}}\int_t^1 S_{-i}^{(k)}(s)\dd s
    \leq\frac{1}{q^{(k-1)}}\int_t^1 S_{-i}^{(k-1)}(s)\dd s=\theta_i^{(k)}(t).
\end{equation*} 
Consequently, $L_i^{(k+1)}(x)\geq L_i^{(k)}(x)$ for every $i\in[n]$ and $x\geq 0$.

Since $S_{-i}^{(k+1)}(t)\leq S_{-i}^{(k)}(t)$, by~\eqref{eq:select} and~\eqref{eq:update-L}, we have
\begin{align*}
    1-S^{(k+1)}(1)
    =\sum_{i=1}^n\E\left[\int_{1-L_i^{(k+1)}(X_i)}^1 S_{-i}^{(k+1)}(t)\dt\right]
    \leq\sum_{i=1}^n q^{(k)}\cdot\E[r_i(X_i)]=q^{(k)}<1.
\end{align*}
Thus, $S^{(k+1)}(1)>0$.

To prove that $q^{(k+1)}\geq q^{(k)}$, observe that
\begin{equation}\label{eq:ratio}
    \frac{1-P_i(t)}{1-P_i(1)}
    =1+\frac{P_i(1)-P_i(t)}{1-P_i(1)}
    =1+\frac{\E[\min\{L_i(X_i),1-t\}]}{1-\E[L_i(X_i)]},
\end{equation}
where the last equality follows from~\eqref{eq:two-integrals}. As the acceptance windows expand, the numerator of the last fraction increases weakly while the denominator decreases weakly. Taking the product over all variables in~\eqref{eq:ratio}, we obtain
\begin{equation*}
    \frac{S^{(k+1)}(t)}{S^{(k+1)}(1)}
    =\prod_{i=1}^n\frac{1-P_i^{(k+1)}(t)}{1-P_i^{(k+1)}(1)}
    \geq\prod_{i=1}^n\frac{1-P_i^{(k)}(t)}{1-P_i^{(k)}(1)}
    =\frac{S^{(k)}(t)}{S^{(k)}(1)}.
\end{equation*}
Integrating over $t$ and applying~\eqref{eq:update}, we have $\frac{q^{(k+1)}}{1-q^{(k+1)}} \geq\frac{q^{(k)}}{1-q^{(k)}}$, which implies $q^{(k+1)}\geq q^{(k)}$.
Rearranging~\eqref{eq:update}, we have
\begin{equation*}
    \int_0^1 S^{(k+1)}(t)\dt
    =q^{(k+1)}\cdot\frac{S^{(k+1)}(1)}{1-q^{(k+1)}}
    \geq q^{(k+1)}.
\end{equation*}
This completes the induction.

\paragraph{Proving Property 3.} We now prove the third property. Let $q^*$ and $L_i(x)$ be the respective limits of the bounded nondecreasing sequences $\{q^{(k)}\}$ and $\{L_i^{(k)}(x)\}$. By~\eqref{eq:two-integrals} and the dominated convergence theorem,
\begin{equation*}
    \sup_{t\in[0,1]}\left|P_i^{(k)}(t)-P_i(t)\right|
    \leq\E\left[L_i(X_i)-L_i^{(k)}(X_i)\right]\to 0.
\end{equation*}

Taking finite products, we obtain that $S^{(k)}(t)$ and $S^{(k)}_{-i}(t)$ converge uniformly:
\begin{equation*}
    S^{(k)}(t)\to S(t):=\prod_{j=1}^n(1-P_j(t)),\qquad
    S_{-i}^{(k)}(t)\to S_{-i}(t):=\prod_{j\ne i}(1-P_j(t)).
\end{equation*}
The integral in the update for $\theta_i^{(k+1)}$ converges uniformly in $t$ since
\begin{equation*}
    \left|\int_t^1 S_{-i}^{(k)}(s)\dd s-\int_t^1 S_{-i}(s)\dd s\right|
    \leq\int_0^1\left|S_{-i}^{(k)}(s)-S_{-i}(s)\right|\dd s\to 0.
\end{equation*}
Since $q^{(k)}\to q^*\geq 1/2$, dividing by $q^{(k)}$ in~\eqref{eq:update} preserves uniform convergence. We denote the limit of $\theta_i^{(k+1)}$ by $\theta_i$.

Taking limits in~\eqref{eq:update} and~\eqref{eq:update-L}, we obtain
\begin{equation}\label{eq:limit}
    \theta_i(t)=\frac{1}{q^*}\int_t^1 S_{-i}(s)\dd s,\qquad
    \int_{1-L_i(x)}^1 S_{-i}(t)\dt=q^*\cdot r_i(x).
\end{equation}

Taking expectations in the second equality and summing over all variables yields $1-S(1)=q^*$. Moreover, $q^*\leq\int_0^1 S(t)\dt<1$, where the strict inequality holds by $S(1)=1-q^*<1$. Taking limits in~\eqref{eq:update}, we have $\frac{q^*}{1-q^*}=\frac{\int_0^1 S(t)\dt}{S(1)}$, which implies $\E[\tau]=\int_0^1 S(t)\dt=q^*$. Finally, since $S_{-i}(t)\geq S(1)>0$, the limiting thresholds are strictly decreasing and induce exactly the acceptance windows in~\eqref{eq:limit}. This completes the proof.
\end{proof}

\subsection{Uniqueness and dependence on the winning probabilities}

In the previous subsection, we proved the existence of a solution to~\eqref{eq:balance}. We now show that the factor $q^*$ is unique among all such solutions. To this end, consider any collection of deterministic window lengths $\bar L_i(x)$ satisfying~\eqref{eq:balance} with factor $a$. Denote the corresponding survival probabilities by $\bar S(t)$ and $\bar S_{-i}(t)$. By~\eqref{eq:balance}, $1-\bar S(1)=a\cdot\sum_i\E[r_i(X_i)]=a=\int_0^1\bar S(t)\dt$. Continuity of $\bar S$ rules out $a=1$, which would require both $\bar S\equiv 1$ and $\bar S(1)=0$.

Recall from Lemma~\ref{lem:limit} that both $q^{(k)}$ and $\int_0^1 S^{(k)}(t)\dt$ converge to $q^*$. To show that $a=q^*$, it therefore suffices to prove that
\begin{equation*}
    q^{(k)}\leq a=\int_0^1\bar S(t)\dt\leq\int_0^1 S^{(k)}(t)\dt.
\end{equation*}
We prove by induction on $k$ that for every $i\in[n]$ and $t\in[0,1]$,
\begin{equation*}
    q^{(k)}\leq a,\qquad S^{(k)}(t)\geq\bar S(t),\qquad S_{-i}^{(k)}(t)\geq\bar S_{-i}(t).
\end{equation*}

For $k=0$, we have $S^{(0)}(t)=S_{-i}^{(0)}(t)=1$. Moreover, since $a=\int_0^1\bar S(t)\dt\geq\bar S(1)=1-a$, we have $q^{(0)}=1/2\leq a$.

Suppose that the induction hypothesis holds in round $k$. By~\eqref{eq:select} and~\eqref{eq:update-L}, we have
\begin{align*}
    \int_{1-\bar L_i(X_i)}^1 S_{-i}^{(k)}(t)\dt
    \geq\int_{1-\bar L_i(X_i)}^1\bar S_{-i}(t)\dt
    =a\cdot r_i(X_i)\geq q^{(k)}\cdot r_i(X_i)
    =\int_{1-L_i^{(k+1)}(X_i)}^1 S_{-i}^{(k)}(t)\dt.
\end{align*}
Thus, we have $L_i^{(k+1)}(X_i)\leq\bar L_i(X_i)$, which implies $S^{(k+1)}(t)\geq\bar S(t)$ and $S_{-i}^{(k+1)}(t)\geq\bar S_{-i}(t)$.

Finally, applying~\eqref{eq:ratio} as in Lemma~\ref{lem:limit}, we obtain
\begin{equation*}
    \frac{q^{(k+1)}}{1-q^{(k+1)}}
    =\int_0^1\frac{S^{(k+1)}(t)}{S^{(k+1)}(1)}\dt
    \leq\int_0^1\frac{\bar S(t)}{\bar S(1)}\dt
    =\frac{a}{1-a},
\end{equation*}
which implies $q^{(k+1)}\leq a$. This completes the induction and hence proves $a=q^*$, which yields the uniqueness of $q^*$.

In Section~\ref{sec:lower}, we will continuously vary an instance to obtain one whose factor is exactly a prescribed value. Thus, we first establish the continuity of $q^*$ with respect to the winning probabilities here.

\begin{lemma}\label{lem:continuity}
The factor $q^*$ depends only on the distributions of the winning probabilities $r_i(X_i)$. Moreover, consider a sequence of instances $\{\mathcal I_m\}_{m\geq 1}$ and an instance $\mathcal I$, each consisting of $n$ variables. Denote their corresponding factors by $q_m^*$ and $q^*$, respectively. If the winning probabilities can be coupled such that for all $i \in [n]$, we have $\lim_{m\to\infty}r_{i,m}(X_{i,m})=r_i(X_i),$ then $\lim_{m\to\infty}q_m^*=q^*$.
\end{lemma}
\begin{proof}
The first statement follows directly from~\eqref{eq:update} and~\eqref{eq:update-L}, since each update depends on $X_i$ only through $r_i(X_i)$. To prove the second statement, fix such a coupling. We use the subscript $m$ for quantities associated with $\mathcal I_m$ and omit it for $\mathcal I$. We prove by induction on $k$ that whenever the coupled winning probabilities converge, $L_{i,m}^{(k)}(X_{i,m})\to L_i^{(k)}(X_i)$ for every $i$ as $m\to\infty$.

For $k=0$, all window lengths are zero. Suppose that the claim holds in round $k$. As in Lemma~\ref{lem:limit}, dominated convergence gives $P_{i,m}^{(k)}\to P_i^{(k)},S_m^{(k)}\to S^{(k)}$, and $S_{-i,m}^{(k)}\to S_{-i}^{(k)}$ uniformly on $[0,1]$ as $m\to\infty$. By~\eqref{eq:update}, $q_m^{(k)}\to q^{(k)}$ and $\theta_{i,m}^{(k+1)}\to\theta_i^{(k+1)}$ uniformly on $[0,1]$. By~\eqref{eq:views}, every subsequential limit $\ell$ of $L_{i,m}^{(k+1)}(X_{i,m})$ satisfies $\theta_i^{(k+1)}(1-\ell)=r_i(X_i)$. Since $\theta_i^{(k+1)}$ is strictly decreasing, the only solution is $\ell=L_i^{(k+1)}(X_i)$. The lengths lie in $[0,1]$, so the entire sequence converges.

For each fixed $k$, Lemma~\ref{lem:limit} gives $q_m^{(k)}\leq q_m^*\leq\int_0^1 S_m^{(k)}(t)\dt$. Letting $m\to\infty$, we obtain $q^{(k)}\leq\liminf_{m\to\infty}q_m^*\leq\limsup_{m\to\infty}q_m^*\leq\int_0^1 S^{(k)}(t)\dt$, where both bounds refer to the limiting instance. Letting $k\to\infty$, we obtain $q_m^*\to q^*$.
\end{proof}

\subsection{Stopping after finitely many updates}\label{stop}

We now show how to obtain an expected reward of at least $q^*\cdot\E[X^*]$ after finitely many updates, assuming we can evaluate the probabilities, integrals and comparisons in each update exactly. Recall from Lemma~\ref{lem:limit} that we have $q^{(k)}\leq q^*\leq \int_0^1 S^{(k)}(t)\dt$. Thus it suffices to achieve $\Pr[\text{select }i\mid X_i]\geq \int_0^1 S^{(k)}(t)\dt\cdot r_i(X_i)$ for every $i$.

Since the windows of other variables may expand when we update all thresholds simultaneously, we compute the threshold for $i$ assuming that all other windows start $\delta_k$ earlier than in round $k+1$. For example, suppose that a realization of $X_2$ has window $[0.5,1]$ in round $k+1$. We assume its window is $[0.3,1]$ when computing the threshold for variable $1$. If its actual window turns out to be $[0.4,1]$, then variable $1$ faces less competition than we assumed. More generally, as long as every actual window is contained in its assumed window, the probability of selecting each variable is at least as large as we computed.

How far can we move the start of each window to the left? We omit variables with $\E[r_i(X_i)]=0$, whose windows always have length zero. For each remaining $i$, we have $P_i(1)\geq q^*\cdot\E[r_i(X_i)]>0$ at the fixed point by~\eqref{eq:balance}. Since $S_{-i}^{(k)}\geq S_{-i}$ and $q^{(k)}\leq q^*=\int_0^1 S(t)\dt$, we obtain a positive lower bound independent of $k$ by setting
\begin{equation*}
    \delta_k:=\min_i\left\{\int_0^1 S_{-i}^{(k)}(t)\dt-q^{(k)}\right\}
    \geq\min_i\int_0^1\left(S_{-i}(t)-S(t)\right)\dt
    =\min_i\int_0^1 P_i(t)S_{-i}(t)\dt>0.
\end{equation*}

We can move the start of every window $\delta_k$ earlier. Indeed, since $S_{-i}^{(k)}\leq 1$, we have $\int_{\delta_k}^1 S_{-i}^{(k)}(t)\dt\geq\int_0^1 S_{-i}^{(k)}(t)\dt-\delta_k\geq q^{(k)}$. Thus $\theta_i^{(k+1)}(\delta_k)\geq 1$ by~\eqref{eq:update}, so every window starts at or after $\delta_k$. We extend each window to length $L_i^{(k+1)}(x)+\delta_k$ and denote the corresponding probabilities by $\widetilde P_i$ and $\widetilde S_{-i}$. For $t\leq 1-\delta_k$, by~\eqref{eq:two-integrals} we have
\begin{equation*}
    \widetilde P_i(t)=P_i^{(k+1)}(t+\delta_k),\qquad
    \widetilde S_{-i}(t)=S_{-i}^{(k+1)}(t+\delta_k).
\end{equation*}

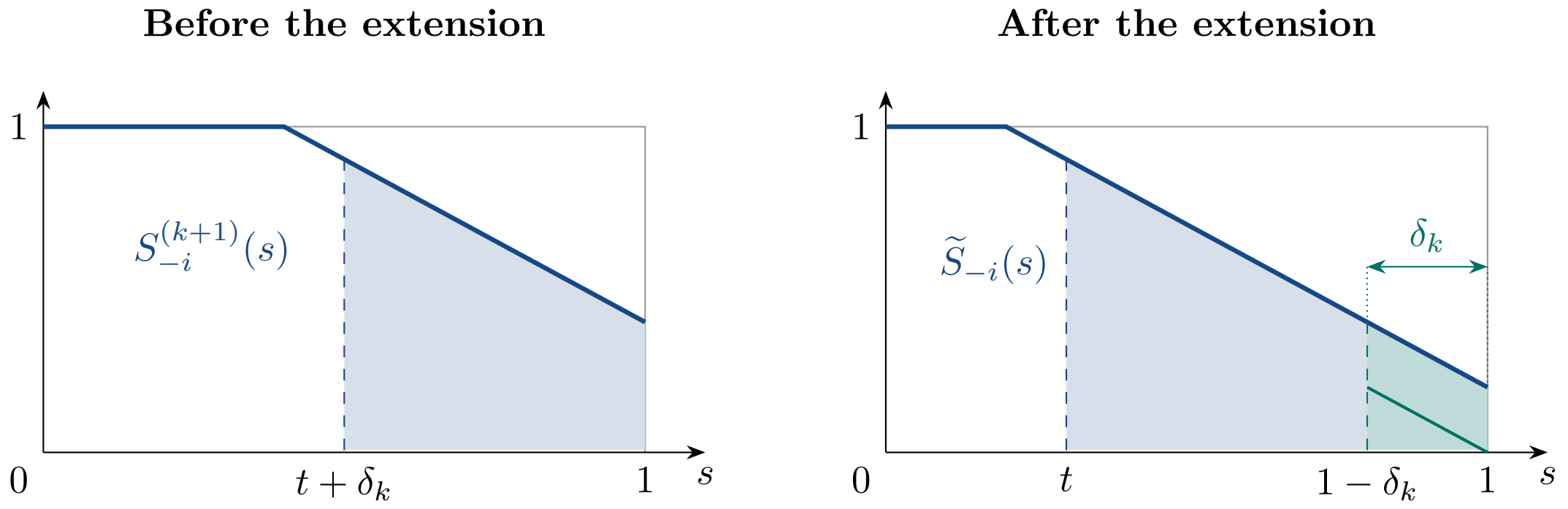
\begin{figure}[htbp]
\centering
\begin{tikzpicture}[x=5.45cm,y=2.95cm,>=Stealth,font=\small]
 \foreach \off in {0,1.4}{
   \begin{scope}[shift={(\off,0)}]
    \draw[black!40,thin] (0,1)--(1,1)--(1,0);
    \draw[->] (0,0)--(1.1,0) node[below] {$s$};
    \draw[->] (0,0)--(0,1.11);
    \node[left] at (0,1) {$1$};
    \node[below left] at (0,0) {$0$};
    \node[below] at (1,0) {$1$};
   \end{scope}
 }
 \fill[curveblue!17] (.5,.008)--(.5,.9)--(1,.4)--(1,.008)--cycle;
 \draw[very thick,curveblue] (0,1)--(.4,1)--(1,.4);
 \draw[curveblue,dashed] (.5,.9)--(.5,0) node[below,black] {$t+\delta_k$};
 \node at (.5,1.32) {\textbf{Before the extension}};
 \node[curveblue] at (.28,.63) {$S_{-i}^{(k+1)}(s)$};
 \begin{scope}[shift={(1.4,0)}]
   \fill[curveblue!17] (.3,.008)--(.3,.9)--(.8,.4)--(.8,.008)--cycle;
   \fill[longwindow!25] (.8,.008)--(.8,.4)--(1,.2)--(1,.008)--cycle;
   \draw[very thick,curveblue] (0,1)--(.2,1)--(1,.2);
   \draw[curveblue,dashed] (.3,.9)--(.3,0) node[below,black] {$t$};
   \draw[longwindow,dashed] (.8,.4)--(.8,0) node[below,black] {$1-\delta_k$};
   \draw[longwindow,thick] (.8,.2)--(1,0);
   \node[curveblue] at (.18,.59) {$\widetilde S_{-i}(s)$};
   \node at (.5,1.32) {\textbf{After the extension}};
   \draw[longwindow,<->] (.8,.57)--(1,.57) node[midway,above] {$\delta_k$};
   \draw[longwindow,densely dotted] (.8,.57)--(.8,.4) (1,.57)--(1,.2);
 \end{scope}
\end{tikzpicture}
\caption{Moving the start of each window $\delta_k$ earlier preserves the blue area. The green area is $\int_0^1 S^{(k)}(t)\dt\cdot\widehat\theta_i(1-\delta_k)$. With two variables, it contains the triangle under $1-s$.}
\label{fig:shift}
\end{figure}

\paragraph{When to stop.}
Set $\widehat\theta_i(t)=\frac{1}{\int_0^1 S^{(k)}(u)\dd u}\cdot\int_t^1\widetilde S_{-i}(s)\dd s$. Since every extended window contains $[1-\delta_k,1]$, it suffices to check that $\widehat\theta_i(t)\geq\theta_i^{(k+1)}(t+\delta_k)$ for $t\leq 1-\delta_k$. Splitting the integral at $1-\delta_k$ and substituting $u=s+\delta_k$ in the first integral, we obtain the first equality below. The second equality follows by adding and subtracting $\theta_i^{(k+1)}(t+\delta_k)$ and applying~\eqref{eq:update}.
\begin{align*}
    \widehat\theta_i(t)
    &=\frac{1}{\int_0^1 S^{(k)}(u)\dd u}\int_{t+\delta_k}^1 S_{-i}^{(k+1)}(s)\dd s+\widehat\theta_i(1-\delta_k)\\
    &=\theta_i^{(k+1)}(t+\delta_k)+\widehat\theta_i(1-\delta_k)-\int_{t+\delta_k}^1
    \left(\frac{S_{-i}^{(k)}(s)}{q^{(k)}}-\frac{S_{-i}^{(k+1)}(s)}{\int_0^1 S^{(k)}(u)\dd u}\right)\dd s.
\end{align*}
The first equality has a geometric interpretation, as illustrated in Figure~\ref{fig:shift}. Extending the windows preserves the blue area and introduces an additional green area.

To determine when to stop, we now consider the second equality. Since $S_{-i}^{(k)}\geq S_{-i}^{(k+1)}$ and $q^{(k)}\leq\int_0^1 S^{(k)}(u)\dd u$, the integrand in the last integral is nonnegative. Thus, $\widehat\theta_i(t)-\theta_i^{(k+1)}(t+\delta_k)$ attains its minimum at $t=0$. We stop and use the thresholds $\widehat\theta_i$ if $\widehat\theta_i(0)\geq\theta_i^{(k+1)}(\delta_k)$ for every $i$. Otherwise, we continue with the unextended windows of round $k+1$.

When we stop, $\widehat\theta_i(0)\geq 1$ and $\widehat\theta_i(1)=0$. Since all other variables arrive after $t$ with probability $(1-t)^{n-1}$, we have $\widetilde S_{-i}(t)\geq(1-t)^{n-1}>0$ for every $t<1$. By the same argument as in Lemma~\ref{lem:limit}, $\widehat\theta_i$ is continuous and strictly decreasing. Since $\widehat\theta_i(t)-\theta_i^{(k+1)}(t+\delta_k)$ attains its minimum at $t=0$, the stopping condition implies that $\widehat\theta_i(t)\geq\theta_i^{(k+1)}(t+\delta_k)$ for all $t\in[0,1-\delta_k]$.

Thus, every acceptance window induced by $\widehat\theta_i$ is contained in the corresponding extended window, which implies $\widehat S_{-i}(t)\geq\widetilde S_{-i}(t)$. If the window for $x$ under $\widehat\theta_i$ starts at $t$, then by~\eqref{eq:select},
\begin{equation*}
    \Pr[\text{select }i\mid X_i=x]=\int_t^1\widehat S_{-i}(s)\dd s\geq\int_t^1\widetilde S_{-i}(s)\dd s
    =\int_0^1 S^{(k)}(t)\dt\cdot\widehat\theta_i(t)=\int_0^1 S^{(k)}(t)\dt\cdot r_i(x).
\end{equation*}

\paragraph{Why we eventually stop.}
In the expression for $\widehat\theta_i(t)$, the last integral tends to zero since both fractions converge uniformly to $S_{-i}/q^*$ by Lemma~\ref{lem:limit}. On the other hand,
\begin{equation*}
    \widehat\theta_i(1-\delta_k)=\frac{1}{\int_0^1 S^{(k)}(u)\dd u}\int_{1-\delta_k}^1\widetilde S_{-i}(t)\dt
    \geq\int_{1-\delta_k}^1(1-t)^{n-1}\dt=\frac{\delta_k^n}{n}.
\end{equation*}
Since $\delta_k$ is bounded away from zero, the stopping condition holds for all $i$ simultaneously after finitely many updates.

\subsection{Fixed-point properties used in the lower bound}
\label{sec:summary}

We now return to the fixed point established in Lemma~\ref{lem:limit} and summarize the properties that we will use in Section~\ref{sec:lower}.

Recall that $\E[\ALG]=q^*\cdot\E[X^*]$. Thus, to establish a competitive ratio of $\gamma$, it suffices to show that $q^*\geq\gamma$ for every instance. By~\eqref{eq:balance}, both the probability of selecting a variable and the expected stopping time equal $q^*$. That is,
\begin{equation*}
    q^*=1-S(1)=\int_0^1 S(t)\dt\in(0,1).
\end{equation*}

Moreover, by~\eqref{eq:limit}, for every $i\in[n]$ and $t\in[0,1]$, we have
\begin{equation*}
    q^*\cdot\theta_i(t)=\int_t^1 S_{-i}(s)\dd s,\qquad
    q^*\cdot\theta_i'(t)=-S_{-i}(t).
\end{equation*}
Since $0<S(1)\leq S(t)\leq S_{-i}(t)\leq 1$, each $\theta_i$ is strictly decreasing with $\theta_i(1)=0$ and $1\leq\theta_i(0)\leq 1/q^*$. Combining~\eqref{eq:views} and~\eqref{eq:select}, we obtain
\begin{equation*}
    \Pr[\text{select }i\mid X_i=x]
    =\int_{1-L_i(x)}^1 S_{-i}(t)\dt
    =q^*\cdot\theta_i(1-L_i(x))
    =q^*\cdot r_i(x).
\end{equation*}

Finally, by Lemma~\ref{lem:continuity}, $q^*$ depends only on the distributions of the winning probabilities $r_i(X_i)$. For fixed $n$, convergence of the winning probabilities under the coupling specified in Lemma~\ref{lem:continuity} implies convergence of the corresponding factors. Furthermore, adding a variable that never wins leaves $q^*$ unchanged provided that the original winning probabilities remain unchanged, since its acceptance window has length zero in every round.

\section{The lower bound}\label{sec:lower}

By Section~\ref{sec:summary}, the fixed-point algorithm achieves a competitive ratio of
\begin{equation*}
 \frac{\E\left[\ALG\right]}{\E\left[X^*\right]}
 = q^* = 1-S\left(1\right) = \int_0^1 S(t)\dt.
\end{equation*}
We first prove $q^*>1/\sqrt{2}>0.707$ analytically. We then strengthen one step
of the proof to obtain $q^*>0.722101$ with computer assistance.

\paragraph{Our Analysis Framework.}
Fix a target $0<\gamma<\sqrt{3}-1$. 
We first show (in Lemma~\ref{lem:equality}) that if $q^* \leq \gamma$, then there must exist an instance for which $q^* = \gamma$.
This allows us to focus on the instance with $q^*=\gamma$ and derive a contradiction.
To achieve the goal, we assign a score $\Ri$ to each variable $i$ and prove two statements.
\begin{enumerate}
 \item The scores sum to zero, and $\Ri=0$ whenever $P_i(1)=0$
 (Section~\ref{sec:balance}).
 \item For each $i$ with $P_i(1)>0$, we have $\Ri > 0$.
\end{enumerate}
These statements contradict each other because $S(1)=1-\gamma<1$ implies that
some $P_i(1)>0$.
The second statement is the main difficulty. We fix $i$ and keep the other variables unchanged. 
The score $\Ri$ depends (non-linearly) on $p_i(t)$ (which describes variable $i$'s eligibility) and is hard to characterize.
We thus reduce (in Section~\ref{sec:one-window}) the problem to bounding a score $W_\ell$ for a single window of length $\ell$. 
In particular, $W_\ell$ depends only on $P_i(1) = \int_0^1 p_i(t) \dt$, and is much easier to lower bound.
In Section~\ref{sec:analytical}, we prove that $W_\ell>0$ for every $\ell\in(0,1]$, establishing the competitive ratio of $1/\sqrt{2}$.
Sections~\ref{sec:area} and~\ref{sec:07221} give the stronger guarantee.

\begin{lemma}
\label{lem:equality}
Let $0<\gamma<\sqrt{3}-1\approx 0.732$. If there exists an instance with $q^*\le\gamma$,
then there exists an instance with $q^*=\gamma$.
\end{lemma}
\begin{proof}
Replace each $X_i$ by $X_i/(1+X_i)$. This strictly increasing transformation
preserves all comparisons, including ties. Hence it preserves the winning
probabilities and $q^*$. We may therefore assume that $X_i\in[0,1)$ for all $i$.

Add an independent variable $X_{n+1}$ that equals $2$ with probability $\alpha$
and $0$ otherwise, with last priority in ties. The new variable wins exactly
when it equals $2$. Each original variable wins exactly when it won before
and $X_{n+1}=0$. The conditional winning probabilities thus become
\begin{equation*}
 \left(1-\alpha\right)\cdot r_1\left(X_1\right),\ \ldots,\
 \left(1-\alpha\right)\cdot r_n\left(X_n\right),\ X_{n+1}/2.
\end{equation*}
Write $q^*(\alpha)$ for the resulting factor. To see that it is continuous,
use one independent $U\sim\mathrm{Unif}[0,1]$ and set
$X_{n+1}=2\cdot\1_{\{U\le\alpha\}}$ for all $\alpha$. At any fixed $\alpha$,
we have $U\ne\alpha$ almost surely. Hence all the displayed probabilities
converge almost surely as the parameter tends to $\alpha$, and
Section~\ref{sec:summary} gives continuity.
At $\alpha=0$, the new variable never wins, so $q^*(0)=q^*\le\gamma$.
At $\alpha=1$, only the new variable has a window of positive length.
Its selection probability $q^*(1)$ equals the length of this window.
Thus $S(t)=1-(t-1+q^*(1))^+$, and the fixed-point relation
$q^*(1)=\int_0^1 S(t)\dt$ gives $q^*(1)=\sqrt{3}-1>\gamma$.
The intermediate value theorem now gives the claim.
\end{proof}

\subsection{Scores that sum to zero}\label{sec:balance}

Suppose $q^*=\gamma$. We choose a constant $\kappa>0$, a continuous function
$\psi$ on $[1-\gamma,1]$ and a polynomial $\phi$. We use the same choices
for every variable. The coefficient $\kappa$ weights the logarithm of the
probability that $i$ is ineligible. The function $\psi$ weights the survival
probability at selection, and $\phi$ lets us use the threshold relation
from Section~\ref{sec:summary}. We choose $c$ to make the scores sum to zero.

For each $i\in[n]$, define
\begin{align*}
 \Ri :={}&-\kappa\cdot\log\left(1-P_i\left(1\right)\right)
 +\int_0^1 p_i(t)\cdot S_{-i}(t)\cdot\left(\psi\left(S(t)\right)-\gamma\cdot\left(1-t\right)+c\right)\dt\\
 &+\int_0^1 S_{-i}(t)\cdot\left(\left(1-p_i(t)\right)\cdot
 \phi\left(\left(1-p_i(t)\right)\cdot\theta_i(t)\right)-\phi\left(\theta_i(t)\right)\right)\dt.
\end{align*}
For $P_i(1)>0$, dividing the logarithmic term by $P_i(1)$ gives $\kappa\cdot G(P_i(1))$,
where $G(y):=-\log(1-y)/y$ for $0<y<1$ and $G(0):=1$. We set
\begin{equation*}
 c:=1-\gamma-\kappa\cdot G(\gamma)
 -\frac{1}{\gamma}\cdot\int_{1-\gamma}^1\psi(s)\,\dd s+\int_0^1\phi(x)\dx.
\end{equation*}

\begin{lemma}
\label{lem:balance}
For every choice of $\kappa,\psi,\phi$ as above, we have
\begin{equation*}
 \sum_{i=1}^n \Ri=0,
 \quad \text{ and }\quad
 P_i\left(1\right)=0\implies \Ri=0.
\end{equation*}
\end{lemma}
\begin{proof}
If $P_i(1)=0$, then $p_i(t)=0$ almost everywhere, so $\Ri = 0$.
We now sum the three terms over all variables.
Since $\prod_{i=1}^n(1-P_i(1))=S(1)=1-\gamma$, the logarithmic terms sum to
$-\kappa\cdot\log(1-\gamma)$. For the first integral, we use
$-S'(t)=\sum_{i=1}^n p_i(t)\cdot S_{-i}(t)$ almost everywhere to obtain
\begin{align*}
 \sum_{i=1}^n\int_0^1 p_i(t)\cdot S_{-i}(t)\cdot\left(\psi\left(S(t)\right)+c\right)\dt
 &=\int_{1-\gamma}^1\psi(s)\,\dd s+c\cdot\gamma,\\
 \sum_{i=1}^n\int_0^1 p_i(t)\cdot S_{-i}(t)\cdot\left(1-t\right)\dt
 &=\E\left[1-\tau\right]=1-\gamma.
\end{align*}
The second line counts the time remaining after selection. If no variable is
selected, then $\tau=1$ and the contribution is zero.
For the last integral, we show that every polynomial $\phi$ satisfies
\begin{equation}\label{eq:poly-id}
 \sum_{i=1}^n\int_0^1 S_{-i}(t)\cdot
 \left(\phi\left(\theta_i(t)\right)-\left(1-p_i(t)\right)\cdot
 \phi\left(\left(1-p_i(t)\right)\cdot\theta_i(t)\right)\right)\dt
 =\gamma\cdot\int_0^1\phi(x)\dx.
\end{equation}
By linearity, it suffices to consider $\phi(x)=x^{k-1}$ for an integer $k\ge1$.
The expression in brackets then becomes
$\left(\theta_i(t)\right)^{k-1}\cdot(1-(1-p_i(t))^k)$. The factor $1-(1-p_i(t))^k$ is the
probability that at least one of $k$ independent copies of $i$ qualifies at
time $t$.

Take $k$ independent copies of the entire instance and let
$M_i=\max_{1\le h\le k}\left\{X_{i,h}\right\}$ be the largest value of $i$
across these copies. Conditional on the $k$ values of $i$, the probability
that $M_i$ beats all rivals in all copies is $r_i(M_i)^k$, by independence.
Exactly one index wins, with ties broken by smallest index. Hence
$\sum_{i=1}^n\E[r_i(M_i)^k]=1$. By monotonicity of $r_i$, we also have
\begin{equation*}
 \Pr\left(r_i\left(M_i\right)\ge\theta_i(t)\right)
 =1-\left(1-p_i(t)\right)^k.
\end{equation*}
Substitute $x=\theta_i(t)$ and use $\gamma\cdot\theta_i'(t)=-S_{-i}(t)$,
$\theta_i(1)=0$ and $r_i(M_i)\le1\le\theta_i(0)$. We obtain
\begin{align*}
 &\sum_{i=1}^n\int_0^1 S_{-i}(t)\cdot\left(\theta_i(t)\right)^{k-1}\cdot
 \left(1-\left(1-p_i(t)\right)^k\right)\dt\\
 &\qquad=\gamma\cdot\sum_{i=1}^n\int_0^1 x^{k-1}\cdot\Pr\left(r_i\left(M_i\right)\ge x\right)\dx
 =\frac{\gamma}{k}\cdot\sum_{i=1}^n\E\left[r_i\left(M_i\right)^k\right]
 =\frac{\gamma}{k}.
\end{align*}
This proves~\eqref{eq:poly-id}. Combining the terms and using our choice of $c$
gives $\sum_{i=1}^n\Ri=0$.
\end{proof}

\subsection{Bounding the score by averaging over window lengths}
\label{sec:one-window}

Fix $i$ with $P_i(1)>0$. Throughout the analysis of this variable, write
$y:=P_i(1)$. We have $y\le\gamma$ because $1-y\ge S(1)=1-\gamma$.
Our goal is to lower bound $\Ri/y$ while keeping $S_{-i}(t)$ and hence $\theta_i(t)$
fixed for every $t$.

\paragraph{What we need from a single window.}
Let $\ell$ have the conditional distribution of $L_i(X_i)$ given that $t_i\ge 1-L_i(X_i)$, an event of probability $y$. Thus $\ell$ is the length of the window of $i$ conditional on its being eligible. 
For a fixed length $\ell\in(0,1]$, write $t=1-\ell\cdot u$ and measure time backward from $1$ to $1-\ell$.
This correspond to growing $u$ from $0$ to $1$. 
We use $f$ for the rival survival probability on
this time scale and $z$ for its average. Both depend on the window length.
\begin{align*}
 f(u)&:=S_{-i}\left(1-\ell\cdot u\right)
 \qquad \forall u\in\left[0,1\right],\\
 z&:=\int_0^1 f(u)\du
 =\frac{1}{\ell}\cdot\int_{1-\ell}^1 S_{-i}(t)\dt
 =\frac{\gamma}{\ell}\cdot\theta_i\left(1-\ell\right).
\end{align*}
Since $S_{-i}(t)$ is nonincreasing in $t$, $f$ is nondecreasing.

From now on, we choose $\phi$ with $\phi(0)=0$. Define the single-window score
\begin{align}\label{eq:window}
 W_\ell :={}&\kappa\cdot G(y)+z\cdot
 \left(c-\int_0^1\phi\left(\frac{z\cdot\left(\ell-y\cdot u\right)^+}{\gamma}\right)\du\right)\notag\\
 &+\int_0^1 f(u)\cdot
 \left(\psi\left(\left(1-y+y\cdot u\right)\cdot f(u)\right)-\gamma\cdot\ell\cdot u\right)\du.
\end{align}
The factor $1-y+y\cdot u$ is one minus the scaled eligibility curve
at time $1-\ell\cdot u$, as we show below.
We suppress the fixed index $i$ in $f$, $z$ and $W_\ell$.
The first line of~\eqref{eq:window} uses $f$ only through its average $z$.
In Section~\ref{sec:analytical}, we bound the second line in terms of $z$ as well.

\begin{lemma}
\label{lem:window}
Suppose $s\cdot\psi(s)$ is convex on $s\in [1-\gamma,1]$ and
$x\cdot\phi(x)$ is concave on $x\in [0,1/\gamma]$. Then we have
\begin{equation*}
 \frac{\Ri}{y}\ge\E_\ell\left[W_\ell\right].
\end{equation*}
\end{lemma}

In particular, to prove $\Ri>0$ it suffices to prove $W_\ell>0$ for every
$\ell\in(0,1]$. 

We first show how to express $P_i(t)$ as a weighted average of
scaled eligibility curves corresponding to different window lengths $\ell$.
The logarithmic term $-\kappa\cdot\log(1-y)$ is convex in $y$, so averaging scores with
different probabilities of eligibility would give an upper bound on this term.
Instead, we scale each curve to preserve $y$. This also preserves $S(1)$,
which we use to handle the term involving $\psi$.

\begin{lemma}
\label{lem:decomposition}
For a window of length $\ell$, define its scaled eligibility curve and derivative by
\begin{equation*}
 P_i^{(\ell)}(t):=\frac{y}{\ell}\cdot\left(t-1+\ell\right)^+,\qquad
 p_i^{(\ell)}(t):=\frac{y}{\ell}\cdot\1_{\left\{t\ge 1-\ell\right\}}.
\end{equation*}
Then $P_i^{(\ell)}(1)=y$ for every $\ell$, and
\begin{equation*}
 P_i(t)=\E_\ell\left[P_i^{(\ell)}(t)\right]\quad\text{for all }t,\qquad
 p_i(t)=\E_\ell\left[p_i^{(\ell)}(t)\right]\quad\text{for almost every }t.
\end{equation*}
\end{lemma}
\begin{proof}
Given that $i$ is eligible, the arrival time
$t_i$ is uniform on $[1-\ell,1]$. Hence
\begin{equation*}
 \frac{P_i(t)}{y}
 =\Pr\left(t_i\le t\mid i\text{ is eligible}\right)
 =\E_\ell\left[\frac{\left(t-1+\ell\right)^+}{\ell}\right].
\end{equation*}
Multiplying by $y$ gives the first equality. The second follows since $P_i(t)=\int_0^t \E_\ell[p_i^{(\ell)}(s)]\,\dd s$.
\end{proof}

\begin{figure}[htbp]
\centering
\begin{tikzpicture}[>=Stealth,font=\small]
\begin{scope}[x=5.5cm,y=3.3cm]
 \node[above] at (.5,1.12) {\textbf{Window lengths}};
 \fill[longwindow!15] (.25,.25) rectangle (1,1);
 \fill[shortwindow!20] (.75,0) rectangle (1,.25);
 \draw[gray!60] (0,0) rectangle (1,1) (0,.25)--(1,.25);
 \draw[gray,densely dotted] (.25,0)--(.25,.25);
 \draw[->] (0,0)--(1.1,0) node[right] {$t$};
 \draw[->] (0,0)--(0,1.11);
 \draw[longwindow,very thick] (.25,.25)--(.25,1)--(1,1)--(1,.25)--cycle;
 \draw[shortwindow,very thick] (.75,0)--(.75,.25)--(1,.25)--(1,0)--cycle;
 \node[longwindow] at (.625,.625) {$s=3/4$};
 \node[shortwindow] at (.875,.125) {$\ell=1/4$};
 \node[left] at (0,1) {$1$};
 \node[left] at (0,.25) {$1/4$};
 \foreach \x/\a in {0/0,.25/{1/4},.75/{3/4},1/1} \node[below] at (\x,0) {$\a$};
\end{scope}
\begin{scope}[shift={(7.45,0)},x=5.5cm,y=5.28cm]
 \node[above] at (.5,.7) {\textbf{Eligibility by time $t$}};
 \draw[gray!60,densely dotted] (0,.625)--(1,.625)--(1,0) (0,.375)--(.75,.375)--(.75,0);
 \draw[->] (0,0)--(1.1,0) node[right] {$t$};
 \draw[->] (0,0)--(0,.693);
 \node[left] at (0,.625) {$5/8$};
 \node[left] at (0,.375) {$3/8$};
 \foreach \x/\a in {0/0,.25/{1/4},.75/{3/4},1/1} \node[below] at (\x,0) {$\a$};
 \draw[longwindow,thick,dashed] (0,0)--(.25,0)--(1,.625);
 \draw[shortwindow,thick,densely dotted] (0,0)--(.75,0)--(1,.625);
 \draw[curveblue,very thick] (0,0)--(.25,0)--(.75,.375)--(1,.625);
 \fill[curveblue] (.75,.375) circle (1.55pt) (1,.625) circle (1.55pt);
 \draw[longwindow,thick,dashed] (.04,.552)--(.17,.552) node[right] {$P_i^{(s)}(t)$};
 \draw[shortwindow,thick,densely dotted] (.04,.454)--(.17,.454) node[right] {$P_i^{(\ell)}(t)$};
 \draw[curveblue,very thick] (.04,.30)--(.17,.30) node[right] {$P_i(t)$};
\end{scope}
\end{tikzpicture}
\caption{Each rectangle has height equal to its probability and width equal to its window length.}
\label{fig:sizebiased}
\end{figure}
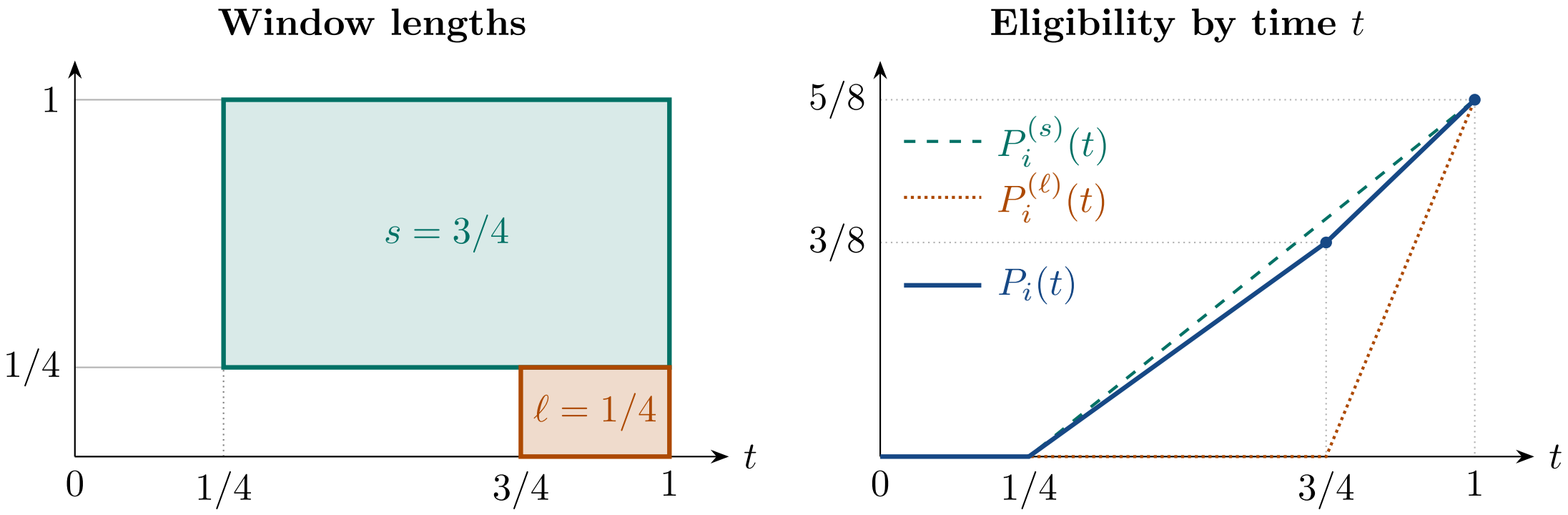

In Figure~\ref{fig:sizebiased}, the probabilities of the two window lengths
conditional on eligibility are $9/10$ and $1/10$. Thus
$P_i(t)=(9/10)\cdot P_i^{(3/4)}(t)+(1/10)\cdot P_i^{(1/4)}(t)$.

\begin{proof}[Proof of Lemma~\ref{lem:window}]
We divide the score by $y$ and show how each term contributes to~\eqref{eq:window}.
The logarithmic term is $\kappa\cdot G(y)$. For the linear terms, apply
Lemma~\ref{lem:decomposition} and substitute $t=1-\ell\cdot u$ on the window.
This gives
\begin{equation*}
 \frac{1}{y}\cdot\int_0^1 p_i(t)\cdot S_{-i}(t)\cdot
 \left(c-\gamma\cdot\left(1-t\right)\right)\dt
 =\E_\ell\left[c\cdot z-\gamma\cdot\ell\cdot\int_0^1 u\cdot f(u)\du\right].
\end{equation*}

\paragraph{The term involving $\psi$.}
We need to average both $p_i(t)$ and $S(t)$ in the same integral. To eliminate
$p_i(t)$, we apply the product rule to $S(t)=(1-P_i(t))\cdot S_{-i}(t)$ and obtain
\begin{equation*}
 \int_0^1 p_i(t)\cdot S_{-i}(t)\cdot\psi\left(S(t)\right)\dt
 =\int_{1-\gamma}^1\psi(s)\,\dd s
 +\int_0^1\frac{S_{-i}'(t)}{S_{-i}(t)}\cdot S(t)\cdot\psi\left(S(t)\right)\dt.
\end{equation*}
For this calculation, write $S^{(\ell)}(t)=(1-P_i^{(\ell)}(t))\cdot S_{-i}(t)$.
Each such curve decreases from $1$ to $1-\gamma$, so the first integral
on the right is unchanged. In the second integral we use
$S(t)=\E_\ell[S^{(\ell)}(t)]$. By convexity, $S(t)\cdot\psi\left(S(t)\right)\le
\E_\ell[S^{(\ell)}(t)\cdot\psi\left(S^{(\ell)}(t)\right)]$. The factor $S_{-i}'(t)/S_{-i}(t)\le0$
reverses the inequality. Applying the same product rule in reverse gives
\begin{align*}
 \frac{1}{y}\cdot\int_0^1 p_i(t)\cdot S_{-i}(t)\cdot\psi\left(S(t)\right)\dt
 &\ge\E_\ell\left[\frac{1}{y}\cdot\int_0^1
 p_i^{(\ell)}(t)\cdot S_{-i}(t)\cdot\psi\left(S^{(\ell)}(t)\right)\dt\right]\\
 &=\E_\ell\left[\int_0^1 f(u)\cdot
 \psi\left(\left(1-y+y\cdot u\right)\cdot f(u)\right)\du\right].
\end{align*}
Here $1-P_i^{(\ell)}(1-\ell\cdot u)=1-y+y\cdot u$, which explains the
factor multiplying $f(u)$ inside $\psi$.

\paragraph{The term involving $\phi$.}
The scaled slope $y/\ell$ can exceed $1$. To allow negative arguments, set $\phi(x)=0$ for $x<0$. Since $\phi(0)=0$, the function $x\cdot\phi(x)$ remains concave on $x\in (-\infty,1/\gamma]$. As $0<\theta_i(t)\le1/\gamma$ for $t<1$, the function $a\mapsto a\cdot\phi(a\cdot\theta_i(t))$ is
concave for $a\le1$.
By Jensen's inequality, for almost every $t$,
\begin{equation*}
 \left(1-p_i(t)\right)\cdot\phi\left(\left(1-p_i(t)\right)\cdot\theta_i(t)\right)
 \ge\E_\ell\left[\left(1-p_i^{(\ell)}(t)\right)\cdot
 \phi\left(\left(1-p_i^{(\ell)}(t)\right)\cdot\theta_i(t)\right)\right].
\end{equation*}
After subtracting $\phi\left(\theta_i(t)\right)$, the contribution of each window vanishes
before $1-\ell$. On the window, $p_i^{(\ell)}(t)=y/\ell$. Substituting
$x=\theta_i(t)$ and using $\gamma\cdot\theta_i'(t)=-S_{-i}(t)$ and
$\theta_i(1-\ell)=\ell\cdot z/\gamma$ gives
\begin{align}
 &\frac{1}{y}\cdot\int_0^1 S_{-i}(t)\cdot
 \left(\left(1-p_i^{(\ell)}(t)\right)\cdot
 \phi\left(\left(1-p_i^{(\ell)}(t)\right)\cdot\theta_i(t)\right)
 -\phi\left(\theta_i(t)\right)\right)\dt\notag\\
 &\qquad=-\frac{\gamma}{y}\cdot
 \int_{\left(\ell-y\right)\cdot z/\gamma}^{\ell\cdot z/\gamma}\phi(x)\dx
 =-z\cdot\int_0^1
 \phi\left(\frac{z\cdot\left(\ell-y\cdot u\right)^+}{\gamma}\right)\du.
 \label{eq:window-poly}
\end{align}
The last equality uses $x=z\cdot(\ell-y\cdot u)/\gamma$ and $\phi(x)=\phi(x^+)$.
Averaging over $\ell$ and combining all terms proves the lemma.
\end{proof}

The following two bounds on the average $z$ will allow us to control the
dependence of $W_\ell$ on the window length.

\begin{lemma}\label{lem:z}
For every $\ell \in (0,1]$, we have $\ell\cdot\left(1-z\right) \le 1-\gamma$ and $z \ge \gamma\cdot\ell$.
\end{lemma}
\begin{proof}
Using $S_{-i}(t) \ge S(t)$, we have
\begin{equation*}
 \ell\cdot\left(1-z\right) = \int_{1-\ell}^1 \left(1 - S_{-i}(t)\right)\dt \le \int_0^1 \left(1 - S(t)\right)\dt = 1-\gamma.
\end{equation*}
Combining this with $z\ge S_{-i}(1)\ge S(1)=1-\gamma$ gives
$z\ge\gamma\cdot\ell$.
\end{proof}

\subsection{An analytical guarantee of \texorpdfstring{$1/\sqrt{2} \approx 0.707$}{0.707}}\label{sec:analytical}

Throughout this subsection, we set
\begin{equation*}
 \gamma=\frac{1}{\sqrt{2}},\qquad \kappa=\frac14,\qquad
 \psi(s)=\frac{s}{2},\qquad \phi(x)=-\frac{\gamma\cdot x}{2}.
\end{equation*}
Then $c=\frac12-\frac{1}{\sqrt{2}}-\frac{\sqrt{2}}4\cdot\log\left(2+\sqrt{2}\right)$.
Since $\phi$ is linear, we need only two copies of the instance in~\eqref{eq:poly-id}.

We prove $q^*>1/\sqrt{2}$ by contradiction. By Lemma~\ref{lem:equality},
we may assume that $q^*=\gamma$. Our choices of $\psi$ and $\phi$ satisfy
the hypotheses of Lemma~\ref{lem:window}, so it suffices to prove $W_\ell>0$
for every $\ell\in(0,1]$ and every $i$ with $y=P_i(1)>0$.
Substituting into~\eqref{eq:window} gives
\begin{align*}
 4\cdot W_\ell
 ={}&G(y)+4\cdot c\cdot z
 +2\cdot z^2\cdot\int_0^1\left(\ell-y\cdot u\right)^+\du\\
 &+2\cdot\int_0^1\left(\left(1-y+y\cdot u\right)\cdot f(u)^2
 -2\cdot\gamma\cdot\ell\cdot u\cdot f(u)\right)\du.
\end{align*}
We use the two bounds of Lemma~\ref{lem:z} in turn.
Lemma~\ref{lem:mean} uses $z\ge\gamma\cdot\ell$ to bound the second line
in terms of the average $z$, leaving only $y$, $\ell$ and $z$.
Lemma~\ref{lem:positive} then uses $\ell\cdot(1-z)\le1-\gamma$ to show
that the resulting lower bound is strictly positive.
Thus $\Ri>0$ whenever $P_i(1)>0$, contradicting Lemma~\ref{lem:balance}
and establishing $q^*>1/\sqrt{2}>0.707$. It remains to prove
Lemmas~\ref{lem:mean} and~\ref{lem:positive}.

\begin{lemma}
\label{lem:mean}
If $f$ is nondecreasing with average $z\ge\gamma\cdot\ell$, then
\begin{equation*}
 2\cdot\int_0^1\left(\left(1-y+y\cdot u\right)\cdot f(u)^2
 -2\cdot\gamma\cdot\ell\cdot u\cdot f(u)\right)\du
 \ge\left(2-y\right)\cdot z^2
 -\frac{\gamma\cdot\left(13-y\right)}6\cdot\ell\cdot z.
\end{equation*}
\end{lemma}
\begin{proof}
We compare the left-hand side with its value when $f$ is constant and
equal to its average $z$. Since $\int_0^1\left(f(u)-z\right)\du=0$,
expanding the left-hand side around $z$ gives
\begin{align*}
 \left(2-y\right)\cdot z^2-2\cdot\gamma\cdot\ell\cdot z
 & +2\cdot\int_0^1\left(1-y+y\cdot u\right)\cdot
 \left(f(u)-z\right)^2\du\\
 & +4\cdot\left(y\cdot z-\gamma\cdot\ell\right)\cdot
 \int_0^1 u\cdot\left(f(u)-z\right)\du.
\end{align*}
The second last term is nonnegative, but the last term can be negative.
We bound the sum of these two terms as follows.
Since both $u$ and $f(u)-z$ are nondecreasing in $u$, by Chebyshev's
integral inequality, we have
\begin{equation*}
 \int_0^1 u\cdot\left(f(u)-z\right)\du
 \ge\left(\int_0^1 u\du\right)\cdot
 \left(\int_0^1\left(f(u)-z\right)\du\right)=0.
\end{equation*}
Since $z\ge\gamma\cdot\ell$, we have
$y\cdot z-\gamma\cdot\ell\ge-(1-y)\cdot\gamma\cdot\ell$.
Moreover, we can replace $u$ by $u-1/2$ in the last integral of the
expansion because $f(u)-z$ has average zero.
Together with $1-y+y\cdot u\ge 1-y$, we lower bound the sum of
the second and third lines by
\begin{align*}
 &2\cdot\left(1-y\right)\cdot\int_0^1
 \left(\left(f(u)-z\right)^2
 -2\cdot\gamma\cdot\ell\cdot\left(u-\frac12\right)\cdot
 \left(f(u)-z\right)\right)\du\\
 &\qquad\ge -2\cdot\left(1-y\right)\cdot\gamma^2\cdot\ell^2
 \cdot\int_0^1\left(u-\frac12\right)^2\du
 =-\frac{1-y}{6}\cdot\gamma^2\cdot\ell^2
 \ge-\frac{1-y}{6}\cdot\gamma\cdot\ell\cdot z,
\end{align*}
where the first inequality follows from $a^2-2\cdot a\cdot b\ge-b^2$
and the last inequality follows from $z\ge\gamma\cdot\ell$.
Adding the first line of the expansion gives the desired lower bound
\begin{equation*}
 \left(2-y\right)\cdot z^2-2\cdot\gamma\cdot\ell\cdot z
 -\frac{1-y}{6}\cdot\gamma\cdot\ell\cdot z
 =\left(2-y\right)\cdot z^2
 -\frac{\gamma\cdot\left(13-y\right)}{6}\cdot\ell\cdot z.
 \qedhere
\end{equation*}
\end{proof}

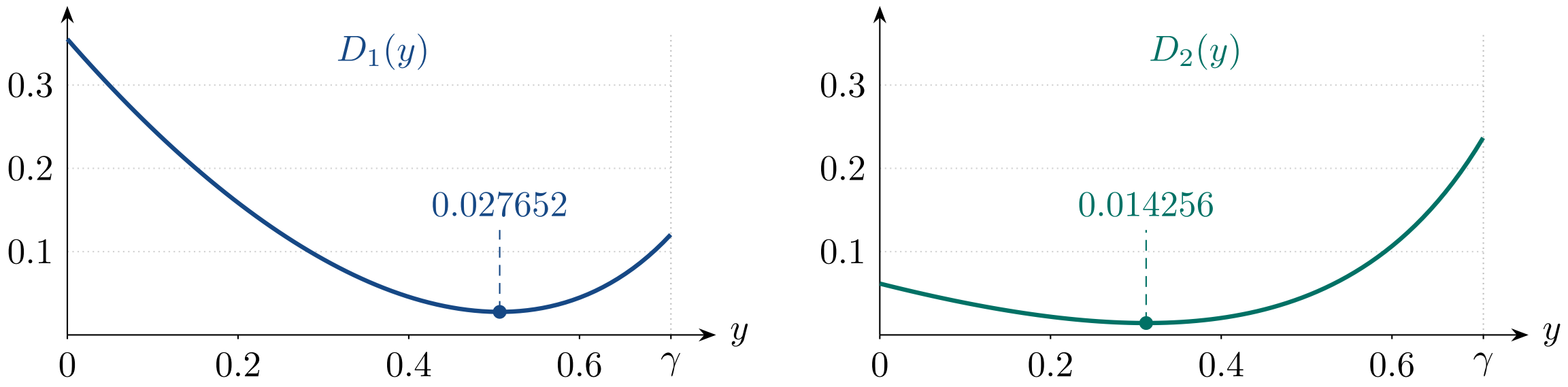
\begin{figure}[htbp]
\centering
\begin{tikzpicture}[>=Stealth,font=\small]
 \edef\target{\fpeval{1/sqrt(2)}}
 \edef\scoreconst{\fpeval{0.5-\target-sqrt(2)*ln(2+sqrt(2))/4}}
 \def\logterm#1{\ifdim#1pt=0pt 1\else(-ln(1-(#1))/(#1))\fi}
 \def\limitval#1{(\target*(13-(#1))/12)}
 \def\firstcurve#1{\fpeval{(2-(#1))*(\logterm{#1}-(#1)*\limitval{#1}^2)-4*(\scoreconst)^2}}
 \def\secondcurve#1{\fpeval{(2-2*(#1)+18*(1-\target)*(1-\limitval{#1}))*\logterm{#1}
                         -((1-\target)*(4-3*\limitval{#1})-2*(\scoreconst))^2}}
 \def\plotaxes{%
   \foreach \v in {0.1,0.2,0.3}{
     \draw[gray!35,densely dotted] (0,\v)--(\target,\v);
     \node[left] at (0,\v) {$\v$};
   }
   \draw[gray!50,densely dotted] (\target,0)--(\target,.36);
   \draw[->] (0,0)--(.76,0) node[right] {$y$};
   \draw[->] (0,0)--(0,.395);
   \foreach \v in {0,0.2,0.4,0.6}{
     \draw (\v,0)--(\v,-.005) node[below] {$\v$};
   }
   \draw (\target,0)--(\target,-.005) node[below] {$\gamma$};
 }
 \begin{scope}[x=8.3cm,y=8.1cm]
   \plotaxes
   \draw[curveblue,very thick] plot[variable=\t,domain=0:\target,samples=81]
     (\t,{\firstcurve{\t}});
   \node[curveblue] at (.37,.34) {$D_1(y)$};
   \draw[curveblue,densely dashed] (.506518,.027652)--(.506518,.126);
   \fill[curveblue] (.506518,.027652) circle (1.9pt);
   \node[curveblue,above] at (.506518,.126) {$0.027652$};
 \end{scope}
 \begin{scope}[shift={(7.9,0)},x=8.3cm,y=8.1cm]
   \plotaxes
   \draw[longwindow,very thick] plot[variable=\t,domain=0:\target,samples=81]
     (\t,{\secondcurve{\t}});
   \node[longwindow] at (.37,.34) {$D_2(y)$};
   \draw[longwindow,densely dashed] (.312028,.014256)--(.312028,.126);
   \fill[longwindow] (.312028,.014256) circle (1.9pt);
   \node[longwindow,above] at (.312028,.126) {$0.014256$};
 \end{scope}
\end{tikzpicture}
\caption{The minima of $D_1$ and $D_2$ occur at $y\approx0.506518$ and
$y\approx0.312028$, respectively.}
\label{fig:scalar-minima}
\end{figure}

\begin{lemma}
\label{lem:positive}
Let $0<y\le\gamma$, $0<z,\ell\le1$ and $\ell\cdot(1-z)\le1-\gamma$. Then
\begin{equation*}
 G(y)+4\cdot c\cdot z+\left(2-y\right)\cdot z^2
 -\frac{\gamma\cdot\left(13-y\right)}{6}\cdot\ell\cdot z
 +2\cdot z^2\cdot\int_0^1\left(\ell-y\cdot u\right)^+\du>0.
\end{equation*}
\end{lemma}
\begin{proof}
Write $m:=\gamma\cdot(13-y)/12<1$. Our goal is to eliminate $\ell$
by lower bounding the integral. Observe that
\begin{equation*}
 -2\cdot m\cdot\ell\cdot z
 +2\cdot z^2\cdot\int_0^{m/z}\left(\ell-y\cdot u\right)\du
 =-y\cdot m^2.
\end{equation*}
However, this gives a valid lower bound only when $m/z\le 1$.
We therefore consider two cases.

\paragraph{Case 1.} If $z\ge m$, then $m/z\le1$. Since $\left(\ell-y\cdot u\right)^+ \geq 0$, the left-hand side of the lemma is at least
\begin{equation*}
 \left(2-y\right)\cdot z^2+4\cdot c\cdot z+G(y)-y\cdot m^2.
\end{equation*}

\paragraph{Case 2.} If $z<m$, then $m/z>1$. Integrating $\ell-y\cdot u$
over all of $[0,1]$ gives the lower bound
\begin{equation*}
 \left(2-2\cdot y\right)\cdot z^2+4\cdot c\cdot z+G(y)
 +2\cdot\left(z-m\right)\cdot\ell\cdot z.
\end{equation*}
The coefficient of $\ell$ is negative. Using
$\ell\le(1-\gamma)/(1-z)$ and $1/(1-z)\ge 9\cdot z-3$, we obtain
\begin{align*}
 2\cdot\left(z-m\right)\cdot\ell\cdot z
 &\ge2\cdot\left(1-\gamma\right)\cdot z\cdot\left(\frac{1-m}{1-z}-1\right)\\
 &\ge2\cdot\left(1-\gamma\right)\cdot z\cdot
 \left(\left(1-m\right)\cdot\left(9\cdot z-3\right)-1\right).
\end{align*}
Thus the left-hand side of the lemma is at least
\begin{equation*}
 \left(2-2\cdot y+18\cdot\left(1-\gamma\right)\cdot\left(1-m\right)\right)\cdot z^2
 -2\cdot\left(\left(1-\gamma\right)\cdot\left(4-3\cdot m\right)-2\cdot c\right)\cdot z+G(y).
\end{equation*}

Both quadratics have positive leading coefficients. For $A>0$, we have
\begin{equation*}
 A\cdot z^2+2 B\cdot z+C
 =\frac{\left(A\cdot z+B\right)^2+A\cdot C-B^2}{A}.
\end{equation*}
Thus it suffices to check $A\cdot C-B^2>0$ to obtain positivity for every $z$.
Since $m$ depends only on $y$, so do the coefficients. The two values of
$A\cdot C-B^2$ in Cases~1 and~2 are, respectively,
\begin{align*}
 D_1(y)&:=\left(2-y\right)\cdot\left(G(y)-y\cdot m^2\right)-4\cdot c^2,\\
 D_2(y)&:=\left(2-2\cdot y+18\cdot\left(1-\gamma\right)\cdot\left(1-m\right)\right)\cdot G(y)
 -\left(\left(1-\gamma\right)\cdot\left(4-3\cdot m\right)-2\cdot c\right)^2.
\end{align*}
Figure~\ref{fig:scalar-minima} plots both functions on $[0,\gamma]$.
Their minima are approximately $0.027652$ and $0.014256$, respectively.
Hence both quadratics are strictly positive.
\end{proof}

\subsection{A stronger single-window bound}\label{sec:area}

In Section~\ref{sec:analytical}, we proved $\Ri>0$ by showing that $W_\ell>0$ for every $\ell\in(0,1]$. To improve the competitive ratio, we further exploit the relationship between windows of different lengths for the same variable $i$. Recall that replacing $P_i(t)$ by $P_i^{(\ell)}(t)$ preserves $S(1)$ but may change the area under $S(t)$. Since $\int_0^1 S(t)\dt=\gamma$, we denote the change in area by
\begin{equation*}
    \Delta_\ell:=\int_0^1\left(1-P_i^{(\ell)}(t)\right)\cdot S_{-i}(t)\dt-\gamma.
\end{equation*}
Since $\E_\ell[P_i^{(\ell)}(t)]=P_i(t)$, we have $\E_\ell[\Delta_\ell]=0$. The following lemma shows that, under an additional condition on $\phi$, we can improve the lower bound on $\Ri/y$ in Lemma~\ref{lem:window} by $\frac14\cdot\E_\ell[(\Delta_\ell)^+]$.

\begin{lemma}\label{lem:area}
Under the hypotheses of Lemma~\ref{lem:window}, suppose in addition that
\begin{equation}\label{eq:curvature}
 2\cdot\phi'(x)+x\cdot\phi''(x)\le-\frac12
 \qquad\forall x\in\left[0,1/\gamma\right].
\end{equation}
Then
\begin{equation*}
 \E_\ell\left[\Delta_\ell\right]=0,\qquad
 \frac{\Ri}{y}\ge\E_\ell\left[W_\ell+\frac14\cdot\left(\Delta_\ell\right)^+\right].
\end{equation*}
\end{lemma}
\begin{proof}
The first claim follows from $\E_\ell[P_i^{(\ell)}(t)]=P_i(t)$ and $\int_0^1 S(t)\dt=\gamma$. For the second claim, we first strengthen the bound on the term involving $\phi$ in Lemma~\ref{lem:window}. The resulting variance term allows us to compare two windows.

Fix $t$ and recall that $\phi(x)=0$ for $x<0$. By~\eqref{eq:curvature}, the function $a\mapsto a\cdot\phi(a\cdot\theta_i(t))+\frac{\theta_i(t)}{4}\cdot(a^+)^2$ is concave on $(-\infty,1]$. Indeed, it vanishes for $a\leq 0$, has derivative zero at $a=0$ since $\phi(0)=0$, and has nonpositive second derivative for $a>0$. In the proof of Lemma~\ref{lem:window}, we now apply Jensen's inequality to this function with $a=1-p_i^{(\ell)}(t)$. Rearranging the quadratic terms gives
\begin{align*}
    \frac{\Ri}{y}-\E_\ell[W_\ell]
    &\geq\frac{1}{4y}\int_0^1 S_{-i}(t)\cdot\theta_i(t)\cdot
    \left(\E_\ell\left[\left(\left(1-p_i^{(\ell)}(t)\right)^+\right)^2\right]-(1-p_i(t))^2\right)\dt\\
    &\geq\frac{1}{4y}\int_0^1 S_{-i}(t)\cdot\theta_i(t)\cdot
    \Var_\ell\left(\left(1-p_i^{(\ell)}(t)\right)^+\right)\dt,
\end{align*}
where the last inequality uses $\E_\ell[(1-p_i^{(\ell)}(t))^+]\geq 1-p_i(t)\geq 0$ by Lemma~\ref{lem:decomposition}.

Let $s$ be an independent copy of $\ell$. Since $\E_\ell[\Delta_\ell]=0$, we can write the desired improvement as
\begin{equation*}
    \frac14\cdot\E_\ell[(\Delta_\ell)^+]=\frac14\cdot\E_s[(-\Delta_s)^+]
    =\frac14\cdot\E_{\ell,s}\left[\1_{\{\Delta_s<0\}}\cdot(\Delta_\ell-\Delta_s)\right].
\end{equation*}
Differentiating $\Delta_\ell$ and using the monotonicity of $S_{-i}$, we have
\begin{equation*}
    0\leq-\frac{\dd\Delta_\ell}{\dd\ell}
    =y\cdot\int_0^1 u\cdot S_{-i}(1-\ell\cdot u)\du
    \leq\frac{y}{2}\cdot S_{-i}(1-\ell).
\end{equation*}
Thus only pairs with $\ell<s$ and $\Delta_s<0$ contribute positively. Moreover, $\Delta_s<0$ implies $s>y$, since for $s\leq y$ we have $P_i^{(s)}(t)=(y-y\cdot(1-t)/s)^+\leq(t-1+y)^+\leq P_i(t)$ by $P_i(1)=y$ and $p_i(t)\leq 1$.

By symmetry, $\Var_\ell((1-p_i^{(\ell)}(t))^+)=\E_{\ell,s}[\1_{\{\ell<s\}}\cdot((1-p_i^{(\ell)}(t))^+-(1-p_i^{(s)}(t))^+)^2]$. Fix $\ell<s$ with $\Delta_s<0$. For $1-s<t<1-\ell$, we have $p_i^{(\ell)}(t)=0$ and $p_i^{(s)}(t)=y/s<1$, so the squared difference is $y^2/s^2$. Since $\gamma\cdot\theta_i'=-S_{-i}$, the contribution from this interval is
\begin{align*}
    \frac{1}{4y}\cdot\frac{y^2}{s^2}\int_{1-s}^{1-\ell} S_{-i}(t)\cdot\theta_i(t)\dt
    &=\frac{y\gamma}{8s^2}\cdot\left(\theta_i(1-s)^2-\theta_i(1-\ell)^2\right)\\
    &=\frac{\theta_i(1-s)+\theta_i(1-\ell)}{s^2}\cdot\frac y8\int_\ell^s S_{-i}(1-u)\du \\
    &\geq\frac y8\int_\ell^s S_{-i}(1-u)\du
    \geq\frac14\int_\ell^s(-\Delta'_u)\du=\frac{\Delta_\ell-\Delta_s}{4}.
\end{align*}
The first inequality follows from $\theta_i(1-s)\geq s^2$ by Lemma~\ref{lem:z}. Averaging completes the proof.
\end{proof}

\subsection{Completing the guarantee of \texorpdfstring{$0.7221$}{0.7221}}\label{sec:07221}

Set $\gamma=0.722101$. By Lemma~\ref{lem:area}, to prove $\Ri>0$ for every $i$ with $y=P_i(1)>0$, it suffices to show that
\begin{equation*}
\E_\ell\left[W_\ell+\frac14\cdot(\Delta_\ell)^+\right]>0.
\end{equation*}
As in Section~\ref{sec:analytical}, one approach is to prove that the expression inside the expectation is positive for every $\ell\in(0,1]$. However, this requirement is stronger than necessary. Since $\E_\ell[\Delta_\ell]=0$, for any function $\mu$ we have
\begin{equation*}
\E_\ell\left[W_\ell+\frac14\cdot(\Delta_\ell)^+\right]
    =\E_\ell\left[W_\ell+\frac14\cdot(\Delta_\ell)^+-\mu(y)\cdot\Delta_\ell\right].
\end{equation*}
Thus, it suffices to find a function $\mu$ such that the expression on the right inside the expectation is positive for every $\ell\in(0,1]$. The following lemma establishes this for a suitable choice of $\kappa$, $\psi$, $\phi$ and $\mu$.

\begin{lemma}\label{lem:cert}
For $\gamma=0.722101$, let $\kappa=0.15758,\mu(y)=0.36-\frac35\cdot y^2$, and 
\begin{equation*}
    \psi(s)=0.34983\cdot s+0.56177\cdot\frac{\left(\left(s-0.9\right)^+\right)^2}{s} \qquad\forall s\in[1-\gamma,1]
\end{equation*}
There exists a polynomial $\phi$ of degree $5$ with $\phi(0)=0$ satisfying~\eqref{eq:curvature} such that for every $i$ with $y=P_i(1)>0$, we have
\begin{equation*}
    W_\ell+\frac14\cdot(\Delta_\ell)^+-\mu(y)\cdot\Delta_\ell
    \geq 10^{-8}\qquad\forall\ell\in(0,1].
\end{equation*}
\end{lemma}

The second term in $\psi(s)$ is positive only for $s>0.9$. The choice of a degree-$5$ polynomial $\phi$ requires at most six independent copies in~\eqref{eq:poly-id}. Appendix~\ref{sec:cert} gives the coefficients of $\phi$ and proves Lemma~\ref{lem:cert} by partitioning the two-dimensional domain of $(y,\ell)$ into rectangles. The bound on each rectangle holds uniformly over all possible functions $S_{-i}$.

\begin{proofof}{the lower bound in Theorem~\ref{thm:main}}
Suppose that there exists an instance with $q^*\leq\gamma$. By Lemma~\ref{lem:equality}, there exists an instance with $q^*=\gamma$.

For the choices in Lemma~\ref{lem:cert}, $s\mapsto s\cdot\psi(s)$ is convex and $x\mapsto x\cdot\phi(x)$ is concave by~\eqref{eq:curvature}. Thus, applying Lemmas~\ref{lem:area} and~\ref{lem:cert} and using $\E_\ell[\Delta_\ell]=0$, we obtain
\begin{align*}
    \frac{\Ri}{y} \geq\E_\ell\left[W_\ell+\frac14\cdot(\Delta_\ell)^+\right]
    =\E_\ell\left[W_\ell+\frac14\cdot(\Delta_\ell)^+-\mu(y)\cdot\Delta_\ell\right]
    \geq 10^{-8}
\end{align*}
for every $i$ with $y=P_i(1)>0$.

Since $S(1)=1-\gamma<1$, at least one variable satisfies $P_i(1)>0$. Moreover, $\Ri=0$ whenever $P_i(1)=0$ by Lemma~\ref{lem:balance}. Hence, $0=\sum_{i=1}^n\Ri\geq 10^{-8}\cdot\sum_{i=1}^n P_i(1)>0$ is a contradiction. Hence $q^*>0.722101$, which completes the proof.
\end{proofof}

\section*{Declaration for the Use of AI}
We used OpenAI's ChatGPT to assist with the mathematical analysis, the development and testing of the verification programs, and the writing and formatting of the manuscript. We obtained a preliminary result showing a $0.714$ lower bound in early October 2026. Both the upper and lower bounds stated in this paper were established in mid-November 2026, and the optimality of the algorithm was proved in early December 2026. While we believe that our manuscript would benefit from further editing, due to the recent announcement of independent works claiming similar results, we decided to post the current version, which we have been working on for the past few weeks, early.

\clearpage
\bibliographystyle{alpha}
\bibliography{prophet}
\clearpage

\addtocontents{toc}{\protect\setcounter{tocdepth}{1}}

\appendix

\section{Numerical verification of the lower bound}\label{sec:cert}
\setcounter{equation}{0}
\renewcommand{\theequation}{\thesection.\arabic{equation}}
\renewcommand{\theHequation}{appendix.\thesection.\arabic{equation}}

We prove Lemma~\ref{lem:cert} for $\gamma=0.722101$. We use $(y,\ell)$ as
coordinates on $[0,\gamma]\times[0,1]$. For a variable $i$, we evaluate the bound
at $y=P_i(1)$ for every window length $\ell$. We set
$\kappa=0.15758$, $B=0.34983$, $C=0.56177$, $\mu(y)=0.36-3\cdot y^2/5$ and
\begin{equation*}
 \phi(x)=\frac{-59366\cdot x+72872\cdot x^2-95793\cdot x^3+65786\cdot x^4-18144\cdot x^5}{100000}.
\end{equation*}
We treat every decimal as an exact rational number. To evaluate $c$, we integrate
$(s-0.9)^2/s=s-1.8+0.9^2/s$ from $0.9$ to $1$. Using
$-\log(0.9)=0.1\cdot G(0.1)$, we get
\begin{equation*}
 \int_{1-\gamma}^1\psi(s)\,\dd s
 =B\cdot\frac{\gamma\cdot\left(2-\gamma\right)}{2}
 +C\cdot\left(\frac{1-0.9^2}{2}-1.8\cdot0.1+0.9^2\cdot0.1\cdot G\left(0.1\right)\right).
\end{equation*}

We verify the following bounds on $[0,1.4]$, which contains $[0,1/\gamma]$.
\begin{equation*}
 -2\cdot\phi'(x)-x\cdot\phi''(x)-\frac12\ge0,\qquad
 \phi''(x)+\frac32\ge0 .
\end{equation*}
For each $j=0,\ldots,139$, we expand both left sides at $x=(j+t)/100$. In each
expansion we check that the constant plus the sum of all negative nonconstant
coefficients is nonnegative. This suffices since $0\le t\le 1$.
We also obtain $\phi(x)\le0$ throughout this interval, since $x\cdot\phi(x)$
has negative second derivative and vanishes with zero slope at $x=0$.

\begin{figure}[htbp]
\centering
\begin{tikzpicture}[scale=1.0, >=Stealth]
  \begin{scope}[shift={(0,0)}]
    \draw[->] (0,0) -- (3.9,0) node[right] {$y$};
    \draw[->] (0,0) -- (0,4.2) node[above] {$\ell$};
    \draw[thick] (0,0) rectangle (3.2,3.6);

    \draw[gray] (0,1.8) -- (3.2,1.8);
    \draw[gray] (1.6,0) -- (1.6,3.6);
    \draw[gray] (1.6,2.7) -- (3.2,2.7);
    \draw[gray] (2.4,1.8) -- (2.4,3.6);
    \draw[gray] (0.8,0) -- (0.8,1.8);
    \draw[gray] (0,0.9) -- (1.6,0.9);

    \fill[blue!15] (1.6,1.8) rectangle (2.4,2.7);
    \draw[blue!80!black, very thick] (1.6,1.8) rectangle (2.4,2.7);

    \node[below] at (0,0) {$0$};
    \node[below] at (3.2,0) {$\gamma$};
    \node[left] at (0,3.6) {$1$};
    \node[below, font=\small] at (1.6,-0.55) {Schematic partition};
  \end{scope}

  \draw[->, thick, curveblue] (2.5,2.25) .. controls (4.2,2.7) and (5.0,2.7) .. (6.1,2.25);

  \begin{scope}[shift={(6.4,0.4)}]
    \fill[blue!8] (0,0) rectangle (3.4,2.8);
    \draw[blue!80!black, very thick] (0,0) rectangle (3.4,2.8);

    \foreach \x/\y in {0/0, 3.4/0, 0/2.8, 3.4/2.8} {
      \fill[red!80!black] (\x,\y) circle (2.8pt);
    }

    \node[below left, font=\small] at (0,0) {$(y_-,\ell_-)$};
    \node[below right, font=\small] at (3.4,0) {$(y_+,\ell_-)$};
    \node[above left, font=\small] at (0,2.8) {$(y_-,\ell_+)$};
    \node[above right, font=\small] at (3.4,2.8) {$(y_+,\ell_+)$};

    \fill[black] (1.9,1.5) circle (2pt);
    \node[above, font=\small] at (1.9,1.55) {$(y,\ell)$};

    \node[align=center, font=\small] at (1.7,-0.9)
      {$\underline W(y,\ell) \ge \min_{\text{corners}}\{\underline W\} - (y_+-y_-)^2 - (\ell_+-\ell_-)^2$};
  \end{scope}
\end{tikzpicture}
\caption{We partition the parameter domain by repeated bisection. To certify a
rectangle, we use the smallest of its four corner bounds and subtract the sum of
the squared side lengths.}
\label{fig:cert}
\end{figure}
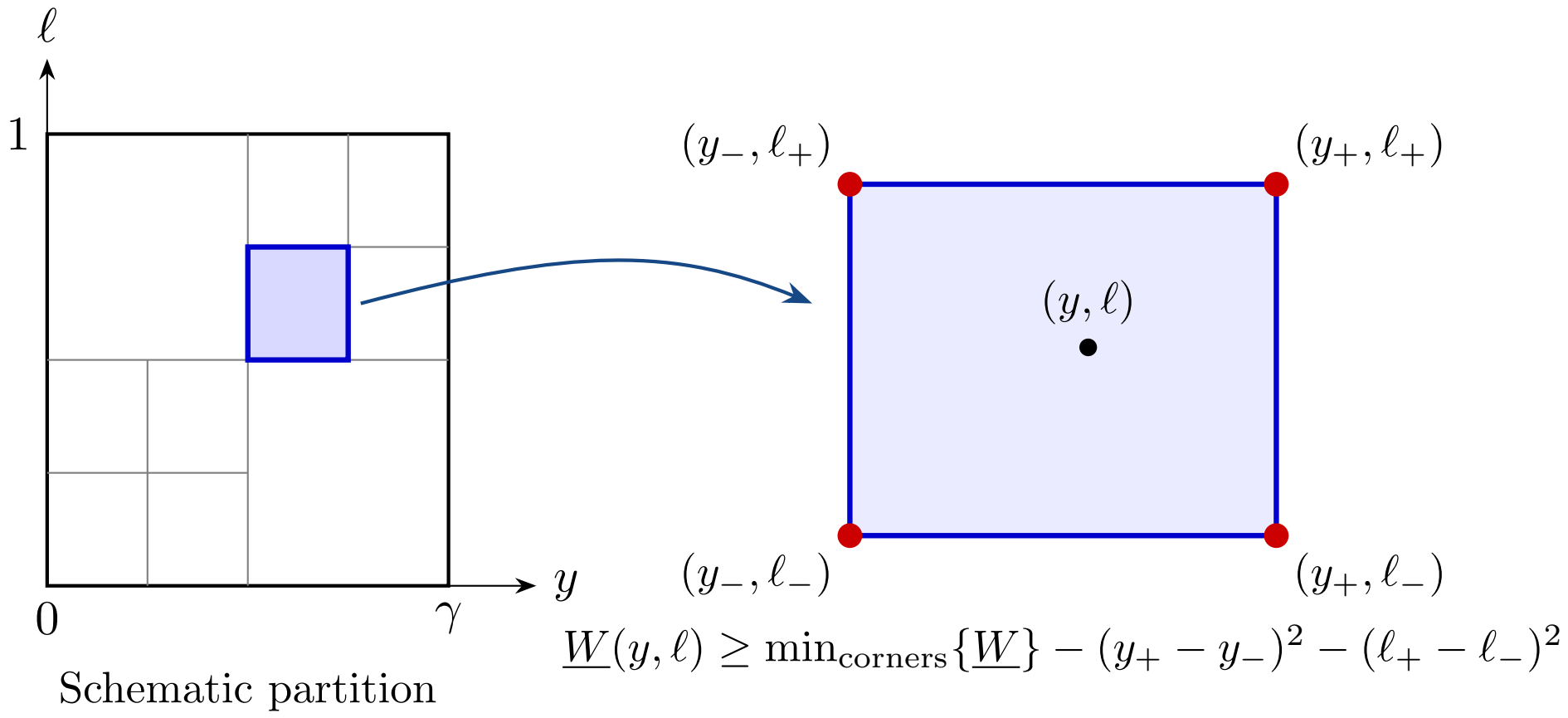

We first bound the area term on a rectangle in the $(y,\ell)$ plane. We then reduce the
verification to its four corners (Figure~\ref{fig:cert}). At each corner, we take a tangent
to separate the values of $f(u)$ at different $u$. We can then minimize pointwise and
bound the resulting integral by the trapezoidal rule with an explicit error bound.

\subsection{A uniform lower bound on each rectangle}

We partition $[0,\gamma]\times[0,1]$ into axis-aligned rectangles $[y_-,y_+]\times[\ell_-,\ell_+]$
with positive side lengths. Fix a rectangle and a point $(y,\ell)$ in it with
$y,\ell>0$. Recall that $f(u)=S_{-i}(1-\ell\cdot u)$, $z=\int_0^1 f(u)\du$, and
$F(u)=1-y+y\cdot u$. Since $S_{-i}$ is nonincreasing and
$S_{-i}(1)=(1-\gamma)/(1-y)$, we have
\begin{equation*}
 f_-:=\frac{1-\gamma}{1-y_-}\le S_{-i}(1)\le f(u)\le 1\qquad\forall u\in\left[0,1\right].
\end{equation*}

\subsubsection*{Bounding the area term}
Choose a constant $d\in[\mu(y_-)-1/4,\mu(y_+)]$ for the rectangle (subdividing if this
interval is empty). Because $\mu$ is positive and nonincreasing on $[0,\gamma]$, we have
$\mu(y)-1/4\le d\le\mu(y)$, so
\begin{equation*}
 \frac14\cdot\left(\Delta_\ell\right)^+-\mu(y)\cdot\Delta_\ell
 =\max\left\{-\mu(y)\cdot\Delta_\ell,\left(\frac14-\mu(y)\right)\cdot\Delta_\ell\right\}
 \ge -d\cdot\Delta_\ell .
\end{equation*}
When $d\ge 0$, we need an upper bound on $\Delta_\ell$. Bounding $S_{-i}\le 1$ on $[0,1-\ell]$ and
using $1-P_i^{(\ell)}(1-\ell u)=F(u)$ on $[1-\ell,1]$ gives
\begin{equation*}
 \Delta_\ell\le\left(1-\ell\right)+\ell\cdot\int_0^1 F(u)\cdot f(u)\du-\gamma
 =1-\gamma-\ell+\ell\cdot\int_0^1 F(u)\cdot f(u)\du .
\end{equation*}
When $d<0$, we need a lower bound on $\Delta_\ell$. Since $S_{-i}$ is nonincreasing,
$-\Delta'_\ell=y\int_0^1 u\cdot S_{-i}(1-\ell\cdot u)\du$ is nondecreasing in $\ell$, so $\Delta_\ell$ is
concave in $\ell$. Using $\Delta_y\ge 0$ (Section~\ref{sec:area}) and the tangent at $\ell$
gives
\begin{equation*}
 0\le\Delta_y\le\Delta_\ell+\left(y-\ell\right)\cdot\Delta_\ell'
 =\Delta_\ell-y\cdot\left(y-\ell\right)\cdot\int_0^1 u\cdot f(u)\du .
\end{equation*}

\subsubsection*{Bounding the polynomial term}
We set $r=\min\{1,\ell_-/y_+\}$. For $0\le u\le r$, we have $\ell-y\cdot u\ge0$
everywhere on the rectangle. Since $\phi\le0$, we can lower bound the term involving
$\phi$ in \eqref{eq:window} by integrating only up to $r$. Define
\begin{equation*}
 \Lambda_r(z)=z\cdot\left(c-\int_0^r
 \phi\left(\frac{z\cdot\left(\ell-y\cdot u\right)}{\gamma}\right)\du\right).
\end{equation*}
Combining the two cases for $d$, we obtain
\begin{align*}
 W_\ell+\frac14\cdot\left(\Delta_\ell\right)^+-\mu(y)\cdot\Delta_\ell
 &\ge\underline W\left(y,\ell\right)
 :=\kappa\cdot G(y)+d^+\cdot\left(\ell-1+\gamma\right)+\Lambda_r(z)\\
 &\quad+\int_0^1\left(B\cdot F\cdot f^2+C\cdot\frac{\left(\left(F\cdot f-0.9\right)^+\right)^2}{F}
 -A\cdot f\right)\du ,
\end{align*}
where the coefficient of $-f(u)$ is
\begin{equation*}
 A(u)=\ell\cdot\left(\gamma\cdot u+d^+\cdot F(u)\right)
 -\left(-d\right)^+\cdot y\cdot\left(y-\ell\right)\cdot u .
\end{equation*}
From now on we hold $d$, $r$, and the entire function $f$ fixed, so that $z$ is also
fixed. We vary $(y,\ell)$ over the rectangle in the formula for $\underline W$.
This formula is defined even at $y=0$ or $\ell=0$. At the corners we use only the
constraint $f_-\le f(u)\le1$, so our bound applies to the function $f$ from any
interior point or boundary point of the rectangle.

\subsection{Reduction to the four corners}

We bound the curvature in $y$ and $\ell$ separately. We use $8$ as an upper bound on
the second derivative on each smooth piece.
\begin{itemize}
\item Differentiating $G(y)=\int_0^1 F(u)^{-1}\du$ twice gives
\begin{equation*}
 \kappa\cdot G''(y)=\kappa\cdot\int_0^1\frac{2\cdot\left(1-u\right)^2}{F(u)^3}\du
 \le \kappa\cdot\int_0^1\frac{2}{F(u)^3}\du
 =\kappa\cdot\frac{2-y}{\left(1-y\right)^2}<3 .
\end{equation*}
\item For $u\in[0,r]$, the argument $z(\ell-yu)/\gamma$ has absolute slope at most
$1/\gamma$ in both $y$ and $\ell$. Since $\phi''\ge-3/2$ and $z,r\le 1$, we bound each
pure second derivative of $\Lambda_r$ by $3/(2\cdot\gamma^2)<3$.
\item For fixed $v\in[0,1]$, the function $C\cdot((F\cdot v-0.9)^+)^2/F$ has continuous
first derivative in $F$. Its second derivative is zero for $F\cdot v<0.9$ and
$2\cdot C\cdot 0.9^2/F^3$ for $F\cdot v>0.9$. In the latter case $F>0.9$, so we
obtain an upper bound of $2\cdot C/0.9<1.25$ on both pieces. Since
$|\partial F/\partial y|\le 1$, the same bound applies in $y$.
\item Among the remaining terms, only $(-d)^+\cdot y^2\cdot\int_0^1 u\cdot f(u)\du$
has a nonzero pure second derivative. We bound it by $(-d)^+\le1/4$.
\end{itemize}
We have $3+3+1.25+1/4<8$. For each term, subtracting half its curvature bound times the
square of the coordinate gives a concave function. Indeed, the derivative is continuous
and nonincreasing on each piece. Averaging preserves concavity. Thus for either coordinate
of $\underline W$, fixing the other and writing $g$ for the resulting function, we have
$g(x)-4x^2$ concave. On an interval $[x,x+h]$ we obtain
\begin{equation*}
 g\left(x+t\cdot h\right)
 \ge\left(1-t\right)\cdot g(x)+t\cdot g\left(x+h\right)
 -4\cdot t\cdot\left(1-t\right)\cdot h^2
 \ge\min\left\{g(x),g\left(x+h\right)\right\}-h^2
 \qquad\forall t\in\left[0,1\right].
\end{equation*}
Applying this along $y$ and then along $\ell$ gives
\begin{equation*}
 \underline W\left(y,\ell\right)\ge
 \min_{\text{corners}}\left\{\underline W\right\}
 -\left(y_+-y_-\right)^2-\left(\ell_+-\ell_-\right)^2 .
\end{equation*}

\subsection{A lower bound at each corner}

Fix a corner $(y,\ell)$. We need a bound uniform in $f$ even though the term
$\Lambda_r(z)$ depends on the entire function through $z=\int_0^1 f(u)\du$.
We use the same concavity calculation as in Lemma~\ref{lem:window}.
For each $u\in[0,r]$ we take $x=(\ell-y\cdot u)/\gamma\in[0,1/\gamma]$.
Then $z\mapsto z\cdot\phi(z\cdot x)$ is concave on $[0,1]$, so $\Lambda_r$ is convex.
For any $z_0\in[0,1]$ we have
\begin{equation*}
 \Lambda_r(z)\ge\Lambda_r\left(z_0\right)-z_0\cdot\Lambda_r'\left(z_0\right)
 +\Lambda_r'\left(z_0\right)\cdot\int_0^1 f(u)\du .
\end{equation*}
Now we may minimize separately at each $u$ over $v=f(u)\in[f_-,1]$. We define
\begin{equation*}
 m(u)=\min_{v\in\left[f_-,1\right]}
 \left\{B\cdot F(u)\cdot v^2+C\cdot\frac{\left(\left(F(u)\cdot v-0.9\right)^+\right)^2}{F(u)}
 -\left(A(u)-\Lambda_r'\left(z_0\right)\right)\cdot v\right\}.
\end{equation*}
We set $x=F(u)\cdot v$ and multiply the objective by $F(u)>0$. Setting the
derivative in $x$ to zero on each piece gives the unconstrained minimizer
\begin{equation*}
 \begin{cases}
 \dfrac{A(u)-\Lambda_r'\left(z_0\right)}{2\cdot B}
 &\text{if } A(u)-\Lambda_r'\left(z_0\right)\le 1.8\cdot B,\\[7pt]
 \dfrac{A(u)-\Lambda_r'\left(z_0\right)+1.8\cdot C}{2\cdot\left(B+C\right)}
 &\text{otherwise}.
 \end{cases}
\end{equation*}
We project this point onto $[F(u)\cdot f_-,F(u)]$ and evaluate the original
objective at $v=x/F(u)$.

For fixed $v$, all terms in the minimum except the one with $C$ are affine in $u$.
Since $F'(u)=y$, we can use the preceding curvature calculation to bound the second
derivative in $u$ by $2\cdot C\cdot y^2/0.9$. After subtracting $C\cdot y^2\cdot u^2/0.9$,
we have a concave function for each $v$. Their pointwise minimum is also concave.
We integrate its chords on $N$ equal intervals. For $u^2$ the trapezoidal sum exceeds the
integral by $1/(6\cdot N^2)$, so we get
\begin{align*}
 \underline W\left(y,\ell\right)\ge{}&
 \kappa\cdot G(y)+d^+\cdot\left(\ell-1+\gamma\right)+\Lambda_r\left(z_0\right)
 -z_0\cdot\Lambda_r'\left(z_0\right)\\
 &+\frac{m(0)+2\cdot\sum_{j=1}^{N-1}m\left(j/N\right)+m(1)}{2\cdot N}
 -\frac{C\cdot y^2}{6\cdot 0.9\cdot N^2}.
\end{align*}

\subsection{Reproducing the calculation}

We evaluate every quantity using exact integers and fractions.
\begin{itemize}
\item For $y>0$, we integrate each monomial in $\phi$ using
\begin{equation*}
 \int_0^r \left(\frac{\ell-y\cdot u}{\gamma}\right)^j\du
 =\frac{\ell^{j+1}-\left(\ell-y\cdot r\right)^{j+1}}{\left(j+1\right)\cdot y\cdot\gamma^j}
 \qquad \forall j\in\left\{1,2,3,4,5\right\},
\end{equation*}
while at $y=0$ the integral equals $r\cdot(\ell/\gamma)^j$.
\item Expanding $1/F(u)$ as a geometric series and bounding the tail using $j+1\ge 49$ gives
\begin{equation*}
 \sum_{j=0}^{47}\frac{y^j}{j+1}\le G(y)\le
 \sum_{j=0}^{47}\frac{y^j}{j+1}+\frac{y^{48}}{49\cdot\left(1-y\right)}
 \qquad\forall y\in\left[0,\gamma\right].
\end{equation*}
We use the lower bound for $G(y)$ and the upper bounds for $G(\gamma)$ and $G(0.1)$ in
$c$. Thus we decrease the coefficient of $z$ before taking the tangent,
which is valid since $z\ge 0$.
\item At the rectangle's center $(y,\ell)$, if $\ell<y$ we set $d=\mu(y_-)-1/4$.
Otherwise we project $(0.385\cdot\ell-0.43\cdot y)/(1-y)$ onto $[\mu(y_-)-1/4,\mu(y_+)]$.
\item At each corner, we set
\begin{equation*}
 z_0=0.64+0.18\cdot\left(y+\left(\ell-y-0.4\right)^2\right)\in\left[0,1\right).
\end{equation*}
(Any $z_0\in[0,1]$ yields a valid lower bound by convexity of $\Lambda_r$.)
\end{itemize}

We start from $[0,\gamma]\times[0,1]$ at depth $0$. On each rectangle with a
nonempty interval for $d$, we use $N=128$ and round each $m(j/N)$ down to a multiple
of $10^{-12}$. We certify the rectangle if the minimum corner bound minus
$\left((y_+-y_-)^2+(\ell_+-\ell_-)^2\right)$ is at least $10^{-8}$. Otherwise, or if the interval
for $d$ is empty, we bisect the longer side, choosing $\ell$ on ties. We recurse on
both closed halves and report failure if a rectangle at depth $48$ is uncertified.
We certify $5685$ rectangles to a maximum depth of $23$. The smallest certified
bound, multiplied by $10^{12}$ and rounded down, is $10464$. This proves
Lemma~\ref{lem:cert}.

\clearpage
\input{optimality}

\end{document}

%% file: optimality.tex
\section{Optimality among non-adaptive algorithms}\label{app:optimality}
\setcounter{equation}{0}
\begingroup
\allowdisplaybreaks[1]

Let $\rho_{\mathrm{NA}}=\inf_{\nn}q^*(\nn)$. By Section~\ref{sec:summary}, the fixed point earns
$q^*(\nn)\cdot\E[X^*]$ on every instance $\nn$. To prove optimality, it suffices to construct, for every $\eta>0$,
an instance $\jj$ on which every non-adaptive algorithm satisfies
\begin{equation*}
 \E[\ALG]\le(\rho_{\mathrm{NA}}+\eta)\cdot\E[X^*].
\end{equation*}
We will also show that $\rho_{\mathrm{NA}}<0.7223$.

\subsection{Overview of the proof}

Our algorithm gives two realizations of the same variable identical windows whenever they have the same winning probability, even if their values differ substantially. On a particular instance, a competing algorithm may earn more by favoring the larger realization. To prove worst-case optimality, we exploit the freedom to choose the values of the realizations so that no such tradeoff is profitable.

Fix a finite-support instance $\nn$ with $q^*=q^*(\nn)\le 0.7223$. Recall that our algorithm uses the realized values only through their winning probabilities. Once we have computed the fixed-point windows on $\nn$, we can keep these windows and assign a new value $v_i(x)\ge0$ to each realization $X_i=x$. We will refer to these new values as \emph{prices}.

Replacing each $X_i$ by $v_i(X_i)$ gives another instance, on which our algorithm may compute entirely different windows. We will keep the windows computed on $\nn$ and construct the prices so that these windows maximize an auxiliary objective defined below. The key is to design this objective so that we can subsequently construct another instance $\jj$ on which the expected reward of every non-adaptive algorithm is upper-bounded by its auxiliary objective.

For our original windows, by \eqref{eq:balance}, the expected price of the selected realization is
\begin{equation*}
 \sum_{i=1}^n\E\left[v_i(X_i)\cdot q^* r_i(X_i)\right]
 = q^*\cdot\E\left[v_I(X_I)\right],
\end{equation*}
where $I$ is the index of the original winner. Here we have complete freedom in choosing the prices, even if they change the ordering of the realizations. Indeed, the prophet's expected reward under the new prices satisfies
\begin{equation*}
 \E\left[\max_{i\in[n]}v_i(X_i)\right]\ge\E\left[v_I(X_I)\right].
\end{equation*}
Thus if we could make the original windows maximize the expected price selected, we would immediately obtain an upper bound of $q^*$ on the competitive ratio.

There is, however, little incentive to wait under such an objective. For example, for an instance with a single deterministic variable of positive price, it is always optimal to accept it upon arrival, regardless of its prescribed window length. Recall that the fixed point satisfies another equality in \eqref{eq:balance}, namely $\E[\tau]=q^*$. This allows us to additionally reward waiting while preserving the same factor $q^*$. Our goal is to choose prices such that every non-adaptive rule $A$ using only the index, realization and arrival time satisfies
\begin{equation}\label{opt:goal}
 \sum_{i=1}^n\E\left[v_i(X_i)\cdot\1_{\{A\text{ selects }i\}}\right]+\E_A[\tau]
 \le q^*\cdot\left(\E[v_I(X_I)]+1\right).
\end{equation}
Our windows attain equality for \emph{every} choice of prices.

\paragraph{An LP formulation.}
We can interpret \eqref{opt:goal} through LP duality. Consider the linear program that maximizes the common factor $q$ over distributions of non-adaptive rules subject to
\begin{equation*}
 \Pr[\text{select }i\mid X_i=x]\ge q\cdot r_i(x)
 \qquad\forall i\in[n],\ x\in\operatorname{supp}(X_i),
 \qquad\text{and}\qquad \E[\tau]\ge q.
\end{equation*}
By \eqref{eq:balance}, our algorithm gives a feasible primal solution at $q=q^*$ with all constraints tight. The prices $v_i(x)$ correspond to the dual variables for the selection constraints, measured in units of the dual variable for the waiting constraint. Indeed, multiplying each selection constraint by $v_i(x)\cdot\Pr[X_i=x]$, summing over all realizations and adding the waiting constraint gives
\begin{equation*}
 \sum_{i=1}^n\E\left[v_i(X_i)\cdot\1_{\{\text{select }i\}}\right]+\E[\tau]
 \ge q\cdot\left(\E[v_I(X_I)]+1\right).
\end{equation*}
Thus finding prices satisfying \eqref{opt:goal} amounts to constructing a matching dual solution.

\paragraph{From LP optimality to competitive ratio.}
The key observation is that we can use the dual prices to construct a new instance $\jj$ such that every non-adaptive algorithm on $\jj$ induces a rule $A$ on $\nn$ whose auxiliary objective is at least the algorithm's expected reward on $\jj$. Since \eqref{opt:goal} holds for every rule $A$, we can upper bound the algorithm's expected reward on $\jj$, even if it may violate some of the above constraints and earn more than our algorithm on $\nn$.

Specifically, we construct $\jj$ as follows: first replace each realization $X_i=x$ by its price $v_i(x)$, then add an independent variable that realizes $H$ with probability $1/H$ and zero otherwise, for sufficiently large $H$. Consider any non-adaptive algorithm on $\jj$ that uses only the index, realization and arrival time. Ignoring the extra variable, its eligibility rules induce a rule $A$ on $\nn$.
Its expected reward from the original variables is at most the first term on the left of \eqref{opt:goal}. Furthermore, conditional on a run of $A$ with stopping time $\tau$, the extra variable can contribute at most $H\cdot(\tau/H)=\tau$ in expectation.

On the other hand, the prophet can take $H$ whenever it appears and the price of the original winner otherwise. Consequently, by \eqref{opt:goal}, every such algorithm has competitive ratio on $\jj$ at most
\begin{equation*}
 \frac{q^*\cdot\left(\E[v_I(X_I)]+1\right)}{(1-1/H)\E[v_I(X_I)] + 1}
 \le \frac{q^*}{1-1/H}.
\end{equation*}
Taking $H$ arbitrarily large and choosing $\nn$ with $q^*(\nn)$ arbitrarily close to $\rho_{\mathrm{NA}}$ proves optimality.

\paragraph{Constructing the matching dual solution.}
Recall that our windows attain equality in \eqref{opt:goal} for every choice of prices. Thus our objective is to choose the prices so that no other rule can increase the expected price of the selected realization by more than the expected waiting time it sacrifices. This suggests setting the price of each realization to be the \emph{marginal cost} of increasing its selection probability, measured in expected waiting time.

\begin{enumerate}
 \item \emph{Choosing the prices (Sections~\ref{opt:sec:prices}--\ref{opt:sec:windows}).}
 The difficulty in computing this marginal cost is that extending the window of one realization may decrease the selection probabilities of its rivals. We must therefore account for the additional waiting time sacrificed to restore all other selection probabilities.

 Fortunately, we already have an algorithm for this purpose. We generalize the update in Section~\ref{sec:update} to accommodate a separate target selection probability for each realization. This allows us to express the expected waiting time sacrificed, $1-\E[\tau]$, as a function $\Phi$ of the selection probabilities. We choose the prices to be the partial derivatives of $\Phi$ at our fixed point.

 \item \emph{Comparing window rules (Sections~\ref{opt:sec:competitor}--\ref{opt:sec:slack}).}
 With this choice of prices, \eqref{opt:goal} for window rules becomes precisely the tangent inequality for $\Phi$ at our fixed point. Unfortunately, $\Phi$ can fail to be convex when the algorithm almost always selects a variable. This motivates us to establish convexity on a restricted domain, where the probability of no selection is at least some $\varepsilon>0$.

 The key observation is that although extending one window affects the selection probabilities of all its rivals, extending all windows simultaneously simply moves the existing eligible arrivals earlier while preserving their relative order. This allows us to analyze the combined effect of all rival windows and establish convexity via diagonal dominance.

 \item \emph{Comparing arbitrary rules (Sections~\ref{opt:app:price}--\ref{opt:finish}).}
 It suffices to consider a rule maximizing the left side of \eqref{opt:goal}. We show that the derivative bound underlying the diagonal dominance in Step 2 also forces such a maximizer to use windows, provided that its probability of no selection is at least $\varepsilon$.

 To establish the latter condition, we exploit the fact that the prescribed windows and the maximizing rule use the same prices. Extending all windows simultaneously gives an identity relating these prices to the probability of no selection, which we show also holds for a maximizing rule with arbitrary eligibility sets. Using this identity, we show that a substantial increase in the probability of selection would require one variable to qualify much more frequently. This in turn requires a substantial decrease in the expected reward from its rivals, which we rule out using the rivals' prices.
\end{enumerate}

The choice of $\varepsilon$ reflects a tradeoff between Steps 2 and 3. Increasing $\varepsilon$ shrinks the region on which we need to establish convexity, but requires a stronger lower bound on the probability of no selection under a maximizing rule. Two polynomial inequalities, verified in Section~\ref{opt:app:check}, establish that both steps hold at $\varepsilon=0.172$. The entire optimality proof is independent of the lower bound in Section~\ref{sec:lower}.

\subsection{Step 1a. A linear program for selection and waiting}\label{opt:sec:prices}

A \emph{type} $z=(i,x)$ specifies the variable and its realization. Write $z\in i$ for a type of $i$ and
$m_z=\Pr[X_i=x]>0$ for its probability. For each type we record the probabilities that it supplies the maximum and
that it is selected by $A$, both including the probability of the realization itself.
\begin{equation*}
 w_z=\Pr[X_i=x,I=i]=m_z\cdot r_i(x),\qquad G_z(A)=\Pr[X_i=x,\ A\text{ selects }i].
\end{equation*}
In particular, $\sum_z w_z=1$. The fixed-point windows $L^0$ satisfy $G(L^0)=q^*w$ and $\E_{L^0}[\tau]=q^*$.

\paragraph{The primal and dual programs.}
Let $\mathcal A$ be the set of deterministic rules that specify a measurable set of eligible times for each type
and accept the first eligible arrival. Each $A\in\mathcal A$ gives a column $(G(A),\E_A[\tau])$ of the following
linear program. A shared random seed induces a distribution $\xi$ over $\mathcal A$. Write
$G(\xi)=\E_{A\sim\xi}[G(A)]$ and $\E_\xi[\tau]=\E_{A\sim\xi}[\E_A[\tau]]$.

Allowing mixtures, we maximize the common factor guaranteed simultaneously for every type and for the expected
stopping time.
\begin{equation}\tag{P}\label{opt:primal}
\begin{aligned}
 \text{maximize}\quad &q\\
 \text{subject to}\quad &G_z(\xi)\ge q w_z \qquad\text{for every type }z,\\
 &\E_\xi[\tau]\ge q,\\
 &\xi\ge0,\qquad\int_{\mathcal A}\dd\xi(A)=1.
\end{aligned}
\end{equation}
The fixed point is feasible at $q=q^*$, with equality in all the inequalities on selection and waiting. Give the
selection of type $z$ weight $\bar v_z\ge0$ and waiting time weight $\lambda\ge0$. Taking the weighted sum of the
constraints gives
\begin{equation*}
 q\cdot(\bar v\cdot w+\lambda) \le \bar v\cdot G(\xi)+\lambda\E_\xi[\tau] \le \sup_{A\in\mathcal A}\{\bar v\cdot G(A)+\lambda\E_A[\tau]\}.
\end{equation*}
Here the dot denotes the usual inner product. Normalizing the coefficient of $q$ to one, we obtain the dual
program
\begin{equation}\tag{D}\label{opt:dual}
\begin{aligned}
 \text{minimize}\quad &d\\
 \text{subject to}\quad &\bar v\cdot G(A)+\lambda\E_A[\tau]\le d\qquad\text{for every }A\in\mathcal A,\\
 &\bar v\cdot w+\lambda=1,\qquad \bar v,\lambda\ge0.
\end{aligned}
\end{equation}
For every normalized choice of weights, the fixed point attains
\begin{equation}\label{opt:tight}
 \bar v\cdot G(L^0)+\lambda\E_{L^0}[\tau] =q^*(\bar v\cdot w+\lambda)=q^*.
\end{equation}
Thus it suffices to find weights for which $L^0$ maximizes the weighted reward. When $\lambda>0$, measuring prices
in units of waiting time gives $v_i(x)=v_z=\bar v_z/\lambda$ for $z=(i,x)$ and reduces dual feasibility at $d=q^*$
to \eqref{opt:goal}.

\paragraph{From dual feasibility to an instance.}
A competing algorithm may sacrifice some of the guarantees in \eqref{opt:primal} to improve others. We realize the
dual weights as values on a new instance so that the dual bound applies to every such algorithm.

\begin{lemma}\label{opt:transfer}
For any feasible $(\bar v,\lambda,d)$ in \eqref{opt:dual} and any $\eta>0$, there is a finite-support instance on
which every non-adaptive algorithm earns at most $(d+\eta)$ times the prophet's expected reward.
\end{lemma}
\begin{proof}
\emph{Paying for selection and waiting.} Replace the value of each type $z$ by $\bar v_z$. If $M$ is the maximum
of the new values, then $\E[M]\ge\bar v\cdot w$ by considering the new value of the original winner. Add an
independent variable worth $H$ with probability $\lambda/H$ and zero otherwise, with $H>\max\{1,\max_z\bar v_z\}$.
The prophet earns
\begin{equation*}
 \lambda+(1-\lambda/H)\E[M]\ge(1-\lambda/H)(\lambda+\bar v\cdot w)=1-\lambda/H.
\end{equation*}

First consider a rule using only the index, value and time. Fix its seed. We may reject the extra variable's zero
realization and take $H$ whenever possible. Deleting this variable leaves the eligibility sets of the original
types unchanged. They define a column $A$ of \eqref{opt:primal}, with the same eligibility set for types of a
variable that now have equal value. Conditional on the run of $A$, we select $H$ with probability $\lambda\tau/H$.
Selecting $H$ can only reduce the contribution from the original variables. Thus
\begin{equation*}
 \E[\ALG]\le\bar v\cdot G(A)+H\cdot\E_A[\lambda\tau/H] =\bar v\cdot G(A)+\lambda\E_A[\tau]\le d.
\end{equation*}

\emph{Allowing the arrival step.} Let $k$ count the variables including the extra one. Add $N-k$ variables of
value zero, which we may always reject. Consider a rule that also uses the arrival step. We can simulate it using
only the step, index, value and seed. Indeed, the sorted list of $N$ independent uniform times is independent of
the permutation. Sample that list as part of the seed and supply its $j$th entry at step $j$.

To apply the preceding bound, give the $k$ variables fresh independent uniform times $t_i$. Use
$\lceil Nt_i\rceil$ as the step of variable $i$, with step one at $t_i=0$. This defines a rule using only the
index, value, time and seed. Conditional on distinct steps, the steps have the distribution of the $k$ positions
in a uniform permutation and their order agrees with the order of the times. Thus conditional on distinct steps
the simulated rule earns exactly the expected reward of the rule on the padded instance. Otherwise it earns at
least zero. By the union bound, for $N>\binom{k}{2}$,
\begin{equation*}
 \left(1-\frac{\binom{k}{2}}{N}\right)\E[\ALG_{\mathrm{padded}}] \le\E[\ALG_{\mathrm{simulated}}]\le d.
\end{equation*}
The prophet's expected reward is still at least $1-\lambda/H$. Taking $H$ and then $N$ sufficiently large proves
the lemma.
\end{proof}

\subsection{Step 1b. Choosing the prices from the window update}\label{opt:sec:windows}

In \eqref{eq:update-L}, we extend the window for $X_i=x$ until the probability of selecting $i$ conditional on
$X_i=x$ reaches $q\cdot r_i(x)$ with the rival windows fixed. After multiplication by $m_z$, the target becomes
$qw_z$. We now allow a separate target $g_z$ for each type and write $L(g)$ for the resulting vector of window
lengths. We will show that the prices in \eqref{opt:goal} are given by
\begin{equation}\label{opt:rate}
 v^0=q^*\cdot\left.\frac{\mathrm d}{\mathrm d q}L(qw)\right|_{q=q^*}.
\end{equation}
Thus a type receives a higher price when its window must grow faster to accommodate an increase in the common
factor.

\paragraph{Prescribing the selection probabilities.}
Measure time by the remaining time $u=1-t$. For $z=(i,x)$ write $L_z=L_i(x)$. We abbreviate the random length
$L_i(X_i)$ and the random price $v_i(X_i)$ to $L_i$ and $v_i$, respectively. An eligible arrival of type $z$ has
density $m_z\1_{\{0<u<L_z\}}$ in this coordinate. We call such an arrival an \emph{offer}. The first eligible
arrival is the offer with largest $u$, and its remaining time, counted as zero on failure, is the waiting time we
give up.

We will interpolate between selection vectors, and we have no a priori bound of one on the resulting lengths. We
therefore allow the same densities on $u\ge0$. Independently for each $i$, we draw at most one offer, assigning
the remaining probability to no offer. The total mass of offers of $i$ is $\sum_{z\in i}m_zL_z=\E[L_i]$, so the
necessary and sufficient conditions are $L_z\ge0$ for every $z$ and $\E[L_i]\le1$ for every $i$. In particular,
$m_z$ remains the original type probability and $m_z L_z$ is the probability of an offer of that type.

Let $Q_i(u)$ be the probability that $i$ makes no offer with more than $u$ units of time remaining. For a set
$R\subseteq[n]$ the corresponding probability is $Q_R(u)$, where
\begin{equation*}
 Q_i(u)=1-\E[(L_i-u)^+],\qquad Q_R(u)=\prod_{j\in R}Q_j(u),\qquad Y_R=Q_R(0).
\end{equation*}
Thus $Y_R$ is the probability of no offer from $R$. For products over all variables we omit the subscript. A minus
sign indicates the indices deleted from $[n]$, as in $Q_{-i}$ and $Q_{-ij}$. Empty products equal one. On the
original horizon, $Q_i(u)=1-P_i(1-u)$ and $Q(u)=S(1-u)$.

An offer from $i$ at $u$ is selected with probability $Q_{-i}(u)$. The probability that the largest remaining time
of any offer exceeds $u$ is $1-Q(u)$. Integrating gives the selection probabilities $G_z(L)$ and the expected
waiting time sacrificed, denoted by $\ell(L)$.
\begin{equation}\label{opt:cost}
 G_z(L)=m_z\int_0^{L_z}Q_{-i}(u)\du,\qquad \ell(L)=\int_0^\infty(1-Q(u))\du,\qquad \sum_z G_z(L)=1-Y.
\end{equation}
For windows on $[0,1]$, $\ell(L)=1-\E_L[\tau]$. The following extension of the update in Section~\ref{sec:update}
gives a unique set of windows for each vector of targets.

\begin{lemma}\label{opt:inverse}
For $g\ge0$ with $\sum_zg_z<1$ there is a unique vector of lengths $L(g)$ with $G(L(g))=g$. Any windows with
$G(L)\ge g$ satisfy $L\ge L(g)$ coordinatewise.
\end{lemma}
\begin{proof}
Start with empty windows. Given $L$, choose the new lengths $L'_z$ simultaneously by holding the rivals fixed in
each equation.
\begin{equation*}
 m_z\int_0^{L'_z}Q_{-i}(u)\du=g_z\qquad(z\in i).
\end{equation*}
For $Y>0$ each integral increases strictly to infinity. Longer rival windows decrease $Q_{-i}$ weakly, so the
update is monotone and the iterates increase from zero. Moreover, if $G(\widetilde L)\ge g$ and
$L\le\widetilde L$, then
\begin{equation*}
 m_z\int_0^{\widetilde L_z}Q_{-i}(u)\du\ge G_z(\widetilde L)\ge g_z,
\end{equation*}
so $L'\le\widetilde L$.

To check feasibility, consider the lengths $L(a)=(1-a)L+aL'$ for $0\le a\le1$ and denote the associated products
by $Q_R^{(a)}$. As long as the lengths are feasible, for each $z\in i$ we have
\begin{equation*}
 G_z(L(a))=m_z\int_0^{L_z(a)}Q_{-i}^{(a)}(u)\du \le m_z\int_0^{L'_z}Q_{-i}(u)\du=g_z.
\end{equation*}
Thus $Q^{(a)}(0)\ge1-\sum_zg_z>0$ by \eqref{opt:cost}. A first point with $\sum_{z\in i}m_zL_z(a)=1$ would have
$Q^{(a)}(0)=0$. This proves feasibility. The integrand in every update is at least $1-\sum_z g_z$, so
$L'_z\le g_z/(m_z(1-\sum_{z'}g_{z'}))$. The increasing lengths therefore converge. By continuity of the integrals
the limit solves $G(L)=g$. Every other solution dominates this limit and has the same positive product
$\prod_i(1-\E[L_i])=1-\sum_zg_z$. Since every type has positive mass, all lengths agree.
\end{proof}

\paragraph{The cost of a change in the targets.}
Longer windows can only increase $\ell$. Thus by Lemma~\ref{opt:inverse}, the minimum cost of meeting $g$ with
windows is $\Phi(g):=\ell(L(g))$. For the fixed point, $g^0:=G(L^0)=q^*w$ and $\Phi(g^0)=1-q^*$. A change from
$g^0$ to $g$ gains $v\cdot(g-g^0)$ in expected price and costs $\Phi(g)-\Phi(g^0)$ in waiting time. This suggests
pricing each type at the marginal cost of increasing its target while keeping all other targets fixed.

Let $J$ be the derivative of $G$ with respect to $L$. Extending the window of type $z\in i$ adds offers at its
endpoint. Extending the window of a rival type $z'\in j$ decreases $Q_j$ at rate $m_{z'}$ below $L_{z'}$.
Differentiating \eqref{opt:cost} gives
\begin{equation}\label{opt:jac}
 \partial_{L_z}\ell=G_z,\qquad J_{zz'}=\1_{\{z=z'\}}m_zQ_{-i}(L_z) -\1_{\{i\ne j\}}m_zm_{z'}\int_0^{\min(L_z,L_{z'})}Q_{-ij}(u)\du.
\end{equation}
Here $\partial_{L_z}\ell=G_z$ since extending $L_z$ decreases $Q(u)$ at rate $m_zQ_{-i}(u)$ for $u<L_z$. The
formula for $J$ is symmetric. Summing the integrals in row $z$ and using $Q_j'(u)=\Pr[L_j>u]$ almost everywhere,
we get
\begin{equation}\label{opt:rows}
 \sum_{z'}J_{zz'}=m_z\left(Q_{-i}(L_z)-\int_0^{L_z}Q_{-i}'(u)\du\right)=m_zY_{-i}.
\end{equation}
The off-diagonal entries are nonpositive. If $Ja\ge0$ and $a_z$ is a negative minimum, then
$(Ja)_z\le m_zY_{-i}a_z<0$ for $Y>0$. Hence $Ja\ge0$ implies $a\ge0$, so $J$ is invertible and $J^{-1}\ge0$
entrywise.

The map $g\mapsto L(g)$ is continuous. Indeed, the bound in the proof of Lemma~\ref{opt:inverse} keeps the lengths
bounded near $g$, and every subsequential limit solves the same equations. If the targets change by $h$ and the
lengths by $\Delta L$, then
\begin{equation*}
 h=J\Delta L+o(\|\Delta L\|),\qquad \Delta L=J^{-1}h+o(\|h\|).
\end{equation*}
The second equality follows from invertibility, which gives $\|\Delta L\|=O(\|h\|)$. Thus $L(g)$ has continuous
derivative $J^{-1}$, with one-sided derivatives in feasible directions at the boundary. By $\nabla_L\ell=G$ and
symmetry of $J$,
\begin{equation}\label{opt:marginal}
 \mathrm d\Phi(g)[h]=g\cdot J^{-1}h=v(g)\cdot h,\qquad v(g)=J(L(g))^{-1}g\ge0.
\end{equation}
In particular, differentiating $G(L(qw))=qw$ gives $\frac{\mathrm d}{\mathrm d q}L(qw)=J^{-1}w$ at $L(qw)$. Since
$g^0=q^*w$, this proves \eqref{opt:rate} for $v^0=v(g^0)$.

\paragraph{Uniqueness of the prices at equality.}
The weighted reward of $L(g)$ is $\bar v\cdot g+\lambda(1-\Phi(g))$. To use its derivatives at $g^0$ in the
original problem, we check that the windows remain on $[0,1]$ under small feasible changes in $g^0$.

Each $L_z^0$ is strictly below one. Otherwise $P_i$ would be positive on an interval for $z\in i$, and we would
have
\begin{equation*}
 G_z(L^0)=m_z\int_0^1 S_{-i}(t)\dt >m_z\int_0^1 S(t)\dt=m_z q^*\ge q^* w_z,
\end{equation*}
contrary to \eqref{eq:balance}. By continuity we can vary any positive $g_z^0$ in either direction while keeping
all lengths below one. For $L^0$ to maximize the weighted reward, we must have $\bar v_z=\lambda v_z(g^0)$ in each
such coordinate. If $g_z^0=0$, then $L_z^0=0$, so row $z$ in \eqref{opt:jac} gives $v_z(g^0)=0$. The right
derivative $\bar v_z-\lambda v_z(g^0)=\bar v_z$ must be nonpositive and hence zero. Normalization in
\eqref{opt:dual} now forces
\begin{equation}\label{opt:prices}
 v^0=v(g^0),\qquad \lambda=\frac1{1+v^0\cdot w},\qquad \bar v=\lambda v^0.
\end{equation}

\paragraph{An identity for the mean prices.}
For any prescribed windows with $Y>0$, take $v=v(G(L))$ and write $c_i=\E[v_i]$ for the mean price of variable
$i$. Increasing all lengths by the same amount gives a simple relation between the prices and the probability of
selection. Indeed, by symmetry of $J$ and \eqref{opt:rows},
\begin{equation}\label{opt:pricebalance}
 1-Y=\sum_z G_z(L)=\sum_z(Jv)_z=\sum_{i=1}^n Y_{-i}\sum_{z\in i}m_zv_z=\sum_{i=1}^n Y_{-i}c_i.
\end{equation}
Extending all windows moves the existing offers earlier without changing their order. The waiting time lost per
unit of extension is $1-Y$. The additional offers at the end contribute at rate $c_iY_{-i}$ for each $i$. In Step
3 we will compare rules with different eligibility sets at the same prices using this identity.

\subsection{Step 2a. Comparing windows by their continuation values}\label{opt:sec:competitor}

Using the prices from Step 1, the dual constraint for $A$ at $d=q^*$ becomes
\begin{equation}\label{opt:slack}
 v^0\cdot G(A)-\ell(A)\le v^0\cdot g^0-\Phi(g^0),\qquad \ell(A)=1-\E_A[\tau].
\end{equation}
For windows with selection probabilities $g$ and positive probability of no selection, Lemma~\ref{opt:inverse}
gives $\ell(A)=\Phi(g)$. Since $v^0=\nabla\Phi(g^0)$, we need precisely the tangent inequality
\begin{equation}\label{opt:supporting}
 \Phi(g)\ge\Phi(g^0)+v^0\cdot(g-g^0).
\end{equation}

\paragraph{The region of convexity.}
Consider two deterministic variables with lengths $a\le b$. By \eqref{opt:cost}, the cost is
\begin{align*}
 \ell(a,b)&=\int_0^a(1-(1-a+u)(1-b+u))\du+\int_a^b(b-u)\du\\
 &=\frac{a^2+b^2}2-\frac{a^2b}2+\frac{a^3}6.
\end{align*}
Choose $(0.6,0.9)$ and $(0.9,0.6)$ with equal probability. The probability of no selection is $0.04$ in either
case, the same as for $(0.8,0.8)$. By symmetry the average selection vector is $G(0.8,0.8)$. Yet
$\ell(0.6,0.9)=0.459<0.469\overline3=\ell(0.8,0.8)$. Hence $\Phi$ can fail to be convex even when the total
probability of selection is fixed.

In the example, a rival is almost certain to qualify. For the fixed points we need to consider, the probability of
no selection is at least $1-0.7223=0.2777$. This leaves room to compare the fixed point with rules that select
more frequently. Throughout the proof let $\varepsilon=0.172$. Our main result in Step 2 is the following.
\begin{theorem}\label{opt:convex}
The cost $\Phi(g)$ is strictly convex on $\{g\ge0:\sum_zg_z\le1-\varepsilon\}$.
\end{theorem}

To study the effect of changing one window, we fix the rivals of $i$ and compute the gain from making $i$ eligible
at a particular time. We allow arbitrary eligibility sets so that the same calculation applies in Step 3.

\paragraph{The reward from rejecting a variable.}
Fix nonnegative prices $v_z$, measured in units of waiting time. Accepting type $z$ with $u$ units remaining gives
net reward $v_z-u$ relative to waiting until the end. Selecting nothing gives zero. Fix $T>1$ larger than all
prices and all window lengths under consideration. On $[0,T]$ we allow a measurable eligibility function
$0\le\alpha_z(u)\le1$ for each type. As in Step 1, each variable independently makes at most one offer. The
density for type $z$ is $m_z\alpha_z(u)$ and the remaining mass gives no offer. A window has
$\alpha_z(u)=\1_{\{0<u<L_z\}}$. Every rule in $\mathcal A$ uses indicators supported on $[0,1]$.

Write $\widehat p_i$ for the density of offers from $i$ and $B_i$ for the corresponding density weighted by price.
Thus
\begin{equation*}
 \widehat p_i(u)=\sum_{z\in i}m_z\alpha_z(u),\qquad B_i(u)=\sum_{z\in i}m_zv_z\alpha_z(u),\qquad Q_i(u)=1-\int_u^T \widehat p_i(a)\dd a.
\end{equation*}
The constraint on each variable is $Y_i=Q_i(0)\ge0$. For the fixed point, $\widehat p_i(u)=p_i(1-u)$ almost
everywhere on $[0,1]$. For now assume $Y>0$, as we will justify for maximizing rules in Step 3.

Given no offer from $R$ above $u$, let $C_R(u)$ be $u$ plus the expected net reward from the first subsequent
offer from $R$, counting zero net reward if there is none. We use $C$ for the full set and $C_\varnothing(u)=u$.
Accepting a type of $i$ at $u$ is preferable to leaving the decision to its rivals precisely when
$v_z-u>C_{-i}(u)-u$, or $v_z>C_{-i}(u)$.

An offer of $j\in R$ at $a<u$ is selected from $R$ when no other variable of $R$ makes an offer above $a$. This
event together with the offer at $a$ already implies that we reach $u$. Multiplying the conditional net reward by
the probability of reaching $u$ gives
\begin{equation}\label{opt:conditional}
 Q_R(u)(C_R(u)-u)=\int_0^u\sum_{j\in R}Q_{R\setminus\{j\}}(a) (B_j(a)-a \widehat p_j(a))\dd a.
\end{equation}
Since $Q'_R=\sum_{j\in R}Q_{R\setminus\{j\}}\widehat p_j$, the waiting cost in the integral is
$\int_0^u a Q_R'(a)\dd a=uQ_R(u)-\int_0^u Q_R(a)\dd a$. Substituting and differentiating yields
\begin{equation}\label{opt:cont}
\begin{aligned}
 Q_R(u)C_R(u)&=\int_0^u\left(Q_R(a)+\sum_{j\in R}Q_{R\setminus\{j\}}(a)B_j(a)\right)\dd a,\\
 C_R'&=1+\sum_{j\in R}(B_j-\widehat p_jC_R)/Q_j.
\end{aligned}
\end{equation}
We omit the common argument $u$ in pointwise identities. Derivatives of absolutely continuous functions are taken
almost everywhere.

\paragraph{Changing the eligibility of one variable.}
Let $U_i(u)$ be the gain from including $i$ in the conditional expected net reward at $u$, weighted by the
probability $Q(u)$ of reaching $u$. Independence gives
\begin{equation}\label{opt:addition}
 U_i(u)=Q(u)(C(u)-C_{-i}(u)) =\sum_{z\in i}m_z\int_0^u\alpha_z(a)Q_{-i}(a)(v_z-C_{-i}(a))\dd a.
\end{equation}
Indeed, conditioning on no offer from $i$ above $u$ leaves the rivals' conditional reward unchanged. An offer of
type $z\in i$ at $a<u$ matters only if no rival offers above $a$. On this event it replaces $C_{-i}(a)-a$ in
expectation by $v_z-a$.

At $u=T$, the left side gives the entire change in expected net reward. We use the linear dependence of the right
side on $\alpha_z$ in two ways.
\begin{itemize}
\item \emph{Prescribed windows.} Extending the window of $z\in i$ adds offers at $L_z$. Differentiating the
objective using \eqref{opt:jac} and \eqref{opt:addition} gives
\begin{equation}\label{opt:cut}
 (Jv-G)_z=\partial_{L_z}(v\cdot G-\ell) =m_z Q_{-i}(L_z)(v_z-C_{-i}(L_z)).
\end{equation}
At the marginal prices $v=J^{-1}G$, the left side vanishes. Thus $v_z=C_{-i}(L_z)$ for every type.
\item \emph{A maximizing rule.} Keeping the rivals fixed, we may remove offers anywhere, and since $Y_i>0$ we can
increase eligibility on any sufficiently small set where $\alpha_z<1$. Thus for almost every $u$ we must have
\begin{equation}\label{opt:test}
 \alpha_z(u)=1\quad\text{if }v_z>C_{-i}(u),\qquad \alpha_z(u)=0\quad\text{if }v_z<C_{-i}(u).
\end{equation}
\end{itemize}
If $C_{-i}$ is strictly increasing, indifference at $L_z$ implies \eqref{opt:test} throughout the prescribed
window and its complement. Conversely, \eqref{opt:test} then forces a maximizing rule to use windows, up to null
sets.

\paragraph{The balance between selection and waiting.}
By \eqref{opt:addition}, $U_i'=Q_{-i}(B_i-\widehat p_i C_{-i})$. Under \eqref{opt:test}, only positive price
differences contribute, so
\begin{equation}\label{opt:gain}
 U_i(0)=0,\qquad U_i'=Q_{-i}\E[(v_i-C_{-i})^+]\ge0.
\end{equation}

To interpret the extension of \eqref{opt:pricebalance} to any $u$, imagine inserting a short interval at $u$.
Moving all preceding offers earlier costs waiting time at rate $1-Q(u)$. By \eqref{opt:addition}, making the
profitable types of $i$ eligible in that interval adds reward at rate $U_i'(u)$. The following identity shows that
these terms balance whenever \eqref{opt:test} holds and offers earn nonnegative net reward.

\begin{lemma}\label{opt:conservation}
Suppose $Y>0$, the rule satisfies \eqref{opt:test}, and all offers earn nonnegative net reward. For every
$u\in[0,T]$ we have
\begin{equation}\label{opt:K}
 Q+\sum_i U_i'=1,\qquad Y\left(1+\sum_i\frac{c_i}{Y_i}\right)=1.
\end{equation}
\end{lemma}
\begin{proof}
The expression for $U_i'$ in \eqref{opt:gain} is absolutely continuous in $u$. The derivative of
$\E[(v_i-C_{-i})^+]$ is $-\widehat p_i C_{-i}'$ almost everywhere. At ties $C_{-i}'$ vanishes almost everywhere on
the corresponding level set. Using \eqref{opt:cont} for $C_{-i}'$, we obtain
\begin{align*}
 \left(Q+\sum_i U_i'\right)' &=Q'+\sum_i\left(Q_{-i}'(B_i-\widehat p_i C_{-i})-Q_{-i}\widehat p_i C_{-i}'\right)\\
 &=Q'-\sum_i Q_{-i}\widehat p_i +\sum_{i\ne j}Q_{-ij}(\widehat p_jB_i-\widehat p_iB_j)=0.
\end{align*}
The double sum cancels in pairs. At $T$ we have $Q(T)=1$ and $C_{-i}(T)\ge T>\max_z v_z$ since all net rewards are
nonnegative. Thus $U_i'(T)=0$, proving the first identity. At zero, $C_{-i}(0)=0$ and $U_i'(0)=Y_{-i}c_i$.
Substitution gives the second identity.
\end{proof}

\paragraph{The derivative needed for convexity.}
At indifference, extending $L_z$ changes the marginal gain in \eqref{opt:cut} at rate
$-m_zQ_{-i}(L_z)C_{-i}'(L_z)$, since the rivals are fixed. Define
\begin{equation}\label{opt:weight}
 D_i(u)=Q_{-i}(u)C_{-i}'(u),\qquad D_i(0)=Y_{-i}+\sum_{j\ne i}Y_{-ij}c_j.
\end{equation}
The value at zero follows from \eqref{opt:cont} when every positive price is eligible near zero, as required by
\eqref{opt:test}. At points where the derivative is undefined we evaluate \eqref{opt:cont} using the specified
eligibility probabilities.

The following estimate is the main ingredient of Step 2. Positivity of $D_i$ will imply that the eligible sets of
a maximizer are windows. The factor $1/2$ gives the diagonal dominance needed for strict convexity in
Section~\ref{opt:sec:slack}.
\begin{lemma}\label{opt:slope}
Suppose $Y\ge\varepsilon$, the rule satisfies \eqref{opt:test}, and all offers earn nonnegative net reward.
For every $i\in[n]$,
\begin{equation}\label{opt:der}
 Q_{-i}(u)C_{-i}'(u)=D_i(u)>\tfrac12 D_i(0)\qquad\text{for almost every }u\in[0,T].
\end{equation}
At any interior point the same bound holds for every choice on ties permitted by
\eqref{opt:test}, evaluating the derivative by \eqref{opt:cont}.
\end{lemma}

To see the origin of $\varepsilon$, compare the two ends of the interval. Before any offers are possible,
$D_i(T)=1$. At the deadline, \eqref{opt:K} gives $Y_iD_i(0)=1-Y_{-i}c_i$. A price $v$ can qualify only in the last
$v$ units of time by nonnegativity of the net reward, so $1-Y_i\le c_i$. Consequently,
\begin{equation*}
 \frac{D_i(0)}2 =\frac{1-Y_{-i}c_i}{2Y_i} \le\frac{Y_{-i}(1+Y-Y_{-i})}{2Y} \le\frac{(1+Y)^2}{8Y}.
\end{equation*}
The last expression is below one for $Y>3-2\sqrt2=0.1715728\ldots$, motivating the choice $\varepsilon=0.172$. The
difficulty is to control the derivative at intermediate times, where conditioning on the absence of earlier offers
changes the distribution of the remaining rivals. For example, with a single deterministic rival of length $L<1$,
the conditional probability of a subsequent offer at remaining time $u\le L$ is $u/(1-L+u)$. Its derivative near
zero grows arbitrarily large as $L$ tends to one. Section~\ref{opt:sec:slope} proves Lemma~\ref{opt:slope} by
controlling this conditioning up to the first possible violation.

\subsection{Step 2b. Strict convexity of the cost}\label{opt:sec:slack}

We prove Theorem~\ref{opt:convex}. The marginal prices change as we move along a segment of selection
probabilities. At each point of the segment we first show that the windows satisfy the eligibility test at their
own prices. We then compute the change in the prices needed to keep each type indifferent at its endpoint.

\begin{lemma}\label{opt:prescribed}
Consider any windows $L$ with $Y\ge\varepsilon$ at prices $v=v(G(L))$. Every offer has nonnegative net reward, and
the windows satisfy \eqref{opt:test}.
\end{lemma}
\begin{proof}
Scale all lengths by $a\in[0,1]$ and recompute the marginal prices at each scale. A proportional increase in
the lengths gives at most the same proportional increase in each selection probability, since the rivals also
qualify more often. Indeed, substituting $au$ for the remaining time in \eqref{opt:cost} gives, for $a>0$,
\begin{equation*}
 \frac{G_z(aL)}{a}=m_z\int_0^{L_z}\prod_{j\ne i}\left(1-a\E[(L_j-u)^+]\right)\du.
\end{equation*}
The right side is nonincreasing in $a$. Differentiating the left side and using $J(aL)^{-1}\ge0$ entrywise gives
\begin{equation*}
 0\ge\frac{\mathrm d}{\mathrm d a}\frac{G(aL)}a=\frac{J(aL)(aL)-G(aL)}{a^2}
 \quad\Longrightarrow\quad v(G(aL))=J(aL)^{-1}G(aL)\ge aL.
\end{equation*}
Thus every eligible price covers the remaining time at its endpoint, and every offer earns nonnegative net
reward. At $a=0$ all lengths and prices vanish.

By \eqref{opt:cut}, each type is indifferent at its endpoint. We use the same scaling to show that each
$C_{-i}$ is increasing, which extends indifference at the endpoints to \eqref{opt:test} throughout the horizon.
The prices depend continuously on $a$ by \eqref{opt:jac}, and the probability of no offer stays at least
$\varepsilon$. Choose $T$ larger than all lengths and prices along this path.

The minimum of the one-sided values of $D_i(u)$ over all variables and times varies continuously with $a$. Indeed,
for $a>0$ the substitution $u=as$ fixes the intervals between consecutive distinct endpoints. On the closure of
each interval the formula \eqref{opt:cont} from its interior is continuous in $(s,a)$, with denominators at least
$\varepsilon$. Beyond the largest endpoint $D_i=1$. As $a$ tends to zero, all prices and lengths vanish and
\eqref{opt:cont} gives $D_i\to1$ uniformly.

At a first zero of this minimum all $C_{-i}$ would be nondecreasing. Indifference at each endpoint would then
imply \eqref{opt:test} at this scale. Every offer has nonnegative net reward, so
Lemma~\ref{opt:slope} would make all one-sided derivatives strictly positive, a contradiction. This proves the
claim at $a=1$.
\end{proof}

\paragraph{Changing one window and changing all windows.}
Consider a nonconstant segment $g(s)=g(0)+sh$ in the region of Theorem~\ref{opt:convex}. By \eqref{opt:marginal},
$\frac{\mathrm d}{\mathrm d s}\Phi(g(s))=h\cdot v(g(s))$. We will show that this derivative increases. We first
consider distinct positive lengths and handle ties and zero lengths at the end.

Write $L=L(g(s))$ and $v=v(g(s))$. By \eqref{opt:cut}, the gradient of $\ell-v\cdot G$ at fixed prices has entries
\begin{equation*}
 (G-Jv)_z=m_z Q_{-i}(L_z)(C_{-i}(L_z)-v_z),\qquad z\in i.
\end{equation*}
Let $H$ be the symmetric Hessian of $\ell-v\cdot G$ with respect to $L$ at fixed prices. At the marginal prices
$G-Jv=0$. Differentiating this equality along the segment, now allowing both $L$ and $v$ to change, gives
$H\dot L-J\dot v=0$. Since $h=J\dot L$ and $J$ is symmetric,
\begin{equation}\label{opt:second}
 \frac{\mathrm d^2}{\mathrm d s^2}\Phi(g(s)) =h\cdot\dot v=\dot L\cdot H\dot L.
\end{equation}
In particular, it suffices to prove that $H$ is positive definite. We compute its diagonal entries and row sums
separately.
\begin{itemize}
\item \emph{Extending one window.} The rivals stay fixed. Since $v_z=C_{-i}(L_z)$, differentiating the displayed
gradient gives $H_{zz}=m_zD_i(L_z)$.
\item \emph{Extending all windows.} For \emph{fixed} prices, summing the gradient by \eqref{opt:rows} gives
 \begin{equation*}
 \sum_{z'}(G-Jv)_{z'}=1-Y-\sum_j c_jY_{-j}.
 \end{equation*}
Differentiating this identity in $L_z$ changes $Y_i=1-\sum_{z'\in i}m_{z'}L_{z'}$ at rate $-m_z$. By symmetry of
$H$ we get
 \begin{equation*}
 \sum_{z'}H_{zz'}=m_z\left(Y_{-i}+\sum_{j\ne i}c_jY_{-ij}\right)=m_zD_i(0).
 \end{equation*}
\end{itemize}
By Lemmas~\ref{opt:prescribed} and~\ref{opt:slope}, the diagonal entry exceeds half the row sum. This gives strict
diagonal dominance as soon as we show that all off-diagonal entries are nonnegative.

\paragraph{The effect of extending a rival window.}
The relevant comparison is between the gain from including $j$ when $i$ is present and the gain when $i$ is
absent. The windows were chosen with both variables present, so the eligibility test directly controls only the
former gain.

\begin{lemma}\label{opt:matrix}
For the windows and prices in Lemma~\ref{opt:prescribed}, $D_i(u)\le D_i(0)$ almost everywhere. At distinct
positive lengths, $H_{zz'}\ge0$ whenever $z'\ne z$.
\end{lemma}
\begin{proof}
First, $C-C_{-j}=U_j/Q\ge0$ by \eqref{opt:gain}. We show that for $i\ne j$,
\begin{equation}\label{opt:removal}
 C_{-i}-C_{-ij}\ge C-C_{-j}\ge0.
\end{equation}
Subtract the four derivative formulas in \eqref{opt:cont}. The constant terms cancel. For each $k\ne i,j$ the
terms containing $B_k$ cancel as well, and the remaining terms cancel against the derivative of $Q_{-ij}$. Thus
\begin{equation*}
 \frac{\mathrm d}{\mathrm d u}\left(Q_{-ij}(C_{-i}+C_{-j}-C_{-ij}-C)\right) =Q_{-ij}\left(\frac{\widehat p_i}{Q_i}(C-C_{-j})+\frac{\widehat p_j}{Q_j}(C-C_{-i})\right)\ge0.
\end{equation*}
All four continuation values vanish at zero, proving \eqref{opt:removal}.

Fix a rival type $z'\in j$ and let $a=\min\{u,L_{z'}\}$ be the length of its window within $[0,u]$. In the
integral for $Q_{-i}(u)C_{-i}(u)$ in \eqref{opt:cont}, extending $L_{z'}$ decreases the factor $Q_j$ at rate
$m_{z'}$ on $[0,a]$. Removing this factor leaves the integral for $Q_{-ij}(a)C_{-ij}(a)$. The term containing
$B_j$ instead gains an endpoint contribution when $L_{z'}<u$. Thus for $u\ne L_{z'}$,
\begin{equation*}
 \frac{\partial_{L_{z'}}(Q_{-i}(u)C_{-i}(u))}{m_{z'}} =-Q_{-ij}(a)C_{-ij}(a)+\1_{\{L_{z'}<u\}}Q_{-ij}(a)v_{z'}.
\end{equation*}
Using $\partial_{L_{z'}}Q_{-i}(u)=-m_{z'}Q_{-ij}(u)\1_{\{u<L_{z'}\}}$ and $v_{z'}=C_{-j}(L_{z'})$ gives
\begin{equation}\label{opt:cross}
 \frac{Q_{-i}(u)}{m_{z'}}\partial_{L_{z'}}C_{-i}(u) =\begin{cases}
 Q_{-ij}(u)(C_{-i}(u)-C_{-ij}(u)),&u<L_{z'},\\
 Q_{-ij}(L_{z'})(C_{-j}(L_{z'})-C_{-ij}(L_{z'})),&u>L_{z'}.
\end{cases}
\end{equation}
Both expressions are nonnegative by \eqref{opt:removal}. At $u=L_z$ the left side multiplied by $m_zm_{z'}$ is
$H_{zz'}$ by \eqref{opt:cut}. Distinct types of $i$ do not affect each other's continuation, so their cross
derivatives vanish.

The diagonal and row sums now give $D_i(L_z)\le D_i(0)$ for $z\in i$ at distinct positive lengths. For Step 3 we
need this bound also between endpoints. Increase $u$ and every rival length by $\delta>0$. The values of $Q_j$ and
the densities at $a+\delta$ equal their old values at $a$ for each rival. Thus $Q_{-i}(u)$ is unchanged under this
shift, and the integral for $Q_{-i}C_{-i}$ gains only the interval $[0,\delta]$, where all rival types are
eligible. Differentiating at $\delta=0$ gives
\begin{equation*}
 D_i(u)+Q_{-i}(u)\sum_{j\ne i}\sum_{z'\in j}\partial_{L_{z'}}C_{-i}(u) =Y_{-i}+\sum_{j\ne i}Y_{-ij}c_j=D_i(0).
\end{equation*}
The sum on the left is nonnegative by \eqref{opt:cross}.
\end{proof}

\begin{proof}[Proof of Theorem~\ref{opt:convex}]
For distinct positive lengths the preceding calculation and Lemma~\ref{opt:matrix} give
\begin{equation*}
 H_{zz'}\ge0\quad(z'\ne z),\qquad 2H_{zz}>m_zD_i(0)=\sum_{z'}H_{zz'}.
\end{equation*}
At tied lengths take the limiting matrix from any fixed strict order of the endpoints. The signs and row sums pass
to the limit. For a positive tie, the limiting diagonal uses \eqref{opt:cont} with the tied rivals counted
according to that order. They are indifferent at the endpoint, so Lemma~\ref{opt:slope} gives the strict
inequality for every such order. At $L_z=0$, all rivals tied with $z$ have price zero by \eqref{opt:cut}, so
$H_{zz}=m_zD_i(0)$.

For any nonzero vector $a$, symmetry, the signs of the off-diagonal entries and $2a_z a_{z'}\ge-a_z^2-a_{z'}^2$
give
\begin{equation*}
 a\cdot Ha\ge\sum_{i=1}^n\sum_{z\in i} (2H_{zz}-m_zD_i(0))a_z^2>0.
\end{equation*}
It remains to justify \eqref{opt:second} along the segment. By the inverse calculation in
Section~\ref{opt:sec:windows}, $\dot L=J^{-1}h$ is continuous and bounded. Thus $L$ is Lipschitz in $s$.
Formula~\eqref{opt:jac} shows that $J$ is Lipschitz as well. Its inverse is bounded on the compact segment and
hence Lipschitz by $A^{-1}-B^{-1}=A^{-1}(B-A)B^{-1}$. It follows that $v=J^{-1}g$ is Lipschitz.

At almost every point where two lengths agree, their derivatives agree. Consequently the derivative of
$\min\{L_z,L_{z'}\}$ in \eqref{opt:jac} is the same for either ordering at almost every tie. At an interior
parameter value, a differentiable nonnegative length has derivative zero whenever it vanishes. We may therefore
use any limiting order in \eqref{opt:second} almost everywhere. Since $\dot L=J^{-1}h\ne0$, the absolutely
continuous function $h\cdot v$ has strictly positive derivative almost everywhere. This proves strict convexity.
\end{proof}

\subsection{Step 3a. Bounding the probability of no selection}\label{opt:app:price}

Theorem~\ref{opt:convex} gives \eqref{opt:supporting} for windows with $Y\ge\varepsilon$. To compare with an
arbitrary rule, we will prove that every maximizer of expected net reward has $Y>\varepsilon$.
Lemma~\ref{opt:slope} will then force its eligible sets to be windows.

Take any prescribed windows $L^0$ on $[0,1]$ with $Y^0\ge b:=1-0.7223=0.2777$. Fix their marginal prices
$v^0=v(G(L^0))$ and mean prices $c_i=\E[v_i^0]$. We maximize expected net reward over the rules on $[0,T]$ defined
in Section~\ref{opt:sec:competitor}. We use superscript $0$ for the prescribed windows and superscript $1$ for a
maximizing rule.

\paragraph{Bounds on the price of a single variable.}
Recall from \eqref{opt:pricebalance} that the contributions $s_i:=Y_{-i}^0c_i$ sum to $1-Y^0$. A large
contribution from $i$ leaves little room for its rivals. This limits the price of $i$ because its price at each
endpoint must equal the continuation value of its rivals.

\begin{lemma}\label{opt:mean}
For every $i$, $bc_i\le s_i(1-s_i)$ and hence $c_i\le1/(4b)<1$. More precisely, writing $\sigma=Y_{-i}^0$ for the
probability of no rival offer, we have, for $c_i>0$,
\begin{equation}\label{opt:sharp}
 \frac1{c_i}\ge \sigma+\frac b{1-b/\sigma}+\frac b2\log(1/\sigma).
\end{equation}
\end{lemma}
\begin{proof}
Write $\sigma=Y_{-i}^0$ and $a=\E[L_i^0]=1-Y^0/\sigma$. Each factor $Q_j^0(u)=1-\E[(L_j^0-u)^+]$ is concave on
$[0,1]$ and equals one at $u=1$. Summing the chord bounds for $\log Q_j^0$ over $j\ne i$ and using
\eqref{opt:weight} and \eqref{opt:pricebalance} gives
\begin{equation*}
 Q_{-i}^0(u)\ge\sigma^{1-u},\qquad D_i^0(0)=\sigma\left(1+\sum_{j\ne i}\frac{c_j}{Y_j^0}\right)=\frac{\sigma(1-s_i)}{Y^0},
\end{equation*}
where the last equality uses $s_i=\sigma c_i$. Using $v_i^0=C_{-i}^0(L_i^0)$ and the upper bound on $D_i^0$ in
Lemma~\ref{opt:matrix} gives
\begin{equation*}
 Y^0c_i =Y^0\E\left[\int_0^{L_i^0}\frac{D_i^0(u)}{Q_{-i}^0(u)}\du\right] \le(1-s_i)\E\left[\int_0^{L_i^0}\sigma^u\du\right] \le(1-s_i)\int_0^a\sigma^u\du.
\end{equation*}
The last step uses Jensen's inequality since $r\mapsto\int_0^r\sigma^u\du$ is concave. Bounding the integral by
$a$ gives $s_i(1-a)=Y^0c_i\le(1-s_i)a$, so $s_i\le a$ and $bc_i\le s_i(1-a)\le s_i(1-s_i)$.

For the sharper bound, retain the integral. If $c_i>0$, then $0<a\le1-b/\sigma$. Using $s_i=\sigma c_i$ gives
\begin{equation*}
 \frac1{c_i}\ge\sigma+b\left(\int_0^a\sigma^u\du\right)^{-1} \ge\sigma+\frac{b}{a}+\frac b2\log(1/\sigma).
\end{equation*}
Indeed, for $h=a\log(1/\sigma)>0$ the reciprocal integral is $h/(a(1-e^{-h}))$, and
$h/(1-e^{-h})=h/2+(h/2)/\tanh(h/2)\ge h/2+1$. At $h=0$ the integral equals $a$. This proves \eqref{opt:sharp}.
\end{proof}

\paragraph{Existence of a maximizing rule.}
Delete all offers with $u>v_z^0$. If the first offer is deleted, the net reward increases from a negative number
to at least zero. Otherwise it stays the same. Each variable makes a retained offer with probability at most
$\sum_{z\in i}m_zv_z^0=c_i<1$. If some variable makes a deleted offer with positive probability, independence
gives positive probability that it does so while no other variable makes a retained offer. On this event the first
offer is deleted. Hence every maximizer makes only offers of nonnegative net reward and has $Y_i^1\ge1-c_i>0$.

For the remaining offers a maximum exists. Indeed, along a maximizing sequence the functions
$\int_0^u\alpha_z(a)\dd a$ are nondecreasing, $1$-Lipschitz and zero at $u=0$. By the Arzel\`a--Ascoli theorem we
may pass to a uniformly convergent subsequence for all types. The derivatives of the limits give feasible
densities, still zero on the deleted intervals. The products $Q_{-i}$ converge uniformly. Integrals of $\alpha_z$
against any continuous function converge by approximation with step functions. Applying these two facts to the
objective
\begin{equation*}
 \sum_i\sum_{z\in i}m_z\int_0^T (v_z^0-u)\alpha_z(u)Q_{-i}(u)\du
\end{equation*}
shows that the limiting rule attains the supremum.

Every maximizer therefore satisfies \eqref{opt:test}. For the remainder of this subsection write $Y=Y^1$ and
$Y_i=Y_i^1$. Applying \eqref{opt:K} to the maximizer and \eqref{opt:pricebalance} to the prescribed windows gives
\begin{equation}\label{opt:budget}
 \frac1Y-1=\sum_i\frac{c_i}{Y_i},\qquad \frac1{Y^0}-1=\sum_i\frac{c_i}{Y_i^0}.
\end{equation}
For example, if every variable offers with probability at most $1/3$ under the maximizer, then
\begin{equation*}
 \frac1Y-1\le\frac32\sum_i c_i\le\frac32\left(\frac1{Y^0}-1\right) \le\frac32\left(\frac1b-1\right),
\end{equation*}
so $Y\ge2b/(3-b)>0.204$. We next show that a violation of $Y>\varepsilon$ would require a single variable to offer
with probability at least $3/4$.

\begin{lemma}\label{opt:dominantlemma}
If $Y\le\varepsilon$, then for some $i$,
\begin{equation}\label{opt:dominant}
 1\le\omega:=\frac{1}{Y_{-i}^1}=\frac{Y_i}{Y}\le\frac{1}{4\varepsilon}.
\end{equation}
In particular, $Y_i\le1/4$ and the probability of an offer from at least one rival is at most
$1-4\varepsilon=0.312$.
\end{lemma}
\begin{proof}
Compare each term $c_i/Y_i$ in \eqref{opt:budget} with $s_i/b$. These reference terms sum to at most $(1-b)/b$. By
Lemma~\ref{opt:mean}, for $X=1/Y_i$ or any $X\ge1$,
\begin{equation}\label{opt:concentrate}
 X c_i-\frac{s_i}{b}\le\frac{(X-1)s_i-Xs_i^2}{b} \le F(X):=\frac{(X-1)^2}{4bX}.
\end{equation}
The last bound maximizes the quadratic in $s_i$. For a fixed product of the $X$'s, the sum of the excess bounds is
largest when the factors are as concentrated as possible. Indeed, $F(e^t)=(e^t+e^{-t}-2)/(4b)$ is convex, so
transferring any amount from a smaller nonnegative logarithm to a larger one can only increase the sum, as long as
both remain nonnegative. In particular, $F(U)+F(V)\le F(UV)$ for $U,V\ge1$.

Suppose \eqref{opt:dominant} fails for every $i$, so $Y_{-i}^1<4\varepsilon$ for all $i$. Increase each factor
$Y_j$ below $1/4$ to $1/4$. The product remains at most $\varepsilon$. If just one factor changes, the resulting
product is $Y_{-j}^1/4<\varepsilon$, and if at least two change, it is at most $1/16$. Increase the factors
further, if necessary, to obtain $Y'_j\in[1/4,1]$ with product $\varepsilon$.

By \eqref{opt:budget}, $\prod_j Y_j+\sum_j c_j\prod_{k\ne j}Y_k=1$. The left side can only increase when we
replace $Y_j$ by $Y'_j$. Dividing by $\varepsilon$ and using \eqref{opt:concentrate} gives
\begin{equation}\label{opt:cutoff}
\begin{aligned}
 \frac1\varepsilon-1&\le\sum_j\frac{c_j}{Y'_j}\le\frac{1-b}b+\sum_j F(1/Y'_j)\\
 &\le\frac{1-b}b+F(4)+F\left(\frac1{4\varepsilon}\right)<\frac1\varepsilon-1.
\end{aligned}
\end{equation}
Indeed, the logarithms of $1/Y'_j$ lie in $[0,\log 4]$ and sum to $\log(1/\varepsilon)\in(\log 4,2\log 4)$.
Concentrating them leaves just two positive logarithms, $\log 4$ and $\log(1/(4\varepsilon))$. For $b=0.2777$ and
$\varepsilon=0.172$, the last upper bound in \eqref{opt:cutoff} is below $4.754$, and $1/\varepsilon-1>4.813$.
\end{proof}

\paragraph{Two restrictions on the rivals.}
Under the prescribed windows, even the variable in Lemma~\ref{opt:dominantlemma} offers with probability at most
$1-b=0.7223$. To offer with probability at least $3/4$ at the same prices, it must become eligible earlier for
some realizations. This requires a decrease in the expected net reward from its rivals. We use the rivals' prices
to limit this decrease.

\begin{lemma}\label{opt:price}
At the marginal prices of prescribed windows on $[0,1]$ with $Y^0\ge b$, every maximizing rule on the enlarged
horizon has $Y^1>\varepsilon$.
\end{lemma}
\begin{proof}
Suppose $Y\le\varepsilon$. Fix $i$ as in Lemma~\ref{opt:dominantlemma}. Let $c=c_i$ and $\sigma=Y_{-i}^0$. The
probabilities of a rival offer under the prescribed windows and under the maximizer are $1-\sigma$ and
$1-1/\omega$, respectively.

\emph{An upper bound on the probability of a rival offer.} The product of the factors $1/Y_j$ over $j\ne i$ is
$\omega$. By \eqref{opt:concentrate} and $s_i=\sigma c$,
\begin{equation*}
 \sum_{j\ne i}\frac{c_j}{Y_j}\le\frac{\sum_{j\ne i}s_j}{b}+\sum_{j\ne i}F(1/Y_j) \le\frac{1-b-\sigma c}{b}+F(\omega).
\end{equation*}
Therefore \eqref{opt:budget} gives the first restriction
\begin{equation}\label{opt:restriction1}
 1=\frac c\omega+Y\left(1+\sum_{j\ne i}\frac{c_j}{Y_j}\right) \le\frac c\omega+\varepsilon\left(\frac{1-\sigma c}{b}+F(\omega)\right).
\end{equation}
Increasing $\omega$ reduces the contribution $c/\omega$ of $i$. In Section~\ref{opt:app:check} we show that
\eqref{opt:restriction1} imposes an upper bound on $\omega$.

\emph{A lower bound on the probability of a rival offer.} Since $Y_i=Y\omega\le\varepsilon\omega$, a lower bound
on $Y_i$ gives a lower bound on $\omega$. Our estimate $Y_i\ge1-c$ counts the entire interval $0<u<v_i^0$ as
available to $i$, ignoring the reward from rejecting it. To recover part of this reward, consider the random
endpoint $L=L_i^0$ of the prescribed window. The expected net reward from its rivals at that endpoint is
\begin{equation*}
 \Delta:=C^0_{-i}(L)-L=v_i^0-L\ge0.
\end{equation*}
We compare the rival rewards under the two rules with the same quantity, the sum of the positive net rewards
available from the rivals separately.

Under the prescribed rule, for $0\le u\le1$,
\begin{equation}\label{opt:reference}
 C^0_{-i}(u)-u\le \frac{\sum_{j\ne i}\int_0^u\E[(v_j^0-a)^+]\dd a}{\sigma+(1-\sigma)u}.
\end{equation}
Indeed, the contribution of $j$ in \eqref{opt:conditional} has $B_j^0(a)-a\widehat p_j^0(a)\le\E[(v_j^0-a)^+]$,
and for $a\le u$,
\begin{equation*}
 \frac{Q^0_{-ij}(a)}{Q^0_{-i}(u)} \le\frac1{Q_j^0(u)} \le\frac1{Y_j^0+(1-Y_j^0)u} \le\frac1{\sigma+(1-\sigma)u}.
\end{equation*}

Under the maximizer, $C^1_{-j}\ge0$, $B_k^1\le c_k$ and $Q_k^1\ge Y_k$. Thus \eqref{opt:cont} and
\eqref{opt:budget} imply
\begin{equation*}
 (C^1_{-j})'\le1+\sum_k\frac{c_k}{Y_k}=\frac1Y,\qquad C^1_{-j}(a)\le a/Y.
\end{equation*}
By \eqref{opt:test}, a rival of price $v$ must be eligible in the last $Yv$ units of time. This preserves at least
a $Y(2-Y)$ fraction of the positive net reward available from that price, since for every $u$,
\begin{equation*}
 \int_0^{\min\{u,Yv\}}(v-a)\dd a \ge Y(2-Y)\int_0^u(v-a)^+\dd a.
\end{equation*}
For $u\le Yv$ the two integrals agree before multiplication by $Y(2-Y)$. Otherwise the left integral equals
$Y(2-Y)v^2/2$ and the integral on the right is at most $v^2/2$. All other offers earn nonnegative net reward.
Since $Q^1_{-ij}(a)/Q^1_{-i}(u)\ge Y_{-i}^1=1/\omega$, summing over rivals in \eqref{opt:conditional} gives
\begin{equation}\label{opt:competing}
 C^1_{-i}(u)-u\ge \frac{Y(2-Y)}{\omega}\sum_{j\ne i}\int_0^u\E[(v_j^0-a)^+]\dd a.
\end{equation}

If this realization of $i$ is eligible under the competing rule at $u\ge L$, use \eqref{opt:test} and
\eqref{opt:competing} at $u$, then \eqref{opt:reference} at $L$. We obtain
\begin{align*}
 v_i^0-u&\ge C^1_{-i}(u)-u\\
 &\ge\frac{Y(2-Y)}{\omega}\sum_{j\ne i}\int_0^L\E[(v_j^0-a)^+]\dd a \ge\frac{Y(2-Y)}{\omega}(\sigma+(1-\sigma)L)\Delta.
\end{align*}
For $u<L$ the same bound on $v_i^0-u$ holds because $v_i^0-u\ge\Delta$ and the coefficient of $\Delta$ is at most
one. Therefore every type $z\in i$ satisfies, for its corresponding $L$ and $\Delta$,
\begin{equation*}
 \int_0^T\alpha_z^1(u)\du\le v_z^0-\frac{Y(2-Y)}{\omega}(\sigma+(1-\sigma)L)\Delta.
\end{equation*}
Taking expectations over the realizations of $i$ gives
\begin{equation}\label{opt:other}
 Y_i\ge1-c+\frac{Y(2-Y)}{\omega}\E[(\sigma+(1-\sigma)L)\Delta].
\end{equation}

We know $\E[\Delta]=c-1+Y^0/\sigma$ since $\E[L]=1-Y^0/\sigma$. For the remaining term $\E[L\Delta]$, a large
rival reward requires a long window. Indeed, integrating \eqref{opt:cont} and applying \eqref{opt:budget} gives
\begin{equation*}
 0\le\Delta\le L\sum_{j\ne i}c_j/Y_j^0=L\cdot\frac{1-Y^0-\sigma c}{Y^0} \le L\cdot\frac{1-b-\sigma c}{b}.
\end{equation*}
Thus $kL\Delta\ge\Delta^2$ for $k=(1-b-\sigma c)/b$. The tangent inequality $\Delta^2\ge2kt\Delta-k^2t^2$ gives
$L\Delta\ge 2t\Delta-kt^2$ for any $t\ge0$, including when $k=0$ since then $\Delta=0$. Consequently,
\begin{align*}
 \E[(\sigma+(1-\sigma)L)\Delta] &\ge(\sigma+2t(1-\sigma))\E[\Delta]-(1-\sigma)kt^2\\
 &\ge(\sigma+2t(1-\sigma))(c-1+b/\sigma)\\
 &\qquad -(1-\sigma)t^2(1-b-\sigma c)/b=:B_t.
\end{align*}
The expectation on the left is nonnegative. Substituting $(B_t)^+$ in \eqref{opt:other}, dividing by $Y$ and using
$Y\le\varepsilon$ and $c<1$ gives our second restriction
\begin{equation}\label{opt:restriction2}
 \omega\ge\frac{1-c}{\varepsilon}+ \frac{2-\varepsilon}{\omega}(B_t)^+.
\end{equation}

The two restrictions now depend only on $\sigma,c,\omega$ and the choice of tangent. For example, at $\sigma=0.6$
the first forces the probability $1-1/\omega$ below $0.19$, while the second with $t=3/8$ forces it above $0.20$.
In general, if $c>0$, then $\E[L]>0$ implies $\sigma>Y^0\ge b$, and Lemma~\ref{opt:mean} gives \eqref{opt:sharp}.
Lemma~\ref{opt:separate} below rules out the two restrictions throughout the interval in \eqref{opt:dominant}, a
contradiction.
\end{proof}

\begin{lemma}\label{opt:separate}
Let $b\le\sigma\le1$ and $0\le c<1$. If $c>0$, assume $\sigma>b$ and \eqref{opt:sharp} with $c_i=c$. Then no
$\omega\in[1,1/(4\varepsilon)]$ satisfies both \eqref{opt:restriction1} and \eqref{opt:restriction2} with $t=3/8$.
\end{lemma}

\subsection{Step 3b. Completing the dual comparison}\label{opt:finish}

We first prove \eqref{opt:slack} for any prescribed windows with $Y^0\ge b$. The fixed-point equalities then turn
the comparison into a matching dual solution.

\begin{proposition}\label{opt:support}
Consider windows $L^0$ on $[0,1]$ with $Y^0\ge0.2777$, and let $v^0=v(G(L^0))$. Among all rules in $\mathcal A$,
the windows $L^0$ uniquely maximize $v^0\cdot G(A)-\ell(A)$ up to sets of arrival times of measure zero.
\end{proposition}
\begin{proof}
By Section~\ref{opt:app:price}, a maximizer exists on the enlarged horizon, satisfies \eqref{opt:test} and makes
only offers of nonnegative net reward. By Lemma~\ref{opt:price}, its probability of no offer exceeds
$\varepsilon$. Lemma~\ref{opt:slope} now implies that each $C_{-i}$ increases strictly. Thus \eqref{opt:test}
gives windows $L^1$ up to null sets.

Let $g^0=G(L^0)$ and $g^1=G(L^1)$. Along the segment joining them, $1-\sum_z g_z$ stays above $\varepsilon$. By
Theorem~\ref{opt:convex}, $\Phi(g^1)-\Phi(g^0)\ge v^0\cdot(g^1-g^0)$, strictly if $g^1\ne g^0$. Consequently, for
every $A\in\mathcal A$,
\begin{equation*}
 v^0\cdot G(A)-\ell(A) \le v^0\cdot g^1-\Phi(g^1) \le v^0\cdot g^0-\Phi(g^0).
\end{equation*}
Since $L^0$ attains the bound, any original rule attaining it is also a maximizer in the enlarged problem. Strict
convexity forces $g^1=g^0$, and Lemma~\ref{opt:inverse} forces $L^1=L^0$.
\end{proof}

\begin{proposition}\label{opt:match}
On every finite-support instance with $q^*\le0.7223$, the two programs \eqref{opt:primal} and \eqref{opt:dual}
have value $q^*$. The normalized optimal prices are unique. Every optimal mixture in \eqref{opt:primal} uses the
fixed-point windows almost surely, up to sets of arrival times of measure zero.
\end{proposition}
\begin{proof}
For the fixed point, $Y^0=1-q^*\ge0.2777$. Take the prices in \eqref{opt:prices}. For each column $A$ the dual
slack at $d=q^*$ is
\begin{align*}
 &q^*-\bar v\cdot G(A)-\lambda\E_A[\tau]\\
 &\quad=\lambda\big(v^0\cdot g^0-\Phi(g^0)-(v^0\cdot G(A)-\ell(A))\big)\ge0,
\end{align*}
where the equality uses \eqref{opt:tight} and the inequality is Proposition~\ref{opt:support}. Thus the dual and
primal solutions are feasible at the same value. The derivation of \eqref{opt:prices} shows that no other
normalized prices attain this bound.

In an optimal mixture the weighted reward is at least $q^*$ by the primal constraints. Thus the displayed slack is
nonnegative with mean zero. By Proposition~\ref{opt:support}, almost every column must use $L^0$.
\end{proof}

\paragraph{Finite approximation.}
Round each $X_i$ down to $X_i^{(k)}=2^{-k}\lfloor 2^k\min\{X_i,k\}\rfloor$, and let $I^{(k)}$ be the winner after
rounding. For each vector of realizations, all strict comparisons are eventually preserved and ties stay ties. By
independence and conditional dominated convergence,
\begin{equation*}
 r_i^{(k)}(X_i^{(k)})=\Pr[I^{(k)}=i\mid X_i] \longrightarrow\Pr[I=i\mid X_i]=r_i(X_i)\qquad\text{almost surely}.
\end{equation*}
By Section~\ref{sec:summary}, the factors converge as well. In particular, the infimum of $q^*$ over
finite-support instances is $\rho_{\mathrm{NA}}$.

\begin{proof}[Proof of optimality and the upper bound in Theorem~\ref{thm:main}]
Section~\ref{opt:example} gives a finite instance with factor below $0.7223$. Thus $\rho_{\mathrm{NA}}<0.7223$. By
the finite approximation above, for every $\eta>0$ there is a finite instance with
$q^*<\min\{0.7223,\rho_{\mathrm{NA}}+\eta/2\}$. Apply Proposition~\ref{opt:match} and then
Lemma~\ref{opt:transfer} with error $\eta/2$. The resulting instance bounds every non-adaptive algorithm by
$\rho_{\mathrm{NA}}+\eta$. The reverse guarantee follows from \eqref{eq:balance}.
\end{proof}

\subsection{Proof of the continuation derivative bound}\label{opt:sec:slope}

We now prove \eqref{opt:der} in Lemma~\ref{opt:slope}. The main obstacle is the conditioning in $C_{-i}(u)$. As we
increase the remaining time $u$, we allow new offers but also change the conditional distribution of every rival.
We first isolate the effect of this conditioning. We then show that if every $D_j$ has stayed above half its
initial value up to $u$, the same bound holds strictly at $u$.

\paragraph{The effect of conditioning.}
For $j\ne i$, we have $Q(C_{-j}-C_{-i})=U_i-U_j$ by \eqref{opt:addition}. Subtracting and adding the continuation
value $C_{-j}$ for each rival gives, by \eqref{opt:cont}, \eqref{opt:gain} and \eqref{opt:K},
\begin{equation}\label{opt:identity}
\begin{aligned}
 QC_{-i}'&=Q+\sum_{j\ne i}Q_{-j}(B_j-\widehat p_j C_{-i})\\
 &=Q+\sum_{j\ne i}\left(U_j'+\frac{\widehat p_j}{Q_j}(U_i-U_j)\right) =1-U_i'-\sum_{j\ne i}\frac{\widehat p_j}{Q_j}(U_j-U_i).
\end{aligned}
\end{equation}
Thus only rivals with $U_j>U_i$ decrease the derivative in the last sum. The coefficient $\widehat p_j(u)/Q_j(u)$
is the offer density of $j$ at $u$ conditional on no earlier offer from $j$.

Fix $u\in(0,T)$ and suppose $D_j(a)\ge D_j(0)/2$ for almost every $a\in(0,u)$ and every $j$. At $u$ choose any
eligibility probabilities allowed by \eqref{opt:test}, evaluating derivatives by \eqref{opt:cont}. Since all
$C_{-j}$ are strictly increasing on $[0,u]$, the eligible sets shrink as the remaining time increases.
Consequently $\widehat p_j$ is nonincreasing up to null sets and $Q_j$ is concave on $[0,u]$. A type tied at $u$
was eligible immediately to its left.

Let $s$ be the largest conditional offer density among the rivals, multiplied by $u$. If there are no rivals take
$s=0$. Also let $x$ and $y$ be the conditional probabilities of no offer at all from $i$ and from its rivals,
respectively, given that we have reached $u$.
\begin{equation*}
 s=\max_{j\ne i}\frac{u\widehat p_j(u)}{Q_j(u)},\qquad x=\frac{Y_i}{Q_i(u)},\qquad y=\frac{Y_{-i}}{Q_{-i}(u)}.
\end{equation*}
For each rival, $u\widehat p_j(u)\le\int_0^u\widehat p_j(a)\dd a=Q_j(u)-Y_j$. Thus $y\le1-s$.

All $U_j$ are nonnegative. Bounding the positive terms by the largest coefficient and retaining at least one copy
of the negative term yields
\begin{equation*}
 \sum_{j\ne i}\frac{\widehat p_j}{Q_j}(U_j-U_i) \le\frac{s}{u}\sum_{j\ne i}U_j-\frac{s}{u}U_i =\frac{s}{u}\left(\sum_j U_j-2U_i\right).
\end{equation*}
Integrating \eqref{opt:K} gives $\sum_jU_j(u)=u-\int_0^uQ(a)\dd a$. Substitution into \eqref{opt:identity} gives
\begin{equation}\label{opt:derivativeinput}
 QC_{-i}'\ge1-s-U_i'+s\left(\int_0^1 Q(zu)\dd z+\frac{2U_i(u)}u\right).
\end{equation}
We need the right side to exceed $Q_i(u)D_i(0)/2$, since $QC_{-i}'=Q_iD_i$. The two averages in parentheses give a
lower bound on the left of this comparison. The decrease in the expected excess of $v_i$ over $C_{-i}$ gives an
upper bound on the right.

\paragraph{A bound on the average rival survival probability.}
Both averages in \eqref{opt:derivativeinput} involve integrals of $Q_{-i}$. We show that for every $0<a\le u$,
\begin{equation}\label{opt:average}
 \int_0^1\frac{Q_{-i}(za)}{Q_{-i}(a)}\dd z\ge\frac{(2-s)y}{1-s+y}=:\kappa.
\end{equation}
Indeed, for $\ell_j=Y_j/Q_j(u)$ the chord bound gives
\begin{equation*}
 \frac{Q_j(za)}{Q_j(a)} \ge z+(1-z)\frac{Y_j}{Q_j(a)} \ge \ell_j+(1-\ell_j)z\ge\ell_j^{1-z}.
\end{equation*}
Multiplying the last bound over the rivals gives $y^{1-z}$. We can improve it for a rival attaining $s>0$, since
then $\ell_j\le1-s$. Indeed, for fixed $z\in[0,1]$,
\begin{equation*}
 \frac{\dd}{\dd\ell}\frac{\ell+(1-\ell)z}{\ell^{1-z}} =-z(1-z)(1-\ell)\ell^{z-2}\le0.
\end{equation*}
Keeping the linear bound for this rival and using the power bound for all the others gives
\begin{equation*}
 \frac{Q_{-i}(za)}{Q_{-i}(a)} \ge y^{1-z}\frac{1-s+sz}{(1-s)^{1-z}} =(1-s+sz)\left(\frac{y}{1-s}\right)^{1-z}.
\end{equation*}
For $s=0$ this is just the product of the power bounds. Both factors on the right are nondecreasing in $z$.
Applying Chebyshev's integral inequality to the product and Jensen's inequality to the second factor gives
\begin{equation*}
 \int_0^1(1-s+sz)\left(\frac y{1-s}\right)^{1-z}\dd z \ge \frac{2-s}{2}\sqrt{\frac y{1-s}} \ge\frac{(2-s)y}{1-s+y},
\end{equation*}
where the last inequality uses $1-s+y\ge2\sqrt{(1-s)y}$.

\paragraph{Lower bounds on the two averages.}
Both bounds involve the same first moment of the offer time of $i$. Conditional on an offer from $i$ in $[0,u]$,
let $\rho$ be its mean remaining time divided by $u$. Take $\rho=0$ if this event has probability zero. Since the
density is nonincreasing,
\begin{equation}\label{opt:rho}
 0\le\rho\le\frac12,\qquad \int_0^u a\widehat p_i(a)\dd a=u\rho\,(Q_i(u)-Y_i)=u\rho\,Q_i(u)(1-x).
\end{equation}

\emph{Average survival probability.} Integration by parts gives
\begin{equation*}
 \int_0^1\frac{Q_i(zu)}{Q_i(u)}\dd z =1-\frac{\int_0^u a \widehat p_i(a)\dd a}{uQ_i(u)} =1-(1-x)\rho.
\end{equation*}
Applying Chebyshev's inequality for the two nondecreasing functions $Q_i(zu)$ and $Q_{-i}(zu)$ and using
\eqref{opt:average}, we get
\begin{equation}\label{opt:fullavg}
 \int_0^1Q(zu)\dd z\ge Q(u)\kappa(1-(1-x)\rho).
\end{equation}

\emph{Average gain from including $i$.} By \eqref{opt:gain}, $U_i'(a)=Q_{-i}(a)W_i(a)$, where
$W_i(a)=\E[(v_i-C_{-i}(a))^+]$. Replacing $W_i(a)$ throughout by $W_i(u)$ would discard the gain from the smaller
continuation values near the deadline. By the derivative calculation in Lemma~\ref{opt:conservation},
\begin{equation*}
 W_i(a)=W_i(u)+\int_a^u\widehat p_i(r)C_{-i}'(r)\dd r.
\end{equation*}
Substituting and interchanging the integrals gives
\begin{align*}
 U_i(u)&=\int_0^u Q_{-i}(a)W_i(a)\dd a\\
 &=W_i(u)\int_0^u Q_{-i}(a)\dd a +\int_0^u \widehat p_i(a)C_{-i}'(a)\int_0^a Q_{-i}(v)\dd v\dd a\\
 &\ge u\kappa U_i'(u)+\frac{\kappa D_i(0)}2\int_0^u a \widehat p_i(a)\dd a.
\end{align*}
Here we used \eqref{opt:average} on both intervals and $Q_{-i}(a)C_{-i}'(a)\ge D_i(0)/2$ up to $u$. By
\eqref{opt:rho},
\begin{equation}\label{opt:ownavg}
 U_i(u)/u\ge\kappa\left(U_i'(u)+\tfrac12 Q_i(u)D_i(0)(1-x)\rho\right).
\end{equation}

\paragraph{An upper bound on the initial derivative.}
The same decrease in $W_i$ controls the quantity we must exceed. Since $W_i(0)=c_i$ and $Y_iD_i(0)=1-Y_{-i}c_i$,
we have
\begin{equation*}
 1-Y_iD_i(0)-yU_i'(u) =Y_{-i}(c_i-W_i(u)) =Y_{-i}\int_0^u \widehat p_i(a)C_{-i}'(a)\dd a.
\end{equation*}
The rival attaining $s$ also gives an upper bound on survival. For $s>0$, concavity of its $Q_j$ yields
\begin{equation*}
 \frac{Q_{-i}(a)}{Q_{-i}(u)} \le\frac{Q_j(a)}{Q_j(u)} \le1-\frac{(u-a)\widehat p_j(u)}{Q_j(u)}=1-s+sa/u.
\end{equation*}
For $s=0$ the bound is one. Use $C_{-i}'(a)\ge D_i(0)/(2Q_{-i}(a))$ and apply Jensen's inequality to
$r\mapsto1/(1-s+sr)$ under the distribution defining $\rho$. This gives
\begin{equation*}
 1-Y_iD_i(0)-yU_i'(u) \ge\frac{yD_i(0)}2\int_0^u\frac{\widehat p_i(a)}{1-s+sa/u}\dd a \ge\frac{yD_i(0)}2\cdot\frac{Q_i(u)(1-x)}{1-s+s\rho}.
\end{equation*}
If $x=1$ both terms on the right vanish. Using $Y_i=xQ_i(u)$ gives
\begin{equation}\label{opt:excess}
 \frac{Q_i(u)D_i(0)}2\le\frac{1-yU_i'(u)}{2x+y(1-x)/(1-s+s\rho)}.
\end{equation}

\paragraph{Completing the comparison.}
Substituting \eqref{opt:fullavg} and \eqref{opt:ownavg} into \eqref{opt:derivativeinput} and collecting the terms
containing $D_i(0)$ yields
\begin{align*}
 Q_i(u)\left(D_i(u)-\frac{D_i(0)}{2}\right) &\ge 1-s+s\kappa Q(u)(1-(1-x)\rho)-(1-2s\kappa)U_i'(u)\\
 &\qquad-\frac{Q_i(u)D_i(0)}2(1-2s\kappa(1-x)\rho).
\end{align*}
Since $y\le1-s$, we have $2s\kappa\le s(2-s)<1$, so we can apply \eqref{opt:excess} to the last term. The
following scalar inequality, proved in Section~\ref{opt:app:check}, makes the resulting bound strictly positive.

\begin{lemma}\label{opt:scalar}
Suppose $0<x,y\le1$, $0\le s\le1-y$, $0\le\rho\le1/2$, $\varepsilon/(xy)\le\pi\le1$ and $0\le\delta\le1-\pi$. With
$h=s(2-s)y/(1-s+y)$,
\begin{equation}\label{opt:testpoly}
 \frac{1-y\delta}{2x+y(1-x)/(1-s+s\rho)} <\frac{1-s+h\pi(1-(1-x)\rho)-(1-2h)\delta}{1-2h(1-x)\rho}.
\end{equation}
\end{lemma}

\begin{proof}[Proof of Lemma~\ref{opt:slope}]
At the point $u$ considered above, $\pi=Q(u)=Y/(xy)\ge\varepsilon/(xy)$ and $\delta=U_i'(u)\in[0,1-\pi]$ by
\eqref{opt:K}. Since $h=s\kappa$, Lemma~\ref{opt:scalar} proves $D_i(u)>D_i(0)/2$ for every $i$ and every
permitted choice on ties, provided the weak inequalities hold almost everywhere on $(0,u)$.

The weak bound holds on an initial interval since positive prices qualify near zero and $D_i(u)$ tends to
$D_i(0)>0$. Suppose the longest initial interval on which it holds almost everywhere ends at $u_*<T$. Choose
points of failure decreasing to $u_*$ at which \eqref{opt:test} and \eqref{opt:cont} hold. Passing to a
subsequence, we may fix a failing variable $i$ and assume all the finitely many eligibility probabilities
converge. By continuity of the $C_{-j}$, the limits obey \eqref{opt:test} at $u_*$. Evaluating \eqref{opt:cont}
with these limits gives $D_i(u_*)\le D_i(0)/2$, contrary to the strict bound just proved for every allowed choice
at $u_*$. This proves the lemma, including the assertion about ties.
\end{proof}

\subsection{Verification of the two scalar inequalities}\label{opt:app:check}

We prove Lemma~\ref{opt:scalar} for the continuation derivative and Lemma~\ref{opt:separate} for the probability
of a rival offer. Both calculations use exact rational arithmetic, with $\varepsilon=0.172$ and $b=0.2777$.

\paragraph{Checking positivity on an interval.}
For a polynomial $f$ of degree at most $n$ on $[l,r]$, expand
\begin{equation}\label{opt:coeff}
 (1+Z)^n f\left(\frac{l+rZ}{1+Z}\right) =\sum_{j=0}^n f_j(l+rZ)^j(1+Z)^{n-j}, \qquad f(v)=\sum_{j=0}^n f_jv^j.
\end{equation}
If all $n+1$ coefficients are positive, then $f>0$ throughout the closed interval. Indeed, for $Z\ge0$ the
quotient by $(1+Z)^n$ is bounded below by the smallest ratio of corresponding coefficients. This bound persists as
$Z\to\infty$. For a product of intervals, apply the same substitution in each variable and compare coefficients
with the product of the multipliers.

\begin{proof}[Proof of Lemma~\ref{opt:scalar}]
In \eqref{opt:testpoly}, both denominators are positive since $x>0$, $s<1$ and $2h\le s(2-s)<1$. Decreasing $\pi$
to $\varepsilon/(xy)$ decreases the right side weakly and enlarges the allowed range of $\delta$. The difference
between the two sides is affine in $\delta$, so it suffices to consider $\delta=a(1-\pi)$ for $a\in\{0,1\}$.

At $s=0$ and $a=1$, \eqref{opt:testpoly} simplifies to $2\varepsilon>y(1+\varepsilon-y)$. The right side is
largest at $y=(1+\varepsilon)/2=0.586$. This recovers the condition $8\varepsilon>(1+\varepsilon)^2$ from
Section~\ref{opt:sec:competitor}.

To check the entire range, write $d=1-s$. Since $\varepsilon\le y\pi\le y\le d\le1$, express $y$ as a fraction of
$d$ and $y\pi$ as a convex combination of $\varepsilon$ and $y$,
\begin{equation*}
 P=y/d,\qquad t=y\pi=\varepsilon+(y-\varepsilon)z,\qquad d,P\in[\varepsilon,1],\qquad z\in[0,1].
\end{equation*}
Then $x=\varepsilon/t$, $\pi=t/y$ and $(1+P)h=P(1-d^2)$. Set $R=d+(1-d)\rho$. Cross-multiply \eqref{opt:testpoly},
subtract the left side from the right and multiply by $tyR(1+P)>0$. The resulting polynomial is
\begin{align*}
 &(2\varepsilon R+y(t-\varepsilon))\big((1+P)(yd-a(y-t))\\
 &\hspace{40mm}{}+P(1-d^2)(t-\rho(t-\varepsilon)+2a(y-t))\big)\\
 &\quad{}-yR(1-a(y-t))((1+P)t-2P(1-d^2)\rho(t-\varepsilon)).
\end{align*}
We check positivity on the full box $d,P\in[\varepsilon,1]$, $z\in[0,1]$, $\rho\in[0,1/2]$, dropping the
constraint $Pd\ge\varepsilon$. Split the interval for $P$ at $0.586$, which equals the critical value of $y$ above
when $s=0$. In each expansion, substitute $y=Pd$ and $t=\varepsilon+(Pd-\varepsilon)z$ and apply \eqref{opt:coeff}
in the variables $d,z,\rho,P$ with powers $7,2,2,4$, respectively. The table gives the floor of $10^7$ times the
least of the $8\cdot3\cdot3\cdot5=360$ coefficients in each expansion over the rationals.
\begin{equation*}
 \begin{array}{c|rr}
 {[l,r]} & a=0 & a=1 \\ \hline
 {[0.172,0.586]} & 4226 & 1647 \\
 {[0.586,1]} & 5613 & 1647
 \end{array}
\end{equation*}
All four entries are positive. This proves \eqref{opt:testpoly}.
\end{proof}

\begin{proof}[Proof of Lemma~\ref{opt:separate}]
With $t=3/8$, the restrictions \eqref{opt:restriction1} and \eqref{opt:restriction2} on
$\omega\in[1,1/(4\varepsilon)]$ become, after clearing positive denominators,
\begin{align*}
 P(\omega)&=-c/\varepsilon+(1/\varepsilon-1/b+\sigma c/b)\omega -(\omega-1)^2/(4b)\le0,\\
 A(\omega)&=-\varepsilon\omega^2+(1-c)\omega +\varepsilon(2-\varepsilon)(B_t)^+\le0.
\end{align*}
Both expressions decrease as $c$ increases. Indeed, $\sigma\omega\le1/(4\varepsilon)<b/\varepsilon$, and
\begin{align*}
 \varepsilon(2-\varepsilon)\frac{\partial B_t}{\partial c} &=\varepsilon(2-\varepsilon)\left(\sigma+2t(1-\sigma)+\frac{t^2\sigma(1-\sigma)}b\right)\\
 &\le\varepsilon(2-\varepsilon)\left(1+\frac{t^2}{4b}\right)<1\le\omega.
\end{align*}
We may therefore substitute an upper bound for $c$. The tangent to $-\log\sigma$ at $3/5$ gives
$-\log\sigma\ge\log(5/3)+1-5\sigma/3\ge3/2-5\sigma/3$, using $\log x\ge 2(x-1)/(x+1)$ for $x\ge1$ by
differentiation. Substituting into \eqref{opt:sharp} gives
\begin{equation*}
 c\le\frac{\sigma-b}{D},\qquad D=\sigma^2+\frac b2(3/2-5\sigma/3)(\sigma-b).
\end{equation*}
Indeed $D\ge\sigma^2-b\sigma/12>0$ for $b\le\sigma\le1$. The bound also holds for $c=0$.

After the substitution, $P$ increases on $[0,1.76]$, which contains the allowed interval for $\omega$, since
$P'(\omega)\ge1/\varepsilon-1/b-0.76/(2b)>0$ there. Also $A$ is concave with $A(0)\ge0$. Thus it suffices to find
a point $W\in[0,1.76]$ with $P(W)>0$ and $A(W)>0$. Indeed, $P(\omega)\le0$ would force $\omega<W$, while concavity
gives $A(\omega)\ge(\omega/W)A(W)>0$ for $0<\omega\le W$.

For example, suppose $\sigma=0.6$, so under the prescribed rule the rivals make an offer with probability $0.4$.
After the above substitution for $c$ we get $P(1/0.81)>0.030$ and $A(1/0.80)>0.00035$. The first restriction would
force the probability $1-1/\omega$ of a rival offer to be below $0.19$, and the second would force it to be above
$0.20$.

For all $\sigma\in[b,1]$, we use the affine function $W=1.76-7\sigma/8\in(0,1.76]$ to separate the two ranges.
Form $DP(W)$ and $\sigma DA(W)$, using $B_t$ in place of $(B_t)^+$ in the latter to give a lower bound. Apply
\eqref{opt:coeff} on each of the intervals indicated below. The last column gives a strict lower bound on every
coefficient in both expansions.
\begin{equation*}
\begin{array}{lccc}
 \text{Polynomial}& n & \text{Intervals for }\sigma & \text{Lower bound}\\ \hline
 DP(W)&4&[b,0.53],\ [0.53,1]&0.0011\\
 \sigma DA(W)\ \text{with }B_t&5&[b,0.56],\ [0.56,1]&0.0002
\end{array}
\end{equation*}
This proves the required incompatibility.
\end{proof}

\subsection{A finite instance with factor below 0.7223}\label{opt:example}

We can certify $q^*<0.7223$ without computing the fixed point. By Lemma~\ref{opt:inverse}, a trial rule whose
windows select each type with probability at most that of the fixed point must wait at least as long in
expectation.

For $1\le i\le14$, let $X_i=i$ with probability $p_i$ and $X_i=0$ otherwise, independently, where
\begin{equation*}
 200(p_1,\ldots,p_{14})=(200,27,10,7,6,5,5,4,4,4,4,3,3,3).
\end{equation*}
Since $p_1=1$, every zero realization loses. Conditional on $X_i=i$, the winning probability is
$\prod_{j>i}(1-p_j)$. Give zero realizations empty windows. For positive realizations use the trial lengths
\begin{align*}
 10^6(L_1,\ldots,L_7)&=(594433,790018,833521,856939,876041,892558,908340),\\
 10^6(L_8,\ldots,L_{14})&=(922411,935545,948927,962565,974324,984887,995606).
\end{align*}
With $Q(u)=\prod_i(1-p_i(L_i-u)^+)$, the required inequalities are
\begin{equation}\label{opt:trial}
 \int_0^{L_i}Q_{-i}(u)\du<0.7223\prod_{j>i}(1-p_j) \quad(1\le i\le14),\qquad \int_0^1 Q(u)\du<0.7223.
\end{equation}
Indeed, suppose $q^*\ge0.7223$. Multiplying the first inequalities by $p_i$ shows that $G(L)\le q^*w=G(L^0)$.
Since $Q(0)>0$, Lemma~\ref{opt:inverse} applied with target $G(L)$ gives $L\le L^0$. The trial windows therefore
wait at least as long as the fixed point. This gives the contradiction
\begin{equation*}
 0.7223\le q^*=\E_{L^0}[\tau]\le\E_L[\tau]=\int_0^1Q(u)\du<0.7223.
\end{equation*}

To check \eqref{opt:trial}, split the integrals at $0.3$ and at all window endpoints. On each resulting interval
$[a,b]$ the integrand $f$ is a product of nonnegative affine functions with nonnegative slopes. Hence
$f^{(4)}\ge0$ and Simpson's rule gives
\begin{equation*}
 \int_a^b f(u)\du\le\frac{b-a}{6}\left(f(a)+4f\left(\frac{a+b}{2}\right)+f(b)\right).
\end{equation*}
Subtracting the upper bounds from the right sides of \eqref{opt:trial}, multiplying by $10^7$ and rounding down
gives, in order,
\begin{equation*}
 (25,22,14,18,18,15,22,24,24,22,17,23,21,25,12).
\end{equation*}
All entries are positive.